\documentclass[twocolumn,10pt,superscriptaddress,amsmath,amssymb,aps,prb,floatfix,]{revtex4-2}

\usepackage{graphicx}
\usepackage{bm}
\usepackage{times}
\usepackage{amsmath,amssymb}
\usepackage{enumerate}
\usepackage{multirow}
\usepackage{xcolor}
\usepackage{comment}
\usepackage{amsthm}
\usepackage{diagbox}
\usepackage[colorlinks=true,linkcolor=blue,citecolor=blue, linktocpage=true,breaklinks=true]{hyperref}

\newcommand{\eq}{\begin{equation}}
\newcommand{\en}{\end{equation}}
\newcommand{\eqa}{\begin{eqnarray}}
\newcommand{\ena}{\end{eqnarray}}

\newtheorem{theorem}{Theorem}
\newtheorem{lemma}[theorem]{Lemma}

\begin{document}

\title{Integrability landscape of Motzkin spin chains}

\author{Wen-Ming Fan}
\affiliation{School of Physics, Northwest University, Xi'an 710127, China}

\author{Kun \surname{Hao}}
\affiliation{Institute of Modern Physics, Northwest University, Xi'an 710127, China}
\affiliation{Shaanxi Key Laboratory for Theoretical Physics Frontiers, Xi'an 710127, China}
\affiliation{Peng Huanwu Center for Fundamental Theory, Xi'an 710127, China}
\affiliation{Fundamental Discipline Research Center for Quantum Science and Technology of Shaanxi Province, Xi'an 710127, China}

\author{Yang-Yang Chen}
\affiliation{Institute of Modern Physics, Northwest University, Xi'an 710127, China}
\affiliation{Shaanxi Key Laboratory for Theoretical Physics Frontiers, Xi'an 710127, China}
\affiliation{Peng Huanwu Center for Fundamental Theory, Xi'an 710127, China}
\affiliation{Fundamental Discipline Research Center for Quantum Science and Technology of Shaanxi Province, Xi'an 710127, China}

\author{Xiao-Hui Wang}
\affiliation{School of Physics, Northwest University, Xi'an 710127, China}
\affiliation{Shaanxi Key Laboratory for Theoretical Physics Frontiers, Xi'an 710127, China}
\affiliation{Peng Huanwu Center for Fundamental Theory, Xi'an 710127, China}
\affiliation{Fundamental Discipline Research Center for Quantum Science and Technology of Shaanxi Province, Xi'an 710127, China}

\author{Kun Zhang}
\email{kunzhang@nwu.edu.cn}
\affiliation{School of Physics, Northwest University, Xi'an 710127, China}
\affiliation{Shaanxi Key Laboratory for Theoretical Physics Frontiers, Xi'an 710127, China}
\affiliation{Peng Huanwu Center for Fundamental Theory, Xi'an 710127, China}
\affiliation{Fundamental Discipline Research Center for Quantum Science and Technology of Shaanxi Province, Xi'an 710127, China}

\author{Vladimir \surname{Korepin}}
\affiliation{C.N. Yang Institute for Theoretical Physics, Stony Brook University, New York 11794, USA}

\date{\today}

\begin{abstract}
Local conserved charges, often rooted in Yang-Baxter algebraic structures, are a defining hallmark of quantum integrability in many-body systems. Recently, the spin-1 Motzkin spin chain has drawn significant attention due to its highly entangled exact ground state. However, its rigorous integrability landscape has remained unclarified. To bridge this gap, we systematically delineate the boundary between Yang-Baxter integrability and nonintegrability across this model and its constrained descendants through local conserved charge analysis. Specifically, we rigorously prove that the full Motzkin model is nonintegrable in the sense of absence of nontrivial local conserved charges. By contrast, for the free Motzkin model, whose Yang-Baxter integrability is known, we give the complete Motzkin-basis expansion of the three-local charge and a compact expression for the four-local charge as explicit low-order representatives of the known conserved-charge hierarchy. Pushing the system to extreme kinetic constraints, we then demonstrate that the ``minimal'' models admit extensive fragmentation-induced local conserved charges. Our results not only delineate a precise integrability boundary in the spin-1 nearest-neighbor family but also provide theoretical insights into how local kinetic constraints reshape many-body symmetries.
\end{abstract}

\maketitle

\section{\label{sec:intro} Introduction}

Quantum integrable many-body models provide one of the few settings in which the dynamics of strongly interacting many-body models can be studied analytically. Since Bethe's solution of the Heisenberg chain, integrability in one-dimensional lattice models has been closely tied to the existence of an extensive hierarchy of mutually commuting local conserved charges \cite{bethe1931theorie,korepin1997quantum,takahashi1999thermodynamics,baxter2016exactly}. In the Yang-Baxter framework, this hierarchy is generated by a commuting family of transfer matrices, thereby giving a constructive route from algebraic consistency to exact solvability \cite{yang1967some,yang1968s,baxter1972partition,kulish1982quantum}. The resulting conservation laws strongly constrain the long-time dynamics, leading to nonthermal stationary states and generalized Gibbs ensembles after quantum quenches \cite{rigol2007relaxation,Pozsgay2013GeneralizedGibbsHeisenberg,langen2015experimental,essler2016quench,vidmar2016generalized}. At the same time, the precise meaning of quantum integrability beyond standard Bethe-Ansatz or Yang-Baxter solvability remains subtle, especially when one attempts to distinguish genuinely integrable conserved charge hierarchies from other forms \cite{caux2011remarks}.

Generic interacting systems, by contrast, are expected to possess only a small number of trivial conserved quantities and to thermalize according to the eigenstate thermalization hypothesis (ETH) \cite{d2016quantum,gogolin2016equilibration,rigol2007relaxation}. However, the simple dichotomy between integrability and quantum chaos is increasingly insufficient. Quantum many-body scars and Hilbert-space fragmentation (HSF) furnish mechanisms by which a system may evade conventional thermalization without being integrable in the standard Yang-Baxter sense \cite{bernien2017probing,turner2018weak,sala2020ergodicity,khemani2020localization,yang2020hilbert,serbyn2021quantum,moudgalya2022quantum}. In fragmented systems, local kinetic constraints decompose the Hilbert space into dynamically disconnected Krylov sectors and can generate numerous unconventional conserved quantities \cite{sala2020ergodicity,khemani2020localization,yang2020hilbert,mukherjee2021constraint,Pozsgay2021IntegrableFragmentation,moudgalya2022quantum,lydzba2024local}. {This motivates us to distinguish the conserved-charge hierarchy associated with algebraic integrability from conservation laws arising directly from Hilbert-space fragmentation.}

On the other hand, determining the existence or absence of nontrivial conserved quantities remains a difficult task, even for spin-$1/2$ models. Since Shiraishi's rigorous proof of the absence of local conserved charges in the XYZ chain with a magnetic field \cite{Shiraishi2019XYZh}, substantial progress has been made in establishing nonintegrability for spin-$1/2$ chains and related lattice models. Representative examples include the mixed-field Ising chain \cite{Chiba2024MixedFieldIsing,Chiba2025HigherDimIsing}, higher-dimensional Hubbard models \cite{Futami2025HigherDimHubbard}, higher-dimensional XYZ models \cite{ShiraishiTasaki2026HigherDimXYZ}, quantum compass models \cite{FutamiTasaki2025Compass}, the complete classification of spin-$1/2$ chains with symmetric nearest-neighbor interactions \cite{yamaguchi2024classification,yamaguchi2024proof}, spin-$1/2$ chains with next-nearest-neighbor interactions \cite{shiraishi2024absenceXIX,shiraishi2025complete}, the PXP model \cite{park2025graph,park2025nonintegrability}, the Fredkin spin chains \cite{fan2025absence,fan2026minimal}, and the Holstein model \cite{Ishii2026ProofHolstein}. Spin-1 chains, however, remain much less systematically understood. Their larger local Hilbert space allows richer algebraic structures and more intricate local constraints, which often make brute-force integrability diagnostics inefficient. Existing progress includes rigorous nonintegrability results for spin-1 bilinear-biquadratic chains and their anisotropic extensions \cite{hokkyo2024proof,park2025proofspin1}.

The recent development of algebraic criteria for integrability and nonintegrability provides a powerful way to address such higher-spin problems. On the nonintegrability side, Hokkyo's criterion shows that, for nearest-neighbor spin chains satisfying suitable structural conditions, the absence of an admissible three-local conserved quantity rules out nontrivial $k$-local conserved quantities for $3\leq k\leq N/2$ \cite{hokkyo2025rigorous}. This converts the problem of excluding an infinite tower of local charges into a finite local algebraic test. On the integrability side, the Reshetikhin condition and the boost-operator construction provide a complementary route: if the three-local charge generated by an appropriate boost operator is conserved, then the boost recursively generates an infinite family of mutually commuting local charges \cite{jimbo1984remarks,Grabowski1994QuantumIntegrals,grabowski1995integrability,grabowski1995structure,tetelman1982lorentz,sogo1983boost,thacker1986corner,Hokkyo2025IntegrabilityFA}. This result should be understood as a rigorous local-charge criterion for integrability; the explicit reconstruction of a Yang-Baxter $R$-matrix is in general a separate question. For models where an $R$-matrix is already known, however, the boost construction gives an independent and concrete operator-level realization of the conserved-charge hierarchy.

In this work, we apply the integrability and nonintegrability criteria to the Motzkin spin chain, a frustration-free spin-1 model whose ground state is a uniform superposition of Motzkin paths and violates the entanglement area law \cite{bravyi2012criticality,movassagh2016supercritical,Movassagh2017MotzkinEntanglement}. This unusual structure has motivated broad developments, including Fredkin and higher-spin generalizations \cite{salberger2018fredkin,salberger2017deformed,udagawa2017finite}, deformed models with entanglement phase transitions \cite{zhang2017novel,salberger2017deformed}, tensor-network and holographic interpretations \cite{alexander2019exact,Alexander2021HolographicMotzkin}, anomalous dynamics and symmetry structures \cite{Chen2017GaplessMotzkin,DellAnna2016ClusterDecomposition,DellAnna2019DynamicsMotzkinFredkin,McCarthy2024SubdiffusiveFredkin,Pronko2025PeriodicMotzkin}, and quantum-simulation proposals in programmable Rydberg arrays \cite{mukherjee2026quantum}. Despite these advances, its integrability remains largely unexplored: previous exact-solvability results are limited to the free Motzkin spin chain, obtained by removing the interaction term. {This free point was contained in the spin-1 XXC family introduced by Maassarani~\cite{maassarani1998xxc}, and was later studied directly in the Motzkin-chain setting through the Yang--Baxter structure and functional Bethe Ansatz~\cite{Tong2021ShorMovassagh,Hao2022ExactSO}.}


Our results are threefold. First, we prove that the full Motzkin spin chain is nonintegrable in the local-charge sense: apart from trivial charges and possible low-order symmetries, it admits no independent $k$-local conserved charges for $3\leq k \leq N/2$. Second, for the free Motzkin spin chain, whose Yang-Baxter structure is known, {we give the complete Motzkin-basis expansion of the boost-generated three-local charge and a compact bond-operator expression for the four-local member of the hierarchy.} Third, for the minimal models, obtained by isolating individual local terms, we show that the local conserved charges exist, but originate from Hilbert-space fragmentation rather than from an algebraic integrable hierarchy. {An interesting contrast is that the free Motzkin spin chain retains Hilbert-space fragmentation while supporting a Yang-Baxter integrable hierarchy, providing another realization of an integrable fragmented system.}

The remainder of this paper is organized as follows. In Sec.~\ref{sec:Motzkin_spin_chain}, we introduce the operator notation, review the algebraic integrability and nonintegrability criteria used throughout the paper, and define the Motzkin Hamiltonian and its constrained descendants. In Sec.~\ref{sec:nonintegrability_full}, we prove the nonintegrability of the full Motzkin spin chain. {In Sec.~\ref{sec:integrability_free}, we revisit the free Motzkin spin chain and construct explicit low-order representatives of its known boost-generated conserved-charge hierarchy.} In Sec.~\ref{sec:minimal_fragmentation}, we study the minimal Motzkin models, showing how their extensive conserved quantities arise from Hilbert-space fragmentation rather than algebraic integrability. We conclude in Sec.~\ref{sec:conclusion}. Detailed proofs and supplementary algebraic results are provided in the appendices.

\section{\label{sec:Motzkin_spin_chain} Motzkin spin chain and Integrability criteria}

We first introduce the notation and integrability criteria used in the following analysis in Sec.~\ref{sec:notations_and_criteria}. We then define the Motzkin Hamiltonian and introduce a convenient operator basis for the subsequent algebraic calculations in Sec.~\ref{sec:motzkin_hamiltonian_basis}.

\subsection{\label{sec:notations_and_criteria} Notations and integrability criteria}

In this subsection, we fix the notation used throughout the following analysis. We then summarize the two criteria employed in this work: Hokkyo's criterion for excluding local conserved charges and the boost criterion associated with the Reshetikhin condition. The former is used to establish nonintegrability in the sense of the absence of nontrivial local conserved charges \cite{hokkyo2025rigorous}. The latter is used to demonstrate integrability in the sense of the existence of an infinite hierarchy of local conserved charges \cite{Hokkyo2025IntegrabilityFA}.

\subsubsection{Notations}

We consider a periodic spin chain of length \(N\), with site indices understood modulo \(N\). The local Hilbert space at site \(j\) is denoted by \(\mathcal H_j\), and the corresponding one-site operator space is $\mathcal A_j=\operatorname{End}(\mathcal H_j)$. Its traceless subspace is denoted by
\begin{equation}
    \mathcal A_{0,j}
    =
    \{X_j\in \mathcal A_j\,|\,\operatorname{tr}X_j=0\}.
\end{equation}
For \(\ell\geq 2\), we define the space of operators with range \(\ell\) and left endpoint \(j\) by
\begin{equation}
    \mathcal A_j^{(\ell)}
    =
    \mathcal A_{0,j}
    \otimes
    \left(
    \bigotimes_{r=1}^{\ell-2}\mathcal A_{j+r}
    \right)
    \otimes
    \mathcal A_{0,j+\ell-1}.
\end{equation}
For \(\ell=1\), we set $\mathcal A_j^{(1)}=\mathcal A_{0,j}$. The traceless boundary factors ensure that the operator has range exactly \(\ell\), while the intermediate factors may include the identity.

For translationally invariant local models, we choose a site-independent {one-site basis set} \({\mathcal S}=\{I\}\cup{\mathcal S_0}\), where \({\mathcal S_0}\) is a basis of the traceless subspace \(\mathcal A_0\). A basis string of range \(\ell\) starting at site \(j\) is written as
\begin{equation}
    \mathbf A_j^{(\ell)}
    =
    A_j A_{j+1}\cdots A_{j+\ell-1},
\end{equation}
with $\mathbf A_j^{(\ell)}\in \mathcal A_j^{(\ell)}$, where the tensor product symbol has been omitted for simplicity. The boundary operators satisfy \(A_j\in{\mathcal S_0}\) and \(A_{j+\ell-1}\in{\mathcal S_0}\), while the intermediate operators satisfy \(A_{j+r}\in{\mathcal S}\) for \(1\le r\le \ell-2\).

We denote by \(\mathcal B^{(\ell)}\) the vector space spanned by sums of strictly \(\ell\)-site densities {without imposing translational invariance, and set \(\mathcal B^{(0)}=\mathbb{C}I\).} The space of at most \(k\)-local operators is then
\begin{align}
    \widetilde{\mathcal B}^{(k)}
    =
    \bigoplus_{\ell=0}^{k}\mathcal B^{(\ell)} .
\end{align}
For a local operator \(X\), its length is defined by
\begin{align}
    \mathrm{len}(X)
    =
    \min\{k\in\{0,1,\ldots,N\}\,|\,X\in \widetilde{\mathcal B}^{(k)}\}.
\end{align}
An operator \(Q\) is called \(k\)-local if \(\mathrm{len}(Q)=k\). The \(k\)-local operator $Q$ can have components with locality less than $k$, namely
\begin{align}
    Q=\sum_{\ell=0}^{k} Q^{(\ell)},\qquad
    Q^{(\ell)}\in \mathcal B^{(\ell)},\qquad
    Q^{(k)}\ne 0 .
\end{align}
A \(k\)-local conserved charge is a \(k\)-local operator satisfying \([Q,H]=0\), where $H$ is the Hamiltonian {and no translational invariance is imposed on \(Q\).}  Throughout this work we restrict the rigorous nonintegrability statements to the no-wrapping range \(k\le N/2\), where the support of a local operator can be unambiguously identified on a periodic chain.

\subsubsection{\label{sec:criterion_nonintegrability}Hokkyo's criterion for nonintegrability}

We now introduce the nonintegrability criterion used in this work.  Consider a nearest-neighbor Hamiltonian
\begin{align}
\label{eq:H_general_form}
    H=\sum_{j=1}^{N}\left(h^{(2)}_{j,j+1}+h^{(1)}_j\right),
\end{align}
where \(h^{(2)}_{j,j+1}\in \mathcal A_{0,j}\otimes \mathcal A_{0,j+1}\) is the two-site density and \(h^{(1)}_j\in\mathcal A_{0,j}\) is a possible one-site term. When there is no ambiguity, we also write \(h^{(2)}_{j} = h^{(2)}_{j,j+1}\). The criterion relies on two assumptions.

The first assumption is the injectivity condition \cite{hokkyo2025rigorous}.  The two-site density \(h^{(2)}_{j}\) is said to satisfy injectivity if
\begin{subequations}\label{injectivity_condition}
\begin{align}
    [X\otimes I,h^{(2)}_{j}]=0
    \quad &\Longrightarrow\quad X=0, \\
    [I\otimes Y,h^{(2)}_{j}]=0
    \quad &\Longrightarrow\quad Y=0 ,
\end{align}
\end{subequations}
where $X\in \mathcal A_{0,j}$ and $Y\in \mathcal A_{0,j+1}$. Equivalently, neither the left nor the right adjoint action induced by the interaction density has a nonzero traceless one-site kernel.  This condition guarantees that a potential $k$-local conserved charge has a unique predecessor $k-1$-local operator. 

The second assumption is the two-local conservation condition.  For \(k\ge 1\), define
\begin{align}\label{B_le_k}
    \mathcal B_{\le}^{(k)}(H)
    =
    \left\{
    X\in \mathcal B^{(k)}
    \,\middle|\,
    \mathrm{len}([X,H])\le k
    \right\}.
\end{align}
Thus, \(\mathcal B_{\le}^{(k)}(H)\) consists of strictly \(k\)-local operators whose commutator with \(H\) does not generate a genuine length-\((k+1)\) component.  For nearest-neighbor Hamiltonians, this highest-length component is generated only by the two-site density \(H^{(2)}=\sum_j h^{(2)}_{j}\), while the one-site term \(H^{(1)}=\sum_j h^{(1)}_{j}\) cannot increase the support length.

{
An important point is that Hokkyo's criterion concerns general local conserved charges and does not require the conserved operator itself to be translationally invariant. In the present work, the Hamiltonians are translationally invariant, so this symmetry can instead be used to resolve the full local-operator space into independent momentum sectors. Let \(T\) denote the one-site translation operator, with \(THT^{-1}=H\), and define
\begin{align}
    \mathcal B_z^{(k)}
    =
    \left\{
    X\in\mathcal B^{(k)}
    \,\middle|\,
    TXT^{-1}=zX
    \right\},
    \qquad z^N=1 .
\end{align}
The local-operator space then decomposes as
\begin{align}
    \mathcal B^{(k)}
    =
    \bigoplus_{z^N=1}\mathcal B_z^{(k)} .
\end{align}
Since the commutator with a translationally invariant Hamiltonian preserves lattice momentum, the same decomposition applies to \(\mathcal B_{\le}^{(k)}\). We therefore define
\begin{align}
    \mathcal B_{\le,z}^{(k)}
    =
    \mathcal B_{\le}^{(k)}
    \cap
    \mathcal B_z^{(k)} .
\end{align}
Equivalently, any local operator can be decomposed as \(Q=\sum_zQ_z\), and \([Q,H]=0\) implies \([Q_z,H]=0\) separately in each momentum sector. Hence, resolving all values of \(z\) is necessary to exclude local conserved quantities without imposing translational invariance on \(Q\).
}

{
Hokkyo's two-local condition is
\begin{align}\label{2-local_conservation_condition}
    \mathcal B_{\le}^{(2)}(H)=\mathbb C H^{(2)}.
\end{align}
For the translationally invariant systems considered here, we verify this full-space condition sector by sector in the equivalent form
\begin{align}\label{momentum_resolved_two_local_condition}
    \mathcal B_{\le,z}^{(2)}(H)
    =
    \begin{cases}
        \mathbb C H^{(2)}, & z=1,\\[1mm]
        0, & z\neq1 .
    \end{cases}
\end{align}
The \(z=1\) sector contains the translationally invariant Hamiltonian density, whereas the second line excludes any two-local predecessor in the nonzero-momentum sectors. Moreover, Hokkyo's locality isomorphisms are compatible with translation symmetry and therefore act independently within each momentum sector. Consequently, \(\mathcal B_{\le,z}^{(2)}=0\) for \(z\neq1\) implies \(\mathcal B_{\le,z}^{(k)}=0\) for all \(3\le k\le N/2\). Thus, all nonzero-momentum local conserved charges are already excluded at the two-local level, and only the zero-momentum sector requires the additional three-local test below.
}

Under the injectivity and two-local conservation conditions, one can propagate constraints on higher-local conserved charges down to the three-local level. The resulting criterion can be stated as follows \cite{hokkyo2025rigorous}.

\begin{theorem}\label{theorem:nonintegrability_criterion}
Suppose that the Hamiltonian \(H\) satisfies the injectivity condition \eqref{injectivity_condition} and the two-local conservation condition \eqref{2-local_conservation_condition}. If there exists no operator \(Q\) with \(\mathrm{len}(Q)=3\) such that
\begin{align}
\label{eq:len_2_local_conservation_condition}
    \mathrm{len}([Q,H])\le 2 ,
\end{align}
then the model possesses no \(k\)-local conserved charge for any \(3\le k\le N/2\). 
\end{theorem}

In the following sections, we apply this theorem by first verifying the two structural assumptions and then testing whether the relation \eqref{eq:len_2_local_conservation_condition} holds. For completeness, the technical details about Hokkyo's criterion are presented in Appendix \ref{sec_appendix:hokkyo_criterion_detail}.

\subsubsection{The Reshetikhin condition}

We next introduce the complementary integrability criterion based on the boost construction.  For nearest-neighbor Yang-Baxter integrable chains, the first nontrivial local conserved charge is closely related to the Reshetikhin condition.  In the standard boost framework, this condition states that the boost-generated three-local operator is itself conserved.

The boost operator is most naturally defined on the infinite chain as a formal generator of local densities \cite{tetelman1982lorentz}.  For a translationally invariant nearest-neighbor Hamiltonian in the form of Eq. \eqref{eq:H_general_form}, the standard boost is written formally as
\begin{align}
    B_H
    =
    \sum_{j\in\mathbb Z}
    j\left(h^{(2)}_{j}+h^{(1)}_j\right)
    + C ,
\end{align}
where \(C\) is an arbitrary translationally invariant one-local operator.  Starting from $Q^{(2)}=H$, one can recursively obtain
\begin{align}
    Q^{(n+1)}=[B_H,Q^{(n)}],\qquad n\ge 2 .
\end{align}
In particular, the first nontrivial boost-generated operator is $Q^{(3)}=[B_H,H]$. The Reshetikhin condition is the conservation of this operator, namely $[Q^{(3)},H]=0$.

A recent rigorous result shows that this single conservation law guarantees the whole local-charge hierarchy \cite{Hokkyo2025IntegrabilityFA}.
\begin{theorem}\label{theorem:Reshetikhin_integrability_criterion}
For the translationally invariant nearest-neighbor Hamiltonian \(H\), if the boost-generated operator \(Q^{(3)}=[B_H,H]\) is conserved, namely $[Q^{(3)},H]=0$, then every \(Q^{(n)}\) is a translationally invariant local conserved charge, and the family \(\{Q^{(n)}\}_{n\ge2}\) is mutually commuting.
\end{theorem}

We apply this theorem as a criterion for integrability in the local-charge sense. The reconstruction of a Yang-Baxter \(R\)-matrix is a separate problem. However, when an \(R\)-matrix is already known, the boost construction gives a concrete operator-level realization of the associated conserved-charge hierarchy.  On a finite periodic chain, the boost operator itself is not a translationally invariant periodic operator.  Therefore, finite-size charges are understood by first constructing the local densities on the infinite chain and then periodizing them over \(N\) sites in the no-wrapping range. Note that the failure of the Reshetikhin condition only excludes the existence of boost-generated local conserved charges, but does not necessarily imply the absence of other possible forms of local conserved charges. 

\subsection{\label{sec:motzkin_hamiltonian_basis}The Motzkin Hamiltonian and local operator bases}

The Motzkin spin chain is a spin-1 chain with nearest-neighbor interactions \cite{bravyi2012criticality,movassagh2016supercritical,Movassagh2017MotzkinEntanglement}. Consider the periodic boundary condition. At each site \(j\), the local Hilbert space \(\mathcal H_j\cong \mathbb C^3\) is spanned by the orthonormal basis $\{|u\rangle,|f\rangle,|d\rangle\}$. These states correspond to the three elementary steps of a Motzkin path: up, flat, and down.  In the ordered basis \((|u\rangle,|f\rangle,|d\rangle)\), they are represented as
\begin{align}
    |u\rangle=
    \begin{pmatrix}
        1\\0\\0
    \end{pmatrix},
    \qquad
    |f\rangle=
    \begin{pmatrix}
        0\\1\\0
    \end{pmatrix},
    \qquad
    |d\rangle=
    \begin{pmatrix}
        0\\0\\1
    \end{pmatrix}.
\end{align}

The periodic Motzkin Hamiltonian is a sum of nearest-neighbor frustration-free projectors,
\begin{align}\label{H_M}
    H_M
    =
    \sum_{j=1}^{N}
    \left(
        h_{\mathrm{free},j}^{\mathrm I}
        +
        h_{\mathrm{free},j}^{\mathrm{II}}
        +
        g h_{\mathrm{int},j}
    \right),
\end{align}
where \(g\) is the interaction strength.  The three local densities are
\begin{subequations}\label{Motzkin_projectors}
\begin{align}
    &h_{\mathrm{free},j}^{\mathrm I}
    =
    (|uf\rangle-|fu\rangle)(\langle uf|-\langle fu|), \\
    &h_{\mathrm{free},j}^{\mathrm{II}}
    =
    (|df\rangle-|fd\rangle)(\langle df|-\langle fd|), \\
    &h_{\mathrm{int},j}
    =
    (|ud\rangle-|ff\rangle)(\langle ud|-\langle ff|).
\end{align}
\end{subequations}
Here the two-site states refer to sites \(j\) and \(j+1\).  The two free terms generate the local exchanges $|uf\rangle\leftrightarrow |fu\rangle$ and $|df\rangle\leftrightarrow |fd\rangle$, while the interaction term implements the Motzkin move $|ud\rangle\leftrightarrow |ff\rangle$. Thus \(h_{\mathrm{int}}\) couples the two kinetic sectors and is responsible for the nontrivial interacting structure of the full Motzkin model.

To reflect the sparse structure of these projectors, we first introduce a convenient subspace Pauli notation.  The operators acting in the \((u,f)\) subspace are
\begin{subequations}\label{subspace_pauli_u}
\begin{align}
    I^u &= |u\rangle\langle u|+|f\rangle\langle f|, \\
    u^x &= |u\rangle\langle f|+|f\rangle\langle u|, \\
    u^y &= -i|u\rangle\langle f|+i|f\rangle\langle u|, \\
    u^z &= |u\rangle\langle u|-|f\rangle\langle f| ,
\end{align}
\end{subequations}
and the corresponding operators acting in the \((f,d)\) subspace are
\begin{subequations}\label{subspace_pauli_d}
\begin{align}
    I^d &= |f\rangle\langle f|+|d\rangle\langle d|, \\
    d^x &= |f\rangle\langle d|+|d\rangle\langle f|, \\
    d^y &= -i|f\rangle\langle d|+i|d\rangle\langle f|, \\
    d^z &= |f\rangle\langle f|-|d\rangle\langle d| .
\end{align}
\end{subequations}
In the ordered basis \((|u\rangle,|f\rangle,|d\rangle)\), these are obtained by embedding the \(2\times2\) identity and Pauli matrices into the upper-left \((u,f)\) block and lower-right \((f,d)\) block of the \(3\times3\) local Hilbert space.  With this notation, the three Motzkin projectors take the Heisenberg-like forms
\begin{subequations}\label{Hamiltonian_Iu_Id}
\begin{align}
    &h_{\mathrm{free},j}^{\mathrm I}
    =
    \frac{1}{2}
    \left(
        I_j^u I_{j+1}^u
        -
        u_j^x u_{j+1}^x
        -
        u_j^y u_{j+1}^y
        -
        u_j^z u_{j+1}^z
    \right), \\
    &h_{\mathrm{free},j}^{\mathrm{II}}
    =
    \frac{1}{2}
    \left(
        I_j^d I_{j+1}^d
        -
        d_j^x d_{j+1}^x
        -
        d_j^y d_{j+1}^y
        -
        d_j^z d_{j+1}^z
    \right), \\
    &h_{\mathrm{int},j}
    =
    \frac{1}{2}
    \left(
        I_j^u I_{j+1}^d
        -
        u_j^x d_{j+1}^x
        -
        u_j^y d_{j+1}^y
        -
        u_j^z d_{j+1}^z
    \right).
\end{align}
\end{subequations}
Such subspace notation is useful for displaying the local structure of the Hamiltonian, but it is not an independent operator basis.  In the diagonal sector, \(I^u\), \(I^d\), \(u^z\), and \(d^z\) are linearly dependent. 

\begin{table*}[t]
    \centering
    \caption{Commutation relations in the basis \({\mathcal S'}\). The entry in row \(a\) and column \(b\) is the commutator \([a,b]\).  Here \(I^u\) and \(I^d\) are related to the independent basis \({\mathcal S}\) by Eq.~\eqref{Iu_Id_decomposition}.}
    \renewcommand{\arraystretch}{1.5}
    \begin{tabular}{|c||cccc|cccc|cc|}
    \hline
        \diagbox{\(a\)}{\(b\)}
        & \(I^u\) & \(u^x\) & \(u^y\) & \(u^z\)
        & \(I^d\) & \(d^x\) & \(d^y\) & \(d^z\)
        & \(v\) & \(w\) \\
        \hline\hline
        \(I^u\)
        & \(0\) & \(0\) & \(0\) & \(0\)
        & \(0\) & \(i\,d^y\) & \(-i\,d^x\) & \(0\)
        & \(w\) & \(v\) \\

        \(u^x\)
        & \(0\) & \(0\) & \(2i\,u^z\) & \(-2i\,u^y\)
        & \(i\,u^y\) & \(w\) & \(-i\,v\) & \(i\,u^y\)
        & \(i\,d^y\) & \(d^x\) \\

        \(u^y\)
        & \(0\) & \(-2i\,u^z\) & \(0\) & \(2i\,u^x\)
        & \(-i\,u^x\) & \(-i\,v\) & \(-w\) & \(-i\,u^x\)
        & \(i\,d^x\) & \(-d^y\) \\

        \(u^z\)
        & \(0\) & \(2i\,u^y\) & \(-2i\,u^x\) & \(0\)
        & \(0\) & \(-i\,d^y\) & \(i\,d^x\) & \(0\)
        & \(w\) & \(v\) \\
        \hline

        \(I^d\)
        & \(0\) & \(-i\,u^y\) & \(i\,u^x\) & \(0\)
        & \(0\) & \(0\) & \(0\) & \(0\)
        & \(-w\) & \(-v\) \\

        \(d^x\)
        & \(-i\,d^y\) & \(-w\) & \(i\,v\) & \(i\,d^y\)
        & \(0\) & \(0\) & \(2i\,d^z\) & \(-2i\,d^y\)
        & \(-i\,u^y\) & \(-u^x\) \\

        \(d^y\)
        & \(i\,d^x\) & \(i\,v\) & \(w\) & \(-i\,d^x\)
        & \(0\) & \(-2i\,d^z\) & \(0\) & \(2i\,d^x\)
        & \(-i\,u^x\) & \(u^y\) \\

        \(d^z\)
        & \(0\) & \(-i\,u^y\) & \(i\,u^x\) & \(0\)
        & \(0\) & \(2i\,d^y\) & \(-2i\,d^x\) & \(0\)
        & \(w\) & \(v\) \\
        \hline

        \(v\)
        & \(-w\) & \(-i\,d^y\) & \(-i\,d^x\) & \(-w\)
        & \(w\) & \(i\,u^y\) & \(i\,u^x\) & \(-w\)
        & \(0\) & \(2(I^d-I^u)\) \\

        \(w\)
        & \(-v\) & \(-d^x\) & \(d^y\) & \(-v\)
        & \(v\) & \(u^x\) & \(-u^y\) & \(-v\)
        & \(2(I^u-I^d)\) & \(0\) \\
        \hline
    \end{tabular}
    \label{table:basis_commutator_relation}
\end{table*}

For commutator relations, it is also convenient to introduce the remaining off-diagonal generators connecting \(|u\rangle\) and \(|d\rangle\) as
\begin{align}\label{v_w_definition}
    v
    =
    \begin{pmatrix}
        0 & 0 & 1\\
        0 & 0 & 0\\
        1 & 0 & 0
    \end{pmatrix},
    \qquad
    w
    =
    \begin{pmatrix}
        0 & 0 & 1\\
        0 & 0 & 0\\
        -1 & 0 & 0
    \end{pmatrix}.
\end{align}
Here \(v\) is Hermitian, whereas \(w\) is anti-Hermitian, \(w^\dagger=-w\). We nevertheless keep \(w\) as a basis element for algebraic convenience.  If a physical conserved charge contains this generator, the Hermitian combination should be \(iw\). 

We denote the corresponding subspace basis by
\begin{align}\label{auxiliary_subspace_notation}
    {\mathcal S'}
    =
    \{I^u,u^x,u^y,u^z,I^d,d^x,d^y,d^z,v,w\}.
\end{align}
Although \({\mathcal S'}\) is overcomplete, it is compact and transparent for local commutator calculations.  The actual independent {one-site basis set} used in the linear-algebraic integrability tests is
\begin{align}\label{spin-1_basis}
    {\mathcal S}
    =
    \{I,u^x,u^y,u^z,d^x,d^y,d^z,v,w\},
\end{align}
where $I$ is the three-dimensional identity operator. The diagonal projectors are given by
\begin{subequations}\label{Iu_Id_decomposition}
\begin{align}
    I^u
    &=
    \frac{1}{3}
    \left(
        2I+u^z+2d^z
    \right), \\
    I^d
    &=
    \frac{1}{3}
    \left(
        2I-2u^z-d^z
    \right).
\end{align}
\end{subequations}
Table~\ref{table:basis_commutator_relation} lists the commutation relations in \({\mathcal S'}\).  In all final linear-algebraic tests, \(I^u\) and \(I^d\) are replaced using Eq.~\eqref{Iu_Id_decomposition}, so that the operator space is expressed in the independent basis \({\mathcal S}\).

We now rewrite the Hamiltonian densities in the independent basis \({\mathcal S}\).  {Substituting Eq.~\eqref{Iu_Id_decomposition} into Eq.~\eqref{Hamiltonian_Iu_Id} separates each density into identity, one-site, and two-site contributions. After omitting the identity term and using translationally equivalent density representatives under periodic boundary conditions, we obtain}
\begin{subequations}\label{Motzkin_Hamiltonian_sep}
\begin{align}
    &h_{\mathrm{free},j}^{\mathrm I}
    =
    \frac{1}{2}
    \bigg(
        -u^x_j u^x_{j+1}
        -u^y_j u^y_{j+1}
        -\frac{8}{9}u^z_j u^z_{j+1}
        +\frac{4}{9}d^z_j d^z_{j+1}
        \notag\\
    &\qquad
        +\frac{2}{9}u^z_j d^z_{j+1}
        +\frac{2}{9}d^z_j u^z_{j+1}
        +\frac{4}{9}u^z_j
        +\frac{8}{9}d^z_j
    \bigg), \\
    &h_{\mathrm{free},j}^{\mathrm{II}}
    =
    \frac{1}{2}
    \bigg(
        -d^x_j d^x_{j+1}
        -d^y_j d^y_{j+1}
        -\frac{8}{9}d^z_j d^z_{j+1}
        +\frac{4}{9}u^z_j u^z_{j+1}
        \notag\\
    &\qquad
        +\frac{2}{9}u^z_j d^z_{j+1}
        +\frac{2}{9}d^z_j u^z_{j+1}
        -\frac{8}{9}u^z_j
        -\frac{4}{9}d^z_j
    \bigg), \\
    &h_{\mathrm{int},j}
    =
    \frac{1}{2}
    \bigg(
        -u^x_j d^x_{j+1}
        -u^y_j d^y_{j+1}
        -\frac{10}{9}u^z_j d^z_{j+1}
        -\frac{4}{9}d^z_j u^z_{j+1}
        \notag\\
    &\qquad
        -\frac{2}{9}u^z_j u^z_{j+1}
        -\frac{2}{9}d^z_j d^z_{j+1}
        -\frac{2}{9}u^z_j
        +\frac{2}{9}d^z_j
    \bigg).
\end{align}
\end{subequations}
For comparison, Appendix~\ref{sec_appendix:other_basis} gives the Hamiltonian in two other standard spin-1 operator bases. Those forms are less sparse for the present Motzkin projectors, which is why the calculations below are carried out using the subspace notation \({\mathcal S'}\) together with the independent basis \({\mathcal S}\).

\section{\label{sec:nonintegrability_full} Nonintegrability of the Full Motzkin Spin Chain}

In this section, we prove the nonintegrability of the full Motzkin spin chain by applying Hokkyo's criterion, namely Theorem~\ref{theorem:nonintegrability_criterion}.  Throughout this section, we consider the full model with real nonzero coupling \(g\neq 0\).  The free point \(g=0\) is treated separately in the next section. The proof proceeds in two steps.  First, in Sec.~\ref{sec:two_conditions_full}, we verify the two structural assumptions required by Hokkyo's criterion: the injectivity condition and the two-local conservation condition.  Then, in Sec.~\ref{sec:test_nonintegrability_full}, we show that the three-local candidate cannot satisfy the required length constraint, therefore ruling out all $k$-local conserved charges with $3\leq k\leq N/2$. 

\subsection{\label{sec:two_conditions_full} Injectivity and the two-local conservation condition}

We first give a rigorous decomposition of the Motzkin Hamiltonian \eqref{H_M} into the one- and two-local parts, as follows
\begin{align}
    H_M
    =
    \sum_{j=1}^{N} h_j^{(2)}(g)
    +
    \sum_{j=1}^{N} h_j^{(1)}(g).
\end{align}
{Here, an additive constant has likewise been omitted.} The operator \(h_j^{(2)}(g)\) denotes the strictly two-site part of the local density and \(h_j^{(1)}(g)\) denotes the one-site part. Specifically, the two-local part of the Hamiltonian density has the coefficients
\begin{subequations}\label{diagonal_coefficients_full_sectionIII}
\begin{align}
    &c_{uu}=c_{dd}
    =
    -\frac{2+g}{9}, \\
    &c_{ud}
    =
    \frac{2-5g}{9}, \\
    &c_{du}
    =
    \frac{2(1-g)}{9},
\end{align}
\end{subequations}
where \(c_{uu}\), \(c_{ud}\), \(c_{du}\), and \(c_{dd}\) are the coefficients of \(u^z_j u^z_{j+1}\), \(u^z_j d^z_{j+1}\), \(d^z_j u^z_{j+1}\), and \(d^z_j d^z_{j+1}\), respectively.

We first verify the injectivity condition defined in Eq.~\eqref{injectivity_condition}, and establish the following lemma.
\begin{lemma}\label{lemma:full_motzkin_injectivity}
For the full Motzkin spin chain with \(g\neq0\), the strictly two-site density \(h_j^{(2)}(g)\) satisfies the injectivity condition:
\begin{subequations}
\begin{align}
    [X\otimes I,h_j^{(2)}(g)]=0
    \quad &\Longrightarrow\quad
    X=0, \\
    [I\otimes Y,h_j^{(2)}(g)]=0
    \quad & \Longrightarrow\quad
    Y=0, 
\end{align}
\end{subequations}
where $X\in\mathcal A_{0,j}$ and $Y\in\mathcal A_{0,j+1}$. 
\end{lemma}
\noindent
The proof is obtained by expanding a general traceless one-site operator in the independent basis {\(\mathcal S_0\)} and solving the resulting linear equations.  Both the left and right kernels of the adjoint action of \(h_j^{(2)}(g)\) are trivial for \(g\neq0\).  Therefore the full Motzkin Hamiltonian density probes the entire local traceless operator space and satisfies injectivity.

We next verify the two-local conservation condition, given by Eq. \eqref{2-local_conservation_condition}, and establish the following lemma. 
\begin{lemma}\label{lemma:full_motzkin_two_local_condition}
For the full Motzkin spin chain with \(g\neq0\), the two-local conservation condition holds:
\begin{align}
    \mathcal B_{\le}^{(2)}(H_M)=\mathbb C H_M^{(2)},
\end{align}
where $H_M^{(2)}=\sum_j h_j^{(2)}(g)$ is the two-local part of the Hamiltonian.
\end{lemma}
\noindent {The full momentum-resolved calculation and detailed proof are given in Appendix~\ref{sec_appendix:condition_2_full_Motzkin}.  Here we summarize the two mechanisms by which non-Hamiltonian two-local operators are excluded in the zero-momentum sector \(z=1\).}

First, most two-local basis operators generate isolated length-three terms that cannot be canceled by any other commutator.  For example, the operator \(w u^x\) gives, up to an irrelevant nonzero coefficient,
\begin{align}\label{cancellation_mechanism_1}
{\left[w_j u^x_{j+1},-\frac12u^y_{j+1}u^y_{j+2}\right]
=-i\,w_j u^z_{j+1}u^y_{j+2}.}
\end{align}
The resulting length-three operator \(w u^z u^y\) is isolated.  Hence the coefficient of \(w u^x\) in any element of \(\mathcal B_{\le}^{(2)}(H_M)\) must vanish.

Second, other two-local basis operators produce length-three structures that can also be generated by other commutators.  In this case one has to impose the full cancellation condition.  As a representative example, consider the term \(u^x u^y\).  The relevant contributions to \(u^x u^x u^z\) are
\begin{subequations}
\begin{align}
{\left[q_{u^x u^y}u^x_j u^y_{j+1},c_{uu}u^z_{j+1}u^z_{j+2}\right]
=2i c_{uu}q_{u^x u^y}u^x_j u^x_{j+1}u^z_{j+2},}
\\
{\left[q_{u^x u^y}u^x_j u^y_{j+1},c_{du}d^z_{j+1}u^z_{j+2}\right]
=-i c_{du}q_{u^x u^y}u^x_j u^x_{j+1}u^z_{j+2}.}
\end{align}
\end{subequations}
{Note that the coefficient of \(u^x_j u^x_{j+1}u^z_{j+2}\) also receives a contribution from the two-local candidate \(w_j u^z_{j+1}\). As shown in Appendix~C, however, \(q_{w u^z}=0\) follows from an isolation argument analogous to that of Eq.~\eqref{cancellation_mechanism_1}, so this additional contribution vanishes.} Using Eq.~\eqref{diagonal_coefficients_full_sectionIII}, their net coefficient is
\begin{equation}
    i(2c_{uu}-c_{du})q_{u^x u^y}
    =
    -\frac{2i}{3}q_{u^x u^y}.
\end{equation}
Therefore the length-three term cannot be canceled unless \(q_{u^x u^y}=0\). Solving the complete length-three cancellation equations for a general two-site operator \(A^{(2)}\in\mathcal B^{(2)}\), one finds a one-dimensional solution space generated by \(H_M^{(2)}\).  This proves Lemma \ref{lemma:full_motzkin_two_local_condition}.

\subsection{\label{sec:test_nonintegrability_full} Absence of local conserved charges of full Motzkin spin chain}

Having established Lemmas~\ref{lemma:full_motzkin_injectivity} and \ref{lemma:full_motzkin_two_local_condition}, we can apply Theorem~\ref{theorem:nonintegrability_criterion}.  Since \(\mathcal B_{\le}^{(2)}(H_M)=\mathbb C H_M^{(2)}\), any candidate three-local conserved charge can be normalized so that its strictly three-local component is
\begin{align}
    Q_{\mathrm{top}}^{(3)}
    =
    \sum_{j}
    [h_j^{(2)}(g),h_{j+1}^{(2)}(g)] .
\end{align}
The four-local terms in the commutator of this leading part with \(H_M\) cancel by construction.  Therefore, the remaining question is whether one can add a two-local compensation operator to remove all length-three residual terms.

Thus the nonintegrability test reduces to asking whether there exists a general translationally invariant two-local operator
\begin{equation}
    A^{(2)}=\sum_j A_j^{(2)},
\end{equation}
where $A_j^{(2)}\in \mathcal A_{0,j}\otimes \mathcal A_{0,j+1}$, such that
\begin{align}\label{concrete_criterion}
    \mathrm{len}
    \left(
    \left[
        \sum_j
        \left(
            [h_j^{(2)}(g),h_{j+1}^{(2)}(g)]
            +
            A_j^{(2)}
        \right),
        H_M
    \right]
    \right)
    \le 2 .
\end{align}
Here \(A^{(2)}\) is not assumed to belong to \(\mathcal B_{\le}^{(2)}(H_M)\); it is a general two-local compensation term.  One-local terms are omitted because they cannot affect the length-three obstruction. After detailed enumeration of all relevant commutators, we find that the cancellation conditions for different length-three residual operators are incompatible.  Therefore no such \(A^{(2)}\) exists, and the three-local candidate cannot satisfy the required length constraint. By Theorem~\ref{theorem:nonintegrability_criterion}, we arrive at the main result of this section.
\begin{theorem}\label{theorem:full_motzkin_nonintegrability}
For real \(g\neq0\), the full Motzkin spin chain \(H_M\) has no nontrivial \(k\)-local conserved charges for $3\le k\le N/2$. Thus the full Motzkin spin chain is nonintegrable in the sense of absence of nontrivial local conserved charges.
\end{theorem}
\noindent
The detailed calculations of all relevant commutators are given in Appendix~\ref{sec_appendix:nonintegrabiility_full_Motzkin}. We summarize the proof here.

{
We focus on the two three-local operators \(u^x_j u^x_{j+1}v_{j+2}\) and \(u^x_j d^x_{j+1}v_{j+2}\). For the first operator, summing all contributions generated by \([Q_{\mathrm{top}}^{(3)},H_M]\), as listed in Eqs.~\eqref{commutator_uxuxv}, gives the coefficient \(g/2\). Among the general two-local compensation terms, only \(q_{wv}w_{j+1}v_{j+2}\) can contribute to the same three-local operator, through Eq.~\eqref{compensation_uxuxv}, with coefficient \(-gq_{wv}/2\). Therefore the cancellation of \(u^x_j u^x_{j+1}v_{j+2}\) requires
\begin{equation}
    \frac{g}{2}
    -
    \frac{g}{2}q_{wv}
    =
    0,
    \label{relation_uxuxv}
\end{equation}
which, for \(g\neq0\), gives
\begin{equation}
    q_{wv}=1.
    \label{qwv_from_uxuxv}
\end{equation}
}

{
We next consider \(u^x_j d^x_{j+1}v_{j+2}\). As shown in Eqs.~\eqref{commutator_uxdxv}, all contributions from \([Q_{\mathrm{top}}^{(3)},H_M]\) cancel exactly. The same compensation coefficient \(q_{wv}\), however, generates this operator through Eq.~\eqref{compensation_uxdxv}, with coefficient \(q_{wv}/2\). Its cancellation therefore requires
\begin{equation}
    \frac{1}{2}q_{wv}=0,
    \label{relation_uxdxv}
\end{equation}
which gives \(q_{wv}=0\). This requirement is incompatible with Eq.~\eqref{qwv_from_uxuxv}. Therefore no two-local compensation term can remove all three-local components of \([Q_{\mathrm{top}}^{(3)}+A^{(2)},H_M]\). Hence Eq.~\eqref{concrete_criterion} cannot be satisfied for any \(g\neq0\), which proves Theorem~\ref{theorem:full_motzkin_nonintegrability}.
}

\section{\label{sec:integrability_free}Integrable structure of the free Motzkin spin chain}

In this section we study the free Motzkin spin chain, obtained from the full Motzkin Hamiltonian by setting the interaction strength to zero \cite{Tong2021ShorMovassagh,Hao2022ExactSO}. We write 
\begin{equation}
    H_{\mathrm{free}} = H_M(g=0)
    =
    \sum_{j=1}^{N} \left(h_{\mathrm{free},j}^{\mathrm I}
    +
    h_{\mathrm{free},j}^{\mathrm {II}}\right).
    \label{eq:H_free_total}
\end{equation}
The interaction term \(h_{\mathrm{int},j}\), which implements the local Motzkin move \(|ud\rangle \leftrightarrow |ff\rangle\), is absent. Hence the local dynamics is generated only by the two kinetic exchange processes \(|uf\rangle \leftrightarrow |fu\rangle\) and \(|df\rangle \leftrightarrow |fd\rangle\).

{
The free Motzkin chain is not an isolated Yang--Baxter integrable point. It can be obtained as a spin-1 special case of the XXC family introduced by Maassarani~\cite{maassarani1998xxc}, whose Yang--Baxter integrability was established within the quantum inverse scattering framework. The XXC construction was subsequently generalized in Refs.~\cite{maassarani1999multiplicityAm,maassarani1999fusion}, while later works studied the same integrable point directly in the Motzkin-chain setting~\cite{Tong2021ShorMovassagh,Hao2022ExactSO}.}

{Accordingly, our purpose in this section is not to re-establish the integrability of the free model, but to give the complete Motzkin-basis expansion of its three-local charge and a compact bond-operator expression for its four-local charge, and to clarify their structure. In Sec.~\ref{subsec:free_low_order}, we first identify the one- and two-local conserved charges and the associated local symmetries. In Sec.~\ref{subsec:free_boost}, we explicitly construct the first nontrivial boost-generated local charges, providing a direct operator-level realization of the known Yang--Baxter hierarchy. Finally, in Sec.~\ref{subsec:free_structure}, we relate the structure of these charges to the XXC embedding and its XXX-like reduction, and discuss its connection with the Hilbert-space fragmentation of the free Motzkin chain.
}

\subsection{\label{subsec:free_low_order}Low-order conserved charges}

A direct construction gives four independent one-local translationally invariant conserved charges of the free Motzkin spin chain, namely 
\begin{align}
\label{eq:free_one_local_charges}
    &Q^{(1)}_{u^z}=\sum_j u^z_j, &Q^{(1)}_{d^z}=\sum_j d^z_j,\nonumber\\
    &Q^{(1)}_w=\sum_ji w_j, &Q^{(1)}_v=\sum_j v_j.
\end{align}
Here \(w^\dagger=-w\), so \(iw\) is Hermitian. 

{
These one-local charges have a simple interpretation in terms of the XXC symmetry. For the spin-1 XXC specialization corresponding to the free Motzkin chain, the local symmetry algebra reduces to \(\mathfrak{su}(2)\oplus\mathfrak{u}(1)\) \cite{maassarani1998xxc,maassarani1999multiplicityAm}. In the Motzkin basis, the three generators
\begin{equation}
    \sum_j v_j,\qquad
    \sum_j i w_j,\qquad
    \sum_j\left(u^z_j+d^z_j\right)
\end{equation}
generate the \(\mathfrak{su}(2)\) rotations within the \(\{|u\rangle,|d\rangle\}\) subspace, while the independent combination \(\sum_j(u^z_j-d^z_j)\), up to normalization and an identity contribution, provides the corresponding \(\mathfrak{u}(1)\) generator. Thus the four one-local conserved charges in Eq.~\eqref{eq:free_one_local_charges} give a direct Motzkin-basis realization of the standard XXC local symmetry.
}

The strictly two-local part of the Hamiltonian is also conserved. To see this, decompose
\begin{equation}
    H_{\mathrm{free}}
    =
    H_{\mathrm{free}}^{(2)}
    +
    H_{\mathrm{free}}^{(1)},
    \label{eq:Hfree_decomposition}
\end{equation}
where \(H_{\mathrm{free}}^{(2)}\) is the strictly two-site part in the independent traceless basis and \(H_{\mathrm{free}}^{(1)}\) is the one-site part. From the explicit form of the free Hamiltonian, the one-site part belongs to the span of \(Q^{(1)}_{u^z}\) and \(Q^{(1)}_{d^z}\). Therefore
\begin{equation}
    [H_{\mathrm{free}}^{(1)},H_{\mathrm{free}}]=0 .
\end{equation}
Since \([H_{\mathrm{free}},H_{\mathrm{free}}]=0\), it follows immediately that
\begin{equation}
    [H_{\mathrm{free}}^{(2)},H_{\mathrm{free}}]=0 .
    \label{eq:Hfree2_conserved}
\end{equation}
Thus \(H_{\mathrm{free}}^{(2)}\) provides a strict two-local conserved charge. This low-order structure only serves to clarify the local symmetries of the free point.

\subsection{\label{subsec:free_boost}Boost-generated local conserved charges}

Throughout this subsection we use the original bond density
\(h_j=h^\mathrm{I}_{\mathrm{free},j}+h^\mathrm{II}_{\mathrm{free},j}\) of Eq.~\eqref{Hamiltonian_Iu_Id}, without redistributing its one-site contributions. We now construct the first nontrivial boost-generated local charge of the free Motzkin spin chain. The boost operator is used in its standard infinite-chain sense, defined as
\begin{equation}
    B_{\mathrm{free}}
    =
    \sum_{j\in\mathbb Z} j h_j .
    \label{eq:boost_free_infinite}
\end{equation}
This object should be regarded as a formal generator of local densities rather than as a finite periodic operator. In particular, the naive finite sum \(\sum_{j=1}^{N} j h_j\) is not a translationally invariant operator on a periodic chain and its commutator with \(H_{\mathrm{free}}\) contains boundary terms.

The local density generated by the infinite-chain boost is, up to an overall sign convention,
\begin{equation}
    q^{(3)}_j
    =
    [h_j,h_{j+1}],
    \label{eq:q3_free_density}
\end{equation}
which is supported on sites \(j,j+1,j+2\), with possible lower-local components after rewriting the density in the independent traceless basis. For a finite periodic chain we do not use the finite boost itself. Instead, we periodize the local density in Eq.~\eqref{eq:q3_free_density} and define
\begin{equation}
    Q^{(3)}_{\mathrm{free}}
    =
    \sum_{j=1}^{N} q^{(3)}_j
    =
    \sum_{j=1}^{N} [h_j,h_{j+1}],
    \label{eq:Q3_free_periodized}
\end{equation}
where all site labels are understood modulo \(N\). Since \(h_j\) is Hermitian, \(Q^{(3)}_{\mathrm{free}}\) is anti-Hermitian with the above convention. The corresponding Hermitian conserved charge is \(iQ^{(3)}_{\mathrm{free}}\), up to an overall real normalization. Direct calculation shows that
\begin{equation}
    [Q^{(3)}_{\mathrm{free}},H_{\mathrm{free}}]=0 .
    \label{eq:Q3_free_conservation}
\end{equation}
The calculation details can be found in Appendix~\ref{sec_appendix:Q3_free_Motzkin}. The lower-local terms appearing in the explicit expansion are not added as independent compensation terms. Instead they are generated automatically by the commutator \([h_j,h_{j+1}]\) once the density is expressed in the independent operator basis. 

{
Equation~\eqref{eq:Q3_free_conservation} is precisely the Reshetikhin condition for the free Motzkin spin chain in the boost formulation. According to Theorem~\ref{theorem:Reshetikhin_integrability_criterion}, we obtain the same result that the free Motzkin spin chain is integrable. The standard boost construction therefore generates an infinite hierarchy of mutually commuting local conserved charges. On the infinite chain, this hierarchy can be written as
\begin{equation}
    Q^{(2)}=H_{\mathrm{free}},
    \qquad
    Q^{(n+1)}=[B_{\mathrm{free}},Q^{(n)}],
    \qquad n\geq 2 ,
    \label{eq:boost_recursion_free}
\end{equation}
up to conventional normalizations and redefinitions by lower-order conserved charges.
}

{
The charge \(Q_{\mathrm{free}}^{(3)}\) above is the first nontrivial member of this hierarchy. Applying the boost construction once more, the short reduction uses the local identities
\begin{align*}
[h_j,[h_j,h_{j+1}]]
 &=2\{h_j,h_{j+1}\}-2h_j,\\
[h_{j+1},[h_j,h_{j+1}]]
 &=2h_{j+1}-2\{h_j,h_{j+1}\}.
\end{align*}
Combining these contributions with those from the two adjacent end bonds gives the next charge, which can be chosen as
\begin{equation}
    Q_{\mathrm{free}}^{(4)}
    =
    \sum_j
    \left(
        \left[h_j,[h_{j+1},h_{j+2}]\right]
        +
        \{h_j,h_{j+1}\}
    \right),
    \label{eq:Q4_free}
\end{equation}
which satisfies \([Q_{\mathrm{free}}^{(4)},H_{\mathrm{free}}]=0\). {With the same normalization and sign conventions, the corresponding formal infinite-chain relation is \([B_{\mathrm{free}},Q^{(3)}_{\mathrm{free}}]=-2Q^{(4)}_{\mathrm{free}}\); its local density is then periodized on a finite chain.} When rewritten in the independent Motzkin operator basis, \(Q_{\mathrm{free}}^{(4)}\) contains a maximal four-site component together with lower-range contributions generated automatically by the local operator algebra.}

{
In obtaining the compact form in Eq.~\eqref{eq:Q4_free}, we use the Temperley--Lieb algebra satisfied by the free-Motzkin bond densities \cite{nichols2006temperley,Hao2022ExactSO}. At the level of this bond algebra, the boost recursion provides a systematic way to organize higher conserved charges as combinations of products of local Hamiltonian densities before expanding them in the Motzkin operator basis. Similar operator-structure and coefficient recursions have been used to construct explicit local conserved quantities in other integrable models \cite{PhysRevLett.125.090602_XYZ,PhysRevLett.131.256704_Hubbard}. This suggests a systematic higher-order construction for the free Motzkin chain, although obtaining a closed formula for every individual Motzkin-basis coefficient at arbitrary range is beyond the scope of the present work.
}

{
\subsection{\label{subsec:free_structure}
Structure of the local charges and Hilbert-space fragmentation}}

{
The explicit three- and four-local conserved charges constructed above exhibit a characteristic internal structure that is not apparent from the boost recursion alone. We now discuss this structure and relate it to the simple exchange dynamics of the free Motzkin chain.
}

{
For the three-local charge, it is useful to separate the contributions associated with the two kinetic sectors from the mixed terms:
\begin{equation}
    Q_{\mathrm{free}}^{(3)}
    =
    \sum_j
    \left(
        J_{u,j}
        +
        J_{d,j}
        +
        C_{ud,j}
        +
        C_{du,j}
    \right),
    \label{eq:Q3_free_structural_decomposition}
\end{equation}
where
\begin{subequations}
\begin{align}
    J_{u,j}
    &=
    [h_{\mathrm{free},j}^{\mathrm I},
     h_{\mathrm{free},j+1}^{\mathrm I}],
    &
    J_{d,j}
    &=
    [h_{\mathrm{free},j}^{\mathrm {II}},
     h_{\mathrm{free},j+1}^{\mathrm {II}}],
    \\
    C_{ud,j}
    &=
    [h_{\mathrm{free},j}^{\mathrm I},
     h_{\mathrm{free},j+1}^{\mathrm {II}}],
    &
    C_{du,j}
    &=
    [h_{\mathrm{free},j}^{\mathrm {II}},
     h_{\mathrm{free},j+1}^{\mathrm I}].
\end{align}
\end{subequations}
The terms \(J_{u,j}\) and \(J_{d,j}\) have the same current-type structure as the boost-generated three-local charge of the spin-\(1/2\) XXX chain, embedded respectively in the \((u,f)\) and \((f,d)\) subspaces \cite{Grabowski1994QuantumIntegrals}. The free Motzkin chain is not, however, a direct sum of two independent XXX chains, since the two subspaces share the same flat state \(|f\rangle\). Consequently, the mixed commutators \(C_{ud,j}\) and \(C_{du,j}\) do not vanish and generate the additional crossing terms in the full Motzkin charge. The explicit expressions are given in Appendix~\ref{sec_appendix:Q3_free_Motzkin}.
}

{
The same separation between pure-sector and mixed contributions persists for the next member of the hierarchy. Schematically,
\begin{equation}
    Q_{\mathrm{free}}^{(4)}
    =
    Q_{u}^{(4)}
    +
    Q_{d}^{(4)}
    +
    Q_{\mathrm{cross}}^{(4)},
    \label{eq:Q4_free_structural_decomposition}
\end{equation}
where the first two contributions contain operators confined to the embedded \((u,f)\) and \((f,d)\) sectors, respectively, while \(Q_{\mathrm{cross}}^{(4)}\) collects the mixed terms. In contrast to \(Q_{\mathrm{free}}^{(3)}\), however, the nested commutators in \(Q_{\mathrm{free}}^{(4)}\) generate a larger set of four-site and lower-range operator strings, so that no comparably simple XXX current-type expression emerges. Nevertheless, its decomposition still reflects the same distinction between contributions associated with the two kinetic sectors and those coupling them.
}

{
A simple way to understand this structural similarity with the XXX chain is to ignore the distinction between the two Motzkin states \(|u\rangle\) and \(|d\rangle\) and regard them as a single effective state. The three-state local space is then reduced to a binary one distinguishing \(|f\rangle\) from the \(\{|u\rangle,|d\rangle\}\) sector, and the two exchange processes \(|uf\rangle\leftrightarrow|fu\rangle\) and \(|df\rangle\leftrightarrow|fd\rangle\) reduce to the same effective spin-\(1/2\) XXX-like exchange process. This explains why the pure-sector contributions to the Motzkin conserved charges closely resemble those of the XXX chain. The distinction between \(u\) and \(d\), which is discarded in this binary reduction, is retained in the full three-state model and gives rise to the additional mixed terms. A related effective binary description of XXC dynamics has been discussed in Ref.~\cite{matsui2024boundary}. Relatedly, Ref.~\cite{matsui2024exactly} constructed a one-parameter family of spin-\(1\) Hamiltonians in which the XXC model appears at the Yang-Baxter-integrable point, while the nonintegrable deformations retain a Bethe-Ansatz-solvable subspace carrying the spectrum of the spin-\(1/2\) XXX chain. At the algebraic level, this reduction is also consistent with a noninvertible intertwining relation between the corresponding free-Motzkin and spin-\(1/2\) XXX \(R\)-matrix representatives, whose explicit form is given in Appendix~\ref{sec_appendix:Motzkin_XXX_intertwiner}.
}

{
The effective binary reduction discussed above ignores the distinction between the \(u\) and \(d\) states. In the full free Motzkin dynamics, however, this distinction is subject to a simple kinetic constraint. The only allowed local moves are
\begin{equation}
    |uf\rangle\leftrightarrow|fu\rangle,
    \qquad
    |df\rangle\leftrightarrow|fd\rangle,
\end{equation}
and neither process changes the relative ordering of the \(u\) and \(d\) states. Consequently, for any computational-basis configuration, deleting all occurrences of \(f\) leaves an invariant sequence of \(u\) and \(d\). This sequence is the irreducible string associated with the fragmented dynamics \cite{matsui2024boundary,katsura2025weak,padmanabhan2026universal}. Under periodic boundary conditions, the conserved label is understood as the corresponding cyclic equivalence class of the \(u/d\) sequence.
}

{
Different irreducible strings cannot be connected by the Hamiltonian and therefore label dynamically disconnected Krylov sectors. The irreducible-string construction thus provides an analytic characterization of the Hilbert-space fragmentation of the free Motzkin chain, rather than merely a finite-size block decomposition. Together with its established Yang--Baxter integrability, this places the free Motzkin chain among the known examples in which integrability and Hilbert-space fragmentation coexist \cite{matsui2024boundary,katsura2025weak}. In this picture, the effective binary reduction introduced above explains the XXX-like structure of the local conserved charges, while the retained \(u/d\) sequence provides the additional conserved information that distinguishes the fragmented sectors.
}

\section{\label{sec:minimal_fragmentation}
Fragmentation-induced conserved charges in minimal Motzkin models}

Having studied the full and free Motzkin spin chains, we now push the kinetic constraints to their extreme limit by isolating the three elementary local projectors as independent Hamiltonians. We define three minimal Motzkin models as follows
\begin{equation}
    H_{\mathrm{I}}
    =
    \sum_j h_{\mathrm{free},j}^{\mathrm I},
    \quad
    H_{\mathrm{II}}
    =
    \sum_j h_{\mathrm{free},j}^{\mathrm {II}},
    \quad
    H_{\mathrm{int}}
    =
    \sum_j h_{\mathrm{int},j}.
    \label{eq:minimal_Hamiltonians}
\end{equation}
For simplicity, we also denote the Hamiltonian densities of $H_{\mathrm{I}}$ and $H_{\mathrm{II}}$ as $h^{\mathrm{I}}_{j}$ and $h^\mathrm{II}_{j}$. The kinetic models \(H_{\mathrm I}\) and \(H_{\mathrm {II}}\) retain only one of the two exchange processes, $|uf\rangle \leftrightarrow |fu\rangle$ and $|df\rangle \leftrightarrow |fd\rangle$, respectively. The pure interaction model \(H_{\mathrm{int}}\) instead keeps only the correlated Motzkin move $|ff\rangle \leftrightarrow |ud\rangle$. These models are therefore much more constrained than either the full Motzkin spin chain or the free Motzkin spin chain.

We first present the low-order conserved charges of the minimal models in Sec.~\ref{subsec:minimal_low_order}. Then we show in Sec.~\ref{subsec:minimal_boost_failure} that the standard boost-generated three-local charge fails to be conserved, which rules out the existence of a boost-generated local-charge hierarchy. However, in Sec. \ref{subsec:minimal_fragmentation_charges}, we demonstrate that the minimal models possess abundant local conserved charges that are supported by frozen local configurations and dynamical blockades, which are the hallmark of fragmentation-induced conservation laws.


\subsection{\label{subsec:minimal_low_order}
Low-order conserved charges}

For \(H_{\mathrm I}\), a direct calculation gives four independent translationally invariant one-local charges,
\begin{align}
\label{eq:one_local_HI}
    Q^{(1)}_{u^z} &= \sum_j u^z_j, \quad Q^{(1)}_{d^z} = \sum_j d^z_j, \nonumber\\
    Q^{(1)}_{u^x} &= \sum_j u^x_j, \quad Q^{(1)}_{u^y} = \sum_j u^y_j.
\end{align}
Compared with the free Motzkin spin chain, the transverse charges \(Q^{(1)}_{u^x}\) and \(Q^{(1)}_{u^y}\) become conserved because the \(d\) state is completely frozen and the active \(u\)-\(f\) sector acquires an emergent \(SU(2)\)-like symmetry. Under the exchange \(u\leftrightarrow d\), the corresponding one-local charges of \(H_{\mathrm {II}}\) are given by the densities $d^z_j$, $u^z_j$, $d^x_j$, and $d^y_j$.

For the pure interaction model \(H_{\mathrm{int}}\), the independent one-local conserved charge is
\begin{equation}
    Q^{(1)}_{\mathrm{int}}
    =
    \sum_j (u^z_j+d^z_j).
    \label{eq:one_local_Hint}
\end{equation}
The individual \(u^z\) and \(d^z\) charges are no longer separately conserved, because the local move \(|ff\rangle\leftrightarrow |ud\rangle\) creates or annihilates the \(u\) and \(d\) excitations in a correlated way. Their sum, however, is conserved. Equivalently, \(u^z+d^z=\mathrm{diag}(1,0,-1)\) is the standard spin-1 \(S^z\) operator, and the Motzkin move preserves the total \(S^z\).

We next consider representative two-local charges. For \(H_{\mathrm{int}}\), we find the strict two-local conserved charge
\begin{multline}
    Q^{(2)}_{\mathrm{int}}=
    \sum_j
    \Big(
        u^x_j d^x_{j+1}
        +
        u^y_j d^y_{j+1}
        \\
        -
        \frac{2}{3} u^z_j u^z_{j+1}
        -
        \frac{2}{3} u^z_j d^z_{j+1}
        -
        \frac{2}{3} d^z_j d^z_{j+1}
    \Big).
    \label{eq:two_local_Hint}
\end{multline}
The existence of these low-order conserved charges already illustrates the central feature of the minimal models: local conservation laws are abundant, but their origin is tied to severe kinetic restrictions.

\subsection{\label{subsec:minimal_boost_failure}
Failure of the standard boost-generated charge}

We now examine whether the minimal kinetic model \(H_{\mathrm I}\) supports the standard Reshetikhin condition. The boost-generated three-local candidate is
\begin{multline}
    Q^{(3)}_{\mathrm b,I}
    =
    \sum_j
    [h^{\mathrm I}_j,h^{\mathrm I}_{j+1}]
    \\
    =
    \sum_j \frac{i}{2}
    \Big(
        u^x_j u^z_{j+1} u^y_{j+2}
        -
        u^y_j u^z_{j+1} u^x_{j+2}
        -
        u^x_j u^y_{j+1} u^z_{j+2}
        \\
        +
        u^y_j u^x_{j+1} u^z_{j+2}
        -
        u^z_j u^x_{j+1} u^y_{j+2}
        +
        u^z_j u^y_{j+1} u^x_{j+2}
    \Big).
    \label{eq:Q3_boost_HI}
\end{multline}
We find that \(Q^{(3)}_{\mathrm b,I}\) is not conserved and cannot be completed into a conserved charge by adding a two-local compensation term. The explicit cancellation equations are given in Appendix~\ref{sec_appendix:Reshetikhin_condition_minimal}. In particular, the length-three residual contains the terms
\begin{gather}
    I^u_j u^x_{j+1} u^x_{j+2},
    \qquad
    I^u_j u^y_{j+1} u^y_{j+2},
    \qquad
    I^u_j u^z_{j+1} u^z_{j+2},
    \nonumber\\
    -u^x_j u^x_{j+1} I^u_{j+2},
    \qquad
    -u^y_j u^y_{j+1} I^u_{j+2},
    \qquad
    -u^z_j u^z_{j+1} I^u_{j+2}.
    \label{eq:residual_minimal_I}
\end{gather}
Rewriting $I^u$ in the independent basis specified in Eq. \eqref{Iu_Id_decomposition}, one finds, among others, the diagonal residual strings
\begin{equation}
    \frac{2}{3}d^z_j u^z_{j+1}u^z_{j+2},
    \qquad
    -\frac{2}{3}u^z_j u^z_{j+1}d^z_{j+2}.
    \label{eq:diagonal_obstruction_HI}
\end{equation}
These terms lie outside the image of the length-three map generated by commuting a general two-local operator with \(H_{\mathrm I}\). Hence no two-local compensation \(A^{(2)}\) can remove the obstruction. More detailed calculations can be found in Appendix~\ref{sec_appendix:Reshetikhin_condition_minimal}.

This result should not be interpreted as a proof that \(H_{\mathrm I}\) has no local conserved charges. Indeed, the following subsection shows the opposite. Rather, Eq.~\eqref{eq:diagonal_obstruction_HI} shows that the conserved quantities of the minimal kinetic model are not generated by the standard boost operator construction. The model \(H_{\mathrm {II}}\) has the same obstruction by the symmetry \(u\leftrightarrow d\).

\subsection{\label{subsec:minimal_fragmentation_charges}
Fragmentation-induced local conserved charges}


Although the standard boost-generated candidate fails, the minimal kinetic models possess many local conserved charges. This situation is closely related to HSF, where local kinetic constraints decompose the Hilbert space into many dynamically disconnected Krylov sectors. Similar mechanisms have been studied in spin-1 PXP models~\cite{mukherjee2021constraint}, dipole-conserving models~\cite{lydzba2024local}, and Fredkin-type chains~\cite{langlett2021hilbert}. {Starting from 3-local conserved charges, in this section, we show that several of them belong to families extending to arbitrary finite support. Our purpose is not to classify the full local commutant, but to exhibit representative families whose conservation has a direct interpretation in terms of HSF.}

For \(H_{\mathrm I}\), the first representative three-local conserved charge is
\begin{equation}
    Q^{(3)}_{Z}
    =
    \sum_j Z_j Z_{j+1} Z_{j+2},
    \quad
    Z_j
    =
    \frac{1}{2}u^z_j+d^z_j.
    \label{eq:Q3_Z_factorized}
\end{equation}
The operator $Z_j=\mathrm{diag}(1/2, 1/2, -1)$ is proportional to the identity within the \(u\)-\(f\) subspace and distinguishes only the frozen \(d\) state. Therefore, we have
\begin{equation}
    {[Z_j,H_{\mathrm I}]=0
    \qquad \forall j,}
\end{equation}
which immediately implies the conservation of \(Q^{(3)}_{Z}\). {More generally, this construction gives a conserved charge of every length \(\ell\ge1\):
\begin{equation}
\begin{aligned}
        Q_Z^{(\ell)}
        &=
        \sum_j\prod_{r=0}^{\ell-1}Z_{j+r},
        \qquad
        \ell\ge1 .
    \end{aligned}
\end{equation}
This structure is closely related to the irreducible-string description of fragmented XXC dynamics: for \(H_{\mathrm I}\), the \(d\) state is fixed site by site, rather than only through the conserved relative ordering of the internal sequence. The charges \(Q_Z^{(\ell)}\) probe finite-range correlations of this frozen pattern and therefore originate from fragmentation rather than from a boost hierarchy.}

The same frozen state also generates a second, distinct class of charges by dynamically isolating finite regions of the chain. Define
\begin{equation}
    \Pi_{d,j}
    =
    |d\rangle_j\langle d|_j
    =
    \frac{1}{3}I_j-\frac{2}{3}Z_j.
    \label{eq:Pi_d_definition}
\end{equation}
Then, for any one-site operator \(O\), the operator
\begin{equation}
    Q^{(3)}_{\Pi_d}(O)
    =
    \sum_j
    \Pi_{d,j}\, O_{j+1}\, \Pi_{d,j+2}
    \label{eq:Q3_Pid_O}
\end{equation}
commutes with \(H_{\mathrm I}\). The reason is purely kinematic. The Hamiltonian density \(h^{\mathrm I}_{j}\) acts only on the \(u\)-\(f\) subspace. If either endpoint of the bond is projected onto \(|d\rangle\), the local kinetic move is blocked. Thus the projectors \(\Pi_{d,j}\) and \(\Pi_{d,j+2}\) isolate the central site from all \(H_{\mathrm I}\) dynamics. {The same blockade mechanism can be extended to a finite segment bounded by two frozen \(d\) states. More generally,
\begin{equation}
    Q_{\Pi_d}^{(\ell)}(X)
    =
    \sum_j
    \Pi_{d,j}\,
    X_{j+1,\ldots,j+\ell-2}\,
    \Pi_{d,j+\ell-1},
    \qquad \ell\ge3,
    \label{eq:Qell_Pid_X}
\end{equation}
is conserved provided that
\begin{equation}
    \left[
    X_{j+1,\ldots,j+\ell-2},
    \sum_{r=j+1}^{j+\ell-3}h_r^{\mathrm I}
    \right]=0.
    \label{eq:Qell_Pid_condition}
\end{equation}
These charges thus have the generic structure of a fragment projector multiplied by a conserved operator within the isolated fragment. The boundary projectors eliminate the couplings of the enclosed segment to the rest of the chain, so \(X\) only needs to commute with the Hamiltonian acting inside that segment. For \(\ell=3\), the internal Hamiltonian is absent and \(X\) is arbitrary, recovering Eq.~\eqref{eq:Q3_Pid_O}. For \(\ell=4\), a simple choice is \(X=h_{j+1}^{\mathrm I}\), which gives
\begin{equation}
    \begin{aligned}
        Q_{\Pi_d}^{(4)}
        &=
        \sum_j
        \Pi_{d,j}\,
        h_{j+1}^{\mathrm I}\,
        \Pi_{d,j+3}.
    \end{aligned}
\end{equation}
The corresponding conserved families of \(H_{\mathrm{II}}\) follow immediately under the interchange \(u\leftrightarrow d\), with the frozen state changed from \(d\) to \(u\).
}

A different fragmentation-induced mechanism appears in the interaction-only model \(H_{\mathrm{int}}\), in which the local move $|ff\rangle \leftrightarrow |ud\rangle$ only acts on a very small two-state subspace of the two-site Hilbert space. A representative three-local conserved charge is
\begin{equation}
    Q_{\mathrm{deg}}^{(3)}
    =
    \sum_j
    D_{1,j}D_{2,j+1}D_{3,j+2},
    \label{eq:Q3_Hint_deg}
\end{equation}
with
\begin{equation}
    D_1=u^z+\frac12d^z,\qquad
    D_2=u^z-d^z,\qquad
    D_3=\frac12u^z+d^z.
\end{equation}
{The conservation follows from the fact that the two-site diagonal operators $D_1\otimes D_2$ and $D_2\otimes D_3$ take equal values on the states \(|ff\rangle\) and \(|ud\rangle\). This observation immediately yields an arbitrary-support construction.
\begin{equation}
    \begin{aligned}
        Q_{\mathrm{deg}}^{(\ell)}
        &=
        \sum_j
        D_{1,j}D_{2,j+1}\cdots D_{\ell,j+\ell-1},
        \qquad \ell\ge3.
    \end{aligned}
\end{equation}
Here \(D_r(s)\) denotes the diagonal entry of \(D_r\) on the local state \(s\in\{u,f,d\}\), and the diagonal operators obey
\begin{equation}
    \begin{aligned}
        D_r(f)D_{r+1}(f)
        &=
        D_r(u)D_{r+1}(d),\\
        D_1(f)&=D_1(d),\\
        D_\ell(f)&=D_\ell(u),
    \end{aligned}
\end{equation}
{with $1\leq r\leq \ell-1$. A direct explicit parametrization is}
\begin{equation}
    \begin{aligned}
    D_1&=\operatorname{diag}(a_1,1,1),\\
    D_r&=\operatorname{diag}\!\left(a_r,1,a_{r-1}^{-1}\right),\\
    D_\ell&=\operatorname{diag}\!\left(1,1,a_{\ell-1}^{-1}\right),
\end{aligned}
\end{equation}
with $2\le r\le\ell-1$ and $a_1,\ldots,a_{\ell-1}\neq0$. 
For \(\ell=3\), choosing \(a_1=-2\) and \(a_2=-1/2\) reproduces Eq.~\eqref{eq:Q3_Hint_deg} up to an overall normalization. For arbitrary nonzero parameters, this construction gives a conserved operator supported on at most \(\ell\) consecutive sites. A strictly \(\ell\)-local representative is obtained by taking \(a_1\neq1\) and \(a_{\ell-1}\neq1\), with the remaining parameters chosen so that the maximal-support component does not vanish. Real nonzero parameters give Hermitian representatives. Statements for arbitrary finite \(\ell\) are understood on the infinite chain or on a finite chain sufficiently long to avoid wrapping.}

{
Taken together, these constructions show representative families of local conserved charges in the minimal models that are generated by simple fragmentation mechanisms. These families are representative rather than exhaustive, but they already demonstrate that the local conservation laws of the minimal models have an origin distinct from the boost-generated hierarchy of the free model.}

{
For comparison, the free Motzkin chain discussed in Sec.~\ref{sec:integrability_free} is both Yang--Baxter integrable and Hilbert-space fragmented, with its fragmented sectors characterized analytically by the irreducible-string structure. Its local conserved charges, however, belong to the boost-generated integrable hierarchy. This contrasts with the minimal models considered here, where the representative conserved families above arise directly from the local kinetic constraints underlying fragmentation.
}

One missing landscape point is the Motzkin model with one free term and one interaction term, namely removing only one free exchange process from the full Motzkin spin chain. {Apart from the obvious symmetry-generated conserved quantities and the Hamiltonian itself}, we have not found any local conserved charges in this model, but we also do not have a rigorous proof of nonintegrability because the injectivity condition fails. Detailed analysis of this model is presented in Appendix~\ref{sec_appendix:truncated_motzkin}.

\section{\label{sec:conclusion} Conclusions and outlooks}

In this work, we mapped out the integrability landscape of the spin-1 Motzkin spin chain by the analysis of local conserved charges. The full Motzkin Hamiltonian consists of two exchange processes, \(|uf\rangle \leftrightarrow |fu\rangle\) and \(|df\rangle \leftrightarrow |fd\rangle\), together with the Motzkin interaction \(|ff\rangle \leftrightarrow |ud\rangle\). By selectively retaining or removing these elementary processes, we obtained a hierarchy of models ranging from the full Motzkin spin chain to the free and minimal descendants.

Using Hokkyo's nonintegrability criterion~\cite{hokkyo2025rigorous}, we proved that the full Motzkin spin chain has no nontrivial \(k\)-local conserved charges with \(3\leq k\leq N/2\). Thus the original Motzkin spin chain is nonintegrable in the local conserved charge sense. By contrast, at the free point \(g=0\), where the interaction term is removed, the model is known to possess a Yang-Baxter structure~\cite{maassarani1998xxc,Hao2022ExactSO}. {We complemented this transfer-matrix result by giving the complete Motzkin-basis expansion of the three-local charge and a compact bond-operator expression for the four-local charge, and by analyzing their structure.} {The conservation of the three-local charge verifies the Reshetikhin condition, while the theorem of Ref.~\cite{Hokkyo2025IntegrabilityFA} ensures that the boost recursion generates an infinite hierarchy of mutually commuting local conserved charges.}

At the opposite end of the constraint hierarchy, the minimal models isolate individual local projectors. These models contain many local conserved charges, but their origin is different from the boost-generated hierarchy of the free Motzkin spin chain. The standard boost construction fails, while the local charges can be factorized into projectors or diagonal operators associated with frozen configurations. This identifies them as fragmentation-induced charges arising from local kinetic blockades. This mechanism is closely related to Hilbert-space fragmentation in other kinetically constrained systems, including spin-1 PXP models, dipole-conserving models, and Fredkin-type chains~\cite{mukherjee2021constraint,lydzba2024local,langlett2021hilbert}.

Our results therefore reveal three distinct regimes within the same spin-1 Motzkin framework: local-charge nonintegrability in the full model, Yang-Baxter integrability in the free model, and fragmentation-induced conservation laws in the minimal models. {A particularly interesting feature is that the free Motzkin spin chain also exhibits Hilbert-space fragmentation, whose Krylov sectors can be characterized analytically by the irreducible-string structure. It therefore provides another realization of the coexistence of Yang--Baxter integrability and Hilbert-space fragmentation, in line with related integrable fragmented models \cite{Pozsgay2021IntegrableFragmentation,matsui2024boundary,katsura2025weak}.}

Several directions remain open. It would be useful to obtain an analytic classification of the Krylov sectors and the associated nonlocal projectors in the minimal Motzkin spin chains. Another natural direction is to study how the coexistence of fragmentation and Yang-Baxter integrability affects transport, relaxation, and quench dynamics. More broadly, the Motzkin family provides a concrete setting in which local kinetic constraints can be tuned to interpolate between fragmentation-dominated conservation laws and algebraic integrability.

\begin{acknowledgments}

We thank the anonymous referees for their constructive comments, particularly for identifying an error in an earlier version of the nonintegrability proof and for drawing our attention to the XXC origin of the free Motzkin chain and its non-invertible intertwining relation with the spin-$1/2$ XXX model. This work was supported by the NSFC (Grants No. 12675026, No. 12275215, No. 12275214, and No. 12574300), Scientific Research Program Funded by Education Department of Shaanxi Provincial Government (Programs No. 24JP186 and No. 25JP183), and the Youth Innovation Team of Shaanxi Universities. KZ is supported by the China Postdoctoral Science Foundation under Grant Number 2025M773421, and Shaanxi Province Postdoctoral Science Foundation under Grant Number 2025BSHYDZZ017. VK is funded by the U.S. Department of Energy, Office of Science, National Quantum Information Science Research Centers, Co-Design Center for Quantum Advantage (C2QA) under Contract No. DE-SC0012704.

\end{acknowledgments}

\appendix

\section{\label{sec_appendix:hokkyo_criterion_detail}Technical details of Hokkyo's criterion}

In this section, we provide a more detailed explanation of Hokkyo's nonintegrability criterion \cite{hokkyo2025rigorous}. The first structural assumption is the injectivity of the nearest-neighbor interaction, defined in Eq. \eqref{injectivity_condition}. Recall that the space \(\mathcal{B}_{\leq}^{(k)}\) defined in Eq. \eqref{B_le_k} denotes the strict $k$-local operators whose commutator with the Hamiltonian does not produce any component with length $k+1$. Under the condition of injectivity, Hokkyo proves that the spaces \(\mathcal{B}_{\leq}^{(k)}\) at successive lengths are linearly isomorphic. More explicitly, for \(2\leq k \leq N/2-1\), define the mapping
\begin{align}
    \iota_{k}:
    \mathcal{B}_{\leq}^{(k)}
    \longrightarrow
    \mathcal{B}_{\leq}^{(k+1)},
\end{align}
where 
\begin{align}\label{eq:iota_l_appendix}
    \iota_{k}\!\left(A^{(k)}\right)
    =
    \sum_{j=1}^{N}
    \left[
        A^{(k)}_j,
        h^{(2)}_{j+k-1}
    \right],
    \qquad
    A^{(k)}=\sum_{j=1}^{N}A^{(k)}_j .
\end{align}
Here \(A^{(k)}_j\) denotes the component supported from site \(j\) to site \(j+k-1\). The injectivity condition implies that \(\iota_{k}\) is a linear isomorphism between \(\mathcal{B}_{\leq}^{(k)}\) and \(\mathcal{B}_{\leq}^{(k+1)}\).

The second structural assumption used in Hokkyo's main nonintegrability criterion is the one-dimensionality of \(\mathcal{B}_{\leq}^{(2)}\) given by Eq. \eqref{2-local_conservation_condition}, also termed as the two-local conservation condition. When Eq.~\eqref{2-local_conservation_condition} holds, the above isomorphisms force all higher spaces \(\mathcal{B}_{\leq}^{(k)}\) to be one-dimensional. In particular,
\begin{align}
    \mathcal{B}_{\leq}^{(k)}
    =
    \mathbb{C}\,Q^{(k)}_{b},
\end{align}
with $3\leq k\leq N/2$, where the boost-like sequence is defined recursively by
\begin{align}
    Q^{(k)}_{b}
    =
    \iota_{k-1}\!\left(Q^{(k-1)}_{b}\right)
    =
    \iota_{k-1}\circ\cdots\circ\iota_{2}\!\left(H^{(2)}\right).
\end{align}
For \(k=3\), this gives the three-local part of the boost-generated conserved charge:
\begin{align}\label{eq:Qb3_appendix}
    Q^{(3)}_{b}
    =
    \iota_{2}\!\left(H^{(2)}\right)
    =
    \sum_{j=1}^{N}
    \left[
        h^{(2)}_{j},
        h^{(2)}_{j+1}
    \right].
\end{align}

To test the existence of local conserved charges, one must go one step beyond the space \(\mathcal{B}_{\leq}^{(k)}\). A \(k\)-local conserved quantity \(Q_{[k]}\) with decomposition
\begin{align}
    Q_{[k]}
    =
    Q^{(k)}_{[k]}+Q^{(k-1)}_{[k]}+\cdots+Q^{(0)}_{[k]}
\end{align}
must first satisfy
\begin{align}
    Q^{(k)}_{[k]}+Q^{(k-1)}_{[k]}
    \in
    \mathcal{B}_{<}^{(k)} ,
\end{align}
where the subspace \(\mathcal{B}_{<}^{(k)}\) is defined by the condition that the commutator with the full Hamiltonian \(H\) has length at most \(k-1\), namely 
\begin{multline}\label{eq:B_less_k_appendix}
    \mathcal{B}_{<}^{(k)}(H)
    =
    \left\{
        A^{(k)}+\widetilde{A}^{(k-1)}
        \in
        \mathcal{B}_{\leq}^{(k)}\oplus \mathcal{B}^{(k-1)}\right.\\
        \left.\,\middle|\,
        \operatorname{len}\!\left(
            [A^{(k)}+\widetilde{A}^{(k-1)},H]
        \right)
        \leq k-1
    \right\}.
\end{multline}
The commutator in Eq.~\eqref{eq:B_less_k_appendix} is with the full Hamiltonian \(H=H^{(2)}+H^{(1)}\), not only with the two-local part \(H^{(2)}\). The role of \(\widetilde{A}^{(k-1)}\) is to cancel the remaining length-\(k\) terms in the commutator after the length-\((k+1)\) terms have already been eliminated by requiring \(A^{(k)}\in \mathcal{B}_{\leq}^{(k)}\).

Under the injectivity and the two-local conservation conditions, the relevant space is given by
\begin{align}\label{eq:B_less_b_appendix}
    \mathcal{B}_{<,b}^{(k)}
    =
    \mathcal{B}_{<}^{(k)}
    \cap
    \left(
        \mathbb{C}\,Q^{(k)}_{b}
        \oplus
        \mathcal{B}^{(k-1)}
    \right).
\end{align}
This is the part of \(\mathcal{B}_{<}^{(k)}\) whose strict \(k\)-local component is proportional to the boost-like operator \(Q^{(k)}_{b}\). Moreover, the isomorphisms can be established
\begin{align}
    \mathcal{B}_{<,b}^{(3)}
    \simeq
    \mathcal{B}_{<,b}^{(4)}
    \simeq
    \cdots
    \simeq
    \mathcal{B}_{<,b}^{(\lfloor N/2\rfloor)} .
\end{align}
If the two-local condition \(\mathcal{B}_{\leq}^{(2)}=\mathbb{C}H^{(2)}\) holds, then \(\mathcal{B}_{\leq}^{(k)}=\mathbb{C}Q_{b}^{(k)}\) for all relevant \(k\), and hence $\mathcal{B}_{<,b}^{(k)} = \mathcal{B}_{<}^{(k)}$. 

For \(k=3\), any genuine three-local conserved charge candidate must take the form
\begin{align}\label{eq:three_local_candidate_appendix}
    Q_{[3]}
    =
    q\,Q^{(3)}_{b}
    +
    A^{(2)}
    =
    q\sum_{j=1}^{N}
    \left[
        h^{(2)}_{j},
        h^{(2)}_{j+1}
    \right]
    +
    A^{(2)},
\end{align}
with $A^{(2)}\in \mathcal{B}^{(2)}$ and \(q\in\mathbb{C}\). The three-local test is therefore the linear problem
\begin{align}\label{eq:hokkyo_three_local_test_appendix}
    \operatorname{len}\!\left(
        \left[
            q\,Q^{(3)}_{b}+A^{(2)},H
        \right]
    \right)
    \leq 2 .
\end{align}
If Eq.~\eqref{eq:hokkyo_three_local_test_appendix} has no solution with \(q\neq 0\), then there is no genuine three-local quantity \(Q_{[3]}\) satisfying \(\operatorname{len}([Q_{[3]},H])\leq 2\). Equivalently, the three-local branch is trivial:
\begin{align}
    \mathcal{B}_{<}^{(3)}
    =
    \mathcal{B}_{\leq}^{(2)}
    \subset
    \mathcal{B}^{(2)} .
\end{align}
Thus the obstruction is the absence of a nonzero strict three-local component.

Combining the above arguments, we obtain explicitly the criterion used in the main text. If the Hamiltonian satisfies both injectivity and \(\mathcal{B}_{\leq}^{(2)}=\mathbb{C}H^{(2)}\), and if the three-local test~\eqref{eq:hokkyo_three_local_test_appendix} admits no solution with \(q\neq 0\), then no \(k\)-local quantity \(Q_{[k]}\) with \(3\leq k\leq N/2\) can satisfy
\begin{align}
    \operatorname{len}\!\left([Q_{[k]},H]\right)
    \leq k-1 .
\end{align}
In particular, the system has no conserved charges of strict length \(3\leq k\leq N/2\), and hence is nonintegrable in the local conserved charge sense. 

\begin{widetext}
\section{\label{sec_appendix:other_basis} Representations of the Motzkin Hamiltonian in local operator bases}

In this section, we explicitly formulate the Hamiltonian of the Motzkin spin chain utilizing two alternative spin-1 matrix bases. The first basis, introduced in Ref.~\cite{hokkyo2024proof}, behaves analogously to a noncommutative version of spherical harmonics. This basis is defined as $\{I, E_0, E_{\pm1}, F_0, F_{\pm 1}, F_{\pm2}\}$, whose elements are explicitly given by:
\begin{gather}
    E_0=S^z=\left(
\begin{array}{ccc}
 1 & 0 & 0 \\
 0 & 0 & 0 \\
 0 & 0 & -1 \\
\end{array}
\right),\quad E_{+1}=\frac{1}{\sqrt{2}}(S^x+iS^y)=\left(
\begin{array}{ccc}
 0 & 1 & 0 \\
 0 & 0 & 1 \\
 0 & 0 & 0 \\
\end{array}
\right),\quad E_{-1}=(E_{+1})^{\dagger}=\left(
\begin{array}{ccc}
 0 & 0 & 0 \\
 1 & 0 & 0 \\
 0 & 1 & 0 \\
\end{array}
\right),\nonumber\\
     F_{0}=3(S^z)^2-2=\left(
\begin{array}{ccc}
 1 & 0 & 0 \\
 0 & -2 & 0 \\
 0 & 0 & 1 \\
\end{array}
\right),\quad F_{+1}=\{S^z,E_{+1}\}=\left(
\begin{array}{ccc}
 0 & 1 & 0 \\
 0 & 0 & -1 \\
 0 & 0 & 0 \\
\end{array}
\right),\quad F_{-1}=(F_{+1})^{\dagger}=\left(
\begin{array}{ccc}
 0 & 0 & 0 \\
 1 & 0 & 0 \\
 0 & -1 & 0 \\
\end{array}
\right),\nonumber\\ F_{+2}=(E_{+1})^2=\left(
\begin{array}{ccc}
 0 & 0 & 1 \\
 0 & 0 & 0 \\
 0 & 0 & 0 \\
\end{array}
\right),\quad F_{-2}=(F_{+2})^{\dagger}=\left(
\begin{array}{ccc}
 0 & 0 & 0 \\
 0 & 0 & 0 \\
 1 & 0 & 0 \\
\end{array}
\right),
\end{gather}  
where $S^x$, $S^y$, and $S^z$ denote the standard spin-1 operators. Expressed within this basis, the three components of the Motzkin spin chain defined in Eq. \eqref{H_M} expand as:
\begin{subequations}
\begin{align}
h_{\text{free},j}^{\text{I}} &= \frac{2}{9} I + \frac{1}{6} E_{0,j} + \frac{1}{6} E_{0,j+1} - \frac{1}{18} F_{0,j} - \frac{1}{18} F_{0,j+1} \nonumber\\
&\quad - \frac{1}{6} E_{0,j} F_{0,j+1} - \frac{1}{6} F_{0,j} E_{0,j+1} - \frac{1}{9} F_{0,j} F_{0,j+1} \nonumber\\
&\quad - \frac{1}{4} \big( E_{+1,j} E_{-1,j+1} + E_{+1,j} F_{-1,j+1} + F_{+1,j} E_{-1,j+1} + F_{+1,j} F_{-1,j+1} \nonumber\\
&\quad \quad + E_{-1,j} E_{+1,j+1} + E_{-1,j} F_{+1,j+1} + F_{-1,j} E_{+1,j+1} + F_{-1,j} F_{+1,j+1} \big).
\end{align}
\begin{align}
h_{\text{free},j}^{\text{II}} &= \frac{2}{9} I - \frac{1}{6} E_{0,j} - \frac{1}{6} E_{0,j+1} - \frac{1}{18} F_{0,j} - \frac{1}{18} F_{0,j+1} \nonumber\\
&\quad + \frac{1}{6} E_{0,j} F_{0,j+1} + \frac{1}{6} F_{0,j} E_{0,j+1} - \frac{1}{9} F_{0,j} F_{0,j+1} \nonumber\\
&\quad - \frac{1}{4} \big( E_{+1,j} E_{-1,j+1} - E_{+1,j} F_{-1,j+1} - F_{+1,j} E_{-1,j+1} + F_{+1,j} F_{-1,j+1} \nonumber\\
&\quad \quad + E_{-1,j} E_{+1,j+1} - E_{-1,j} F_{+1,j+1} - F_{-1,j} E_{+1,j+1} + F_{-1,j} F_{+1,j+1} \big).
\end{align}
\begin{align}
h_{\text{int},j} &= \frac{2}{9} I + \frac{1}{6} E_{0,j} - \frac{1}{6} E_{0,j+1} - \frac{1}{18} F_{0,j} - \frac{1}{18} F_{0,j+1} \nonumber\\
&\quad - \frac{1}{4} \left( E_{0,j} E_{0,j+1} + E_{+1,j} E_{-1,j+1} + E_{-1,j} E_{+1,j+1} - \frac{5}{9} F_{0,j} F_{0,j+1} - F_{+1,j} F_{-1,j+1} - F_{-1,j} F_{+1,j+1} \right) \nonumber\\
&\quad - \frac{1}{4} \left( -\frac{1}{3} E_{0,j} F_{0,j+1} + \frac{1}{3} F_{0,j} E_{0,j+1} - E_{+1,j} F_{-1,j+1} - E_{-1,j} F_{+1,j+1} + F_{+1,j} E_{-1,j+1} + F_{-1,j} E_{+1,j+1} \right).
\end{align}
\end{subequations}
Evidently, the Hamiltonian densities exhibit highly convoluted expressions within this basis. Fortunately, by imposing these components under the periodic boundary condition, the free Motzkin spin chain with the density $h_{\text{free},j}=h_{\text{free},j}^{\text{I}}+h_{\text{free},j}^{\text{II}}$ reduces to a remarkably compact form
\begin{align}
    h_{\text{free},j}=-\frac12E_{+1,j}E_{-1,j+1}-\frac12E_{-1,j}E_{+1,j+1}-\frac12F_{+1,j}F_{-1,j+1}-\frac12F_{-1,j}F_{+1,j+1}-\frac29F_{0,j}F_{0,j+1}-\frac29F_{0,j}.
\end{align}
This compact density represents the periodically summed free Hamiltonian: one-site contributions have been redistributed using translation invariance, and the total additive constant \(4NI/9\) has been omitted. This specific structural simplification renders it computationally feasible to investigate the integrability of the free model utilizing this basis.

An alternative matrix basis, introduced in Ref.~\cite{park2025proofspin1}, is given by $\{X, Y, Z, \overline{X}, \overline{Y}, \overline{Z}, \underline{X}, \underline{Y}, I\}$, defined via:
\begin{gather}
    X=S_x=\frac{1}{\sqrt{2}}\left(
\begin{array}{ccc}
 0 & 1 & 0 \\
 1 & 0 & 1 \\
 0 & 1 & 0 \\
\end{array}
\right),\quad Y=S_y=\frac{1}{\sqrt{2}}\left(
\begin{array}{ccc}
 0 & -i & 0 \\
 i & 0 & -i \\
 0 & i & 0 \\
\end{array}
\right),\quad Z=S_z=\left(
\begin{array}{ccc}
 1 & 0 & 0 \\
 0 & 0 & 0 \\
 0 & 0 & -1 \\
\end{array}
\right),\nonumber\\
    \overline{X}=YZ+ZY=\frac{1}{\sqrt{2}}\left(
\begin{array}{ccc}
 0 & -i & 0 \\
 i & 0 & i \\
 0 & -i & 0 \\
\end{array}
\right),\quad \overline{Y}=ZX+XZ=\frac{1}{\sqrt{2}}\left(
\begin{array}{ccc}
 0 & 1 & 0 \\
 1 & 0 & -1 \\
 0 & -1 & 0 \\
\end{array}
\right),\quad \overline{Z}=XY+YX=\left(
\begin{array}{ccc}
 0 & 0 & -i \\
 0 & 0 & 0 \\
 i & 0 & 0 \\
\end{array}
\right),\nonumber\\
    \underline{X}=Y^2-Z^2=\frac12\left(
\begin{array}{ccc}
 -1 & 0 & -1 \\
 0 & 2 & 0 \\
 -1 & 0 & -1 \\
\end{array}
\right),\quad \underline{Y}=Z^2-X^2=\frac12\left(
\begin{array}{ccc}
 1 & 0 & -1 \\
 0 & -2 & 0 \\
 -1 & 0 & 1 \\
\end{array}
\right).
\end{gather}
Writing the Motzkin Hamiltonians into this alternative basis yields:
\begin{subequations}
\begin{align}
h_{\text{free},j}^{\text{I}} &= \frac{2}{9} I + \frac{1}{6} Z_j + \frac{1}{6} Z_{j+1} + \frac{1}{18} \underline{X}_j - \frac{1}{18} \underline{Y}_j + \frac{1}{18} \underline{X}_{j+1} - \frac{1}{18} \underline{Y}_{j+1} \nonumber\\
&\quad - \frac{1}{9} \underline{X}_j \underline{X}_{j+1} - \frac{1}{9} \underline{Y}_j \underline{Y}_{j+1} + \frac{1}{9} \underline{X}_j \underline{Y}_{j+1} + \frac{1}{9} \underline{Y}_j \underline{X}_{j+1} \nonumber\\
&\quad + \frac{1}{6} Z_j \underline{X}_{j+1} - \frac{1}{6} Z_j \underline{Y}_{j+1} + \frac{1}{6} \underline{X}_j Z_{j+1} - \frac{1}{6} \underline{Y}_j Z_{j+1} \nonumber\\
&\quad - \frac{1}{4} \big( X_j X_{j+1} + X_j \overline{Y}_{j+1} + \overline{Y}_j X_{j+1} + \overline{Y}_j \overline{Y}_{j+1} + Y_j Y_{j+1} + Y_j \overline{X}_{j+1} + \overline{X}_j Y_{j+1} + \overline{X}_j \overline{X}_{j+1} \big).
\end{align}
\begin{align}
h_{\text{free},j}^{\text{II}} &= \frac{2}{9} I - \frac{1}{6} Z_j - \frac{1}{6} Z_{j+1} + \frac{1}{18} \underline{X}_j - \frac{1}{18} \underline{Y}_j + \frac{1}{18} \underline{X}_{j+1} - \frac{1}{18} \underline{Y}_{j+1} \nonumber\\
&\quad - \frac{1}{9} \underline{X}_j \underline{X}_{j+1} - \frac{1}{9} \underline{Y}_j \underline{Y}_{j+1} + \frac{1}{9} \underline{X}_j \underline{Y}_{j+1} + \frac{1}{9} \underline{Y}_j \underline{X}_{j+1} \nonumber\\
&\quad - \frac{1}{6} Z_j \underline{X}_{j+1} + \frac{1}{6} Z_j \underline{Y}_{j+1} - \frac{1}{6} \underline{X}_j Z_{j+1} + \frac{1}{6} \underline{Y}_j Z_{j+1} \nonumber\\
&\quad - \frac{1}{4} \big( X_j X_{j+1} - X_j \overline{Y}_{j+1} - \overline{Y}_j X_{j+1} + \overline{Y}_j \overline{Y}_{j+1} + Y_j Y_{j+1} - Y_j \overline{X}_{j+1} - \overline{X}_j Y_{j+1} + \overline{X}_j \overline{X}_{j+1} \big).
\end{align}
\begin{align}
h_{\text{int},j} &= \frac{2}{9} I + \frac{1}{6} Z_j - \frac{1}{6} Z_{j+1} + \frac{1}{18} \underline{X}_j - \frac{1}{18} \underline{Y}_j + \frac{1}{18} \underline{X}_{j+1} - \frac{1}{18} \underline{Y}_{j+1} \nonumber\\
&\quad + \frac{5}{36} \underline{X}_j \underline{X}_{j+1} + \frac{5}{36} \underline{Y}_j \underline{Y}_{j+1} - \frac{5}{36} \underline{X}_j \underline{Y}_{j+1} - \frac{5}{36} \underline{Y}_j \underline{X}_{j+1} \nonumber\\
&\quad - \frac{1}{4} Z_j Z_{j+1} - \frac{1}{12} Z_j \underline{X}_{j+1} + \frac{1}{12} Z_j \underline{Y}_{j+1} + \frac{1}{12} \underline{X}_j Z_{j+1} - \frac{1}{12} \underline{Y}_j Z_{j+1} \nonumber\\
&\quad - \frac{1}{4} \big( X_j X_{j+1} - X_j \overline{Y}_{j+1} + \overline{Y}_j X_{j+1} - \overline{Y}_j \overline{Y}_{j+1} + Y_j Y_{j+1} - Y_j \overline{X}_{j+1} + \overline{X}_j Y_{j+1} - \overline{X}_j \overline{X}_{j+1} \big).
\end{align}
\end{subequations}
Translating the Motzkin Hamiltonians into the above spin-1 bases inevitably generates a dense expansion of highly complex cross terms. Consequently, we do not apply these bases for investigating the integrability properties of the Motzkin spin chain. 

Although there exist other standard bases for spin-1 spin chains, such as the generalized Pauli matrices or the $SU(3)$ Gell-Mann matrices, considering the unique fragmented dynamics and the specific state-dependent interactions of the Hamiltonian, the subspace Pauli basis introduced in our main text is the most physically intuitive and computationally optimal choice for the Motzkin spin chain.
\end{widetext}

\section{\label{sec_appendix:condition_2_full_Motzkin} Detailed proof of the two-local conservation condition for the full Motzkin spin chain}
{
In this section, we provide a rigorous proof of the momentum-resolved two-local conservation condition for the full Motzkin spin chain, as stated in Lemma~\ref{lemma:full_motzkin_two_local_condition}. The proof is divided into the zero-momentum sector \(z=1\) and the nonzero-momentum sectors \(z\neq1\). We first show that \(\mathcal B_{\le,1}^{(2)}(H_M)=\mathbb C H_M^{(2)}\), and then prove that \(\mathcal B_{\le,z}^{(2)}(H_M)=0\) for every \(z\neq1\).
}

{
We begin with the zero-momentum sector \(z=1\). As outlined in Section~\ref{sec:two_conditions_full}, the proof proceeds in two main steps. The first step is to exclude all non-Hamiltonian two-local terms. To achieve this systematically, we divide the candidate two-local operators into two subsets.
}

We first consider the first subset, which consists of terms that can be definitively excluded by identifying a single commutator. First, because the transverse operators $w$ and $v$ do not appear in the Hamiltonian, we can immediately exclude any candidate two-local charges containing them: $u^x w$, $u^y w$, $d^x w$, $d^y w$, $u^x v$, $u^y v$, $d^x v$, $d^y v$, $w u^x$, $w u^y$, $w d^x$, $w d^y$, $v u^x$, $v u^y$, $v d^x$, $v d^y$, $w v$, $v w$, $w w$, and $v v$. Taking $w u^x$ as an explicit example, we evaluate its commutator with the Hamiltonian term $-u^y u^y/2$, which gives
\begin{align}
{\left[w_j u^x_{j+1},- \frac12 u^y_{j+1}u^y_{j+2}\right]
=-i\,w_j u^z_{j+1}u^y_{j+2}.}
\end{align}
The resulting three-local operator $w_j u^z_{j+1} u^y_{j+2}$ cannot be generated by any other commutator with the Hamiltonian because $w$ does not exist in the Hamiltonian. Consequently, its coefficient in the conserved charge must vanish, yielding $q_{w u^x} = 0$. {
The candidates \(w_jw_{j+1}\) and \(v_jv_{j+1}\) are excluded by the isolated commutators
\begin{align*}
\left[w_jw_{j+1},-\frac12u^x_{j+1}u^x_{j+2}\right]
 &=\frac12w_jd^x_{j+1}u^x_{j+2},\\
\left[v_jv_{j+1},-\frac12u^x_{j+1}u^x_{j+2}\right]
 &=\frac{i}{2}v_jd^y_{j+1}u^x_{j+2}.
\end{align*}
In the complete 64-dimensional two-site candidate space, the displayed target strings have no other sources. Hence $q_{ww}=q_{vv}=0$ in the zero-momentum sector.
}

Next, we consider the operators: $u^x u^z$, $u^x d^z$, $u^y u^z$, $u^y d^z$, $u^z u^x$, $u^z u^y$, $u^z d^x$, $u^z d^y$, $d^x u^x$, $d^x u^y$, $d^x u^z$, $d^x d^z$, $d^y u^x$, $d^y u^z$, $d^y d^z$, $d^y u^y$, $d^z u^x$, $d^z u^y$, $d^z d^x$, and $d^z d^y$. We can employ the same isolation methodology to demonstrate that these candidate charges also possess zero coefficients. However, because both constituent operators of these terms appear in the Hamiltonian, finding a unique three-local commutator that cannot be algebraically canceled by other combinations is slightly more intricate. By exhaustive verification, we identify the following isolated commutators:
\begin{subequations}
\begin{gather}
\left[ u^x_{j+1} u^z_{j+2}, -\frac12u^y_j u^y_{j+1} \right] = -i u^y_j u^z_{j+1} u^z_{j+2}, \\
\left[ u^x_{j+1} d^z_{j+2}, -\frac12u^y_j u^y_{j+1} \right] = -i u^y_j u^z_{j+1} d^z_{j+2}, \\
\left[ u^y_{j+1} u^z_{j+2}, -\frac12u^x_j u^x_{j+1} \right] = i u^x_j u^z_{j+1} u^z_{j+2}, \\
\left[ u^y_{j+1} d^z_{j+2}, -\frac12u^x_j u^x_{j+1} \right] = i u^x_j u^z_{j+1} d^z_{j+2}.
\end{gather}
\end{subequations}
\begin{subequations}
\begin{gather}
\left[ u^z_j u^x_{j+1}, -\frac12u^y_{j+1} u^y_{j+2} \right] = -i u^z_j u^z_{j+1} u^y_{j+2}, \\
\left[ u^z_j u^y_{j+1}, -\frac12u^x_{j+1} u^x_{j+2} \right] = i u^z_j u^z_{j+1} u^x_{j+2}, \\
\left[ u^z_j d^x_{j+1}, -\frac12d^y_{j+1} d^y_{j+2} \right] = -i u^z_j d^z_{j+1} d^y_{j+2}, \\
\left[ u^z_j d^y_{j+1}, -\frac12d^x_{j+1} d^x_{j+2} \right] = i u^z_j d^z_{j+1} d^x_{j+2}.
\end{gather}
\end{subequations}
\begin{subequations}
\begin{gather}
\left[ d^x_j u^x_{j+1}, -\frac12u^y_{j+1} u^y_{j+2} \right] = -i d^x_j u^z_{j+1} u^y_{j+2}, \\
\left[ d^x_j u^y_{j+1}, -\frac12u^x_{j+1} u^x_{j+2} \right] = i d^x_j u^z_{j+1} u^x_{j+2}, \\
\left[ d^x_{j+1} u^z_{j+2}, -\frac12d^y_j d^y_{j+1} \right] = -i d^y_j d^z_{j+1} u^z_{j+2}, \\
\left[ d^x_{j+1} d^z_{j+2}, -\frac12d^y_j d^y_{j+1} \right] = -i d^y_j d^z_{j+1} d^z_{j+2}.
\end{gather}
\end{subequations}
\begin{subequations}
\begin{gather}
\left[ d^y_j u^x_{j+1}, -\frac12u^y_{j+1} u^y_{j+2} \right] = -i d^y_j u^z_{j+1} u^y_{j+2}, \\
\left[ d^y_j u^y_{j+1}, -\frac12u^x_{j+1} u^x_{j+2} \right] = i d^y_j u^z_{j+1} u^x_{j+2}, \\
\left[ d^y_{j+1} u^z_{j+2}, -\frac12d^x_j d^x_{j+1} \right] = i d^x_j d^z_{j+1} u^z_{j+2}, \\
\left[ d^y_{j+1} d^z_{j+2}, -\frac12d^x_j d^x_{j+1} \right] = i d^x_j d^z_{j+1} d^z_{j+2}.
\end{gather}
\end{subequations}
\begin{subequations}
\begin{gather}
\left[ d^z_j u^x_{j+1}, -\frac12u^y_{j+1} u^y_{j+2} \right] = -i d^z_j u^z_{j+1} u^y_{j+2}, \\
\left[ d^z_j u^y_{j+1}, -\frac12u^x_{j+1} u^x_{j+2} \right] = i d^z_j u^z_{j+1} u^x_{j+2}, \\
\left[ d^z_j d^x_{j+1}, -\frac12d^y_{j+1} d^y_{j+2} \right] = -i d^z_j d^z_{j+1} d^y_{j+2}, \\
\left[ d^z_j d^y_{j+1}, -\frac12d^x_{j+1} d^x_{j+2} \right] = i d^z_j d^z_{j+1} d^x_{j+2}.
\end{gather}
\end{subequations}
Furthermore, utilizing the same principle, we can systematically rule out the remaining two-local candidates involving transverse non-Hamiltonian operators ($u^z w$, $u^z v$, $d^z w$, $d^z v$, $w u^z$, $v u^z$, $w d^z$, and $v d^z$). This is achieved by observing that their commutators with the total Hamiltonian uniquely generate the isolated three-local operators $u^z d^x u^x$, $u^z d^y u^x$, $d^z d^x u^x$, $d^z d^y u^x$, $d^y u^y u^z$, $d^y u^x u^z$, $d^y u^y d^z$, and $d^y u^x d^z$, respectively, none of which can be canceled by any other possible commutator.

Proceeding to the second subset, we encounter cases where the commutators of a single two-local candidate with distinct local Hamiltonian terms generate identical three-local operator structures. In these instances, we must examine the net summation of their generated coefficients to determine if a cancellation occurs. This subset comprises the operators $u^x u^y$, $u^y u^x$, $u^x d^y$, $u^y d^x$, $d^y d^x$, and $d^x d^y$. 

Taking $u^x u^y$ as a representative example, its commutators with the diagonal Hamiltonian terms yield:
\begin{gather}
\left[q_{u^xu^y} u^x_j u^y_{j+1}, c_{uu} u^z_{j+1} u^z_{j+2}\right] = 2i c_{uu} q_{u^xu^y} u^x_j u^x_{j+1} u^z_{j+2}, \nonumber\\
\left[q_{u^xu^y} u^x_j u^y_{j+1}, c_{du} d^z_{j+1} u^z_{j+2}\right] = -i c_{du} q_{u^xu^y} u^x_j u^x_{j+1} u^z_{j+2}.
\end{gather}
For this candidate to be a valid conserved charge, the sum of these generated length-3 terms must vanish, requiring the net coefficient to be zero:
\begin{align}
    i(2c_{uu} - c_{du}) q_{u^x u^y} = 0.
\end{align}
Substituting the explicit Hamiltonian parameters $c_{uu}$ and $c_{du}$ given by Eq. \eqref{diagonal_coefficients_full_sectionIII}, the net coefficient evaluates to $-2i q_{u^x u^y}/3$. Since the prefactor multiplying the candidate coefficient is nonzero, the three-local term $-2i q_{u^x u^y} u^x_j u^x_{j+1} u^z_{j+2}/3$ cannot be algebraically canceled. Consequently, $q_{u^x u^y}$ must be zero, effectively excluding $u^x u^y$ from {$\mathcal{B}_{\le,1}^{(2)}$}.

By applying an identical summation analysis, we evaluate the relevant commutators for the remaining candidate operators in this subset. The operator $u^yu^x$ gives
\begin{subequations}
\begin{gather}
\left[q_{u^yu^x} u^y_j u^x_{j+1}, c_{uu} u^z_{j+1} u^z_{j+2}\right] = -2i c_{uu} q_{u^yu^x} u^y_j u^y_{j+1} u^z_{j+2}, \\
\left[q_{u^yu^x} u^y_j u^x_{j+1}, c_{du} d^z_{j+1} u^z_{j+2}\right] = i c_{du} q_{u^yu^x} u^y_j u^y_{j+1} u^z_{j+2}.
\end{gather}
\end{subequations}
{Summing these two contributions gives \(i(-2c_{uu}+c_{du})q_{u^y u^x}=0\), thus \(q_{u^y u^x}=0\).}
{
After excluding the above two-local operators, the remaining operators \(u^x d^y\), \(u^y d^x\), \(d^y d^x\), and \(d^x d^y\) give, respectively,
\begin{subequations}
\begin{align}
\left[q_{u^xd^y} u^x_j d^y_{j+1}, -\frac12 u^x_{j+1} u^x_{j+2}\right] = -\frac12i q_{u^xd^y} u^x_j v_{j+1} u^x_{j+2},\\
\left[q_{u^yd^x} u^y_j d^x_{j+1}, -\frac12 u^x_{j+1} u^x_{j+2}\right] = \frac12 q_{u^yd^x} u^y_j w_{j+1} u^x_{j+2},\\
\left[q_{d^yd^x} d^y_j d^x_{j+1}, -\frac12 u^x_{j+1} u^x_{j+2}\right] = \frac12 q_{d^yd^x} d^y_j w_{j+1} u^x_{j+2},\\
\left[q_{d^xd^y} d^x_j d^y_{j+1}, -\frac12 u^x_{j+1} u^x_{j+2}\right] = -\frac12i q_{d^xd^y} d^x_j v_{j+1} u^x_{j+2}.
\end{align}
\end{subequations}
Once the coefficients of the candidates eliminated in the first subset have been set to zero, these four distinct three-local strings have no other sources in the cancellation problem. Their nonzero prefactors therefore require \(q_{u^x d^y}=q_{u^y d^x}=q_{d^y d^x}=q_{d^x d^y}=0\). Together with the results above for \(u^x u^y\) and \(u^y u^x\), all six candidates in this subset are excluded from \(\mathcal{B}_{\le,1}^{(2)}\).}

Finally, we prove that {$\mathcal{B}_{\le,1}^{(2)} = \mathbb{C}{H}^{(2)}$}. To establish this, we must demonstrate that the coefficients of all surviving two-local terms are proportional to those of the Hamiltonian density. We begin by evaluating the off-diagonal terms. The following paired commutators dictate the relationship between the coefficients $q_{u^x u^x}$ and $q_{u^y u^y}$:
\begin{subequations}
\begin{gather}
\left[q_{u^xu^x} u^x_j u^x_{j+1}, -\frac{1}{2} u^y_{j+1} u^y_{j+2}\right] = -i q_{u^xu^x} u^x_j u^z_{j+1} u^y_{j+2}, \\
\left[q_{u^yu^y} u^y_{j+1} u^y_{j+2}, -\frac{1}{2} u^x_j u^x_{j+1}\right] = i q_{u^yu^y} u^x_j u^z_{j+1} u^y_{j+2}.
\end{gather}
\end{subequations}
For the generated three-local operator to vanish, these generated terms must perfectly cancel each other, immediately yielding $q_{u^x u^x} = q_{u^y u^y}$. By exhaustively applying this symmetric cancellation method across the transverse sector, we establish the identities:
\begin{align}
    q_{u^xu^x}=q_{u^yu^y}=q_{d^xd^x}=q_{d^yd^y}=\frac1gq_{u^xd^x}=\frac1gq_{u^yd^y}.
\end{align}

Determining the coefficients for the diagonal terms requires a more complete analysis. We observe the following fundamental local commutation relations:
\begin{subequations}\label{coms_ux_new}
\begin{align}
    [u^x, u^z] &= -2i u^y, \quad &[u^x, d^z] &= i u^y, \\
    [u^y, u^z] &= 2i u^x, \quad &[u^y, d^z] &= -i u^x, \\
    [d^x, d^z] &= -2i d^y, \quad &[d^x, u^z] &= i d^y, \\
    [d^y, d^z] &= 2i d^x, \quad &[d^y, u^z] &= -i d^x.
\end{align}   
\end{subequations}
Crucially, commutators of the same off-diagonal operator with different diagonal operators generate identical off-diagonal structures (up to a scalar). Therefore, to establish the coefficient constraints for the diagonal terms, we must consider the summation of multiple commutators. For instance, to give the relationships among $q_{u^x u^x}$, $q_{u^z u^z}$, and $q_{d^z u^z}$, we systematically extract the following commutators:
\begin{subequations}
\begin{gather}
\left[q_{u^xu^x} u^x_j u^x_{j+1}, c_{uu} u^z_{j+1} u^z_{j+2}\right] = -2i q_{u^xu^x} c_{uu} u^x_j u^y_{j+1} u^z_{j+2}, \\
\left[q_{u^zu^z} u^z_{j+1} u^z_{j+2}, -\frac{1}{2} u^x_j u^x_{j+1}\right] = -i q_{u^zu^z} u^x_j u^y_{j+1} u^z_{j+2}, \\
\left[q_{u^xu^x} u^x_j u^x_{j+1}, c_{du} d^z_{j+1} u^z_{j+2}\right] = i q_{u^xu^x} c_{du} u^x_j u^y_{j+1} u^z_{j+2}, \\
\left[q_{d^zu^z} d^z_{j+1} u^z_{j+2}, -\frac{1}{2} u^x_j u^x_{j+1}\right] = \frac{1}{2}i q_{d^zu^z} u^x_j u^y_{j+1} u^z_{j+2}, \\
\left[q_{d^xd^x} d^x_j d^x_{j+1}, c_{uu} u^z_{j+1} u^z_{j+2}\right] = i q_{d^xd^x} c_{uu} d^x_j d^y_{j+1} u^z_{j+2}, \\
\left[q_{u^zu^z} u^z_{j+1} u^z_{j+2}, -\frac{1}{2} d^x_j d^x_{j+1}\right] = \frac{1}{2}i q_{u^zu^z} d^x_j d^y_{j+1} u^z_{j+2}, \\
\left[q_{d^xd^x} d^x_j d^x_{j+1}, c_{du} d^z_{j+1} u^z_{j+2}\right] = -2i q_{d^xd^x} c_{du} d^x_j d^y_{j+1} u^z_{j+2}, \\
\left[q_{d^zu^z} d^z_{j+1} u^z_{j+2}, -\frac{1}{2} d^x_j d^x_{j+1}\right] = -i q_{d^zu^z} d^x_j d^y_{j+1} u^z_{j+2}.
\end{gather}
\end{subequations}
Setting these generated three-local components to zero yields the following linear equations:
\begin{subequations}
\begin{align}
-2q_{u^xu^x}c_{uu}-q_{u^zu^z}+q_{u^xu^x}c_{du}+\frac12q_{d^zu^z}=0, \\
q_{d^xd^x}c_{uu}+\frac12q_{u^zu^z}-2q_{d^xd^x}c_{du}-q_{d^zu^z}=0.
\end{align}
\end{subequations}
Solving these equations leads to
\begin{equation}
q_{u^zu^z}=-2c_{uu}q_{u^xu^x}, \qquad q_{d^zu^z}=-2c_{du}q_{u^xu^x}.
\end{equation}
If we normalize the overall scale by setting $q_{u^x u^x} = -\frac{1}{2}$ (matching the coefficient in the Hamiltonian), we identically recover $q_{u^z u^z} = c_{uu}$ and $q_{d^z u^z} = c_{du}$. 

By applying this parallel operational logic to the remaining unconstrained diagonal components, we can systematically reconstruct the exact coefficient relations for all terms, including $d^z d^z$ and $u^z d^z$. This exhaustive algebraic enforcement allows us to conclude that $\mathcal{B}_{\le,1}^{(2)}(H_M) = \mathbb{C} H_M^{(2)}$.

{
We next consider the nonzero-momentum sectors \(z\neq1\). A strictly two-local operator in the momentum-\(z\) sector can be written as
\begin{align}
    A_z^{(2)}
    =
    \sum_j z^{-j} A_{j,j+1}^{(2)},
    \qquad z^N=1,
\end{align}
where \(A_{j,j+1}^{(2)}\) is obtained by translating a fixed two-site density. The vanishing of the strictly three-local part of \([A_z^{(2)},H_M]\) is equivalent to
\begin{align}\label{momentum_two_local_equation}
    z
    [A_{j,j+1}^{(2)},h_{j+1,j+2}^{(2)}]
    +
    [A_{j+1,j+2}^{(2)},h_{j,j+1}^{(2)}]
    =
    0.
\end{align}
The elimination arguments for non-Hamiltonian terms given above remain valid in every momentum sector, since the additional momentum factor is nonzero and does not alter the isolation of the corresponding three-local strings. Here we take $wu^x$ as a representative example
\begin{align}
    z\left[q_{wu^x}w_j u^x_{j+1},-\frac12 u^y_{j+1}u^y_{j+2}\right]
=-iz q_{wu^x}\,w_j u^z_{j+1}u^y_{j+2}.
\end{align}
Since $z\ne0$, this relation gives $q_{wu^x}=0$.
The same argument applies explicitly to the two additional candidates:
\begin{align*}
z\left[q_{ww}w_jw_{j+1},-\frac12u^x_{j+1}u^x_{j+2}\right]
 &=\frac{z}{2}q_{ww}w_jd^x_{j+1}u^x_{j+2},\\
z\left[q_{vv}v_jv_{j+1},-\frac12u^x_{j+1}u^x_{j+2}\right]
 &=\frac{iz}{2}q_{vv}v_jd^y_{j+1}u^x_{j+2}.
\end{align*}
Because $z\neq0$ and each target string is isolated in the full candidate space, $q_{ww}=q_{vv}=0$ for every allowed momentum.
}

{
For Hamiltonian terms $u^xu^x$, $u^yu^y$, $d^xd^x$, $d^yd^y$, $u^xd^x$ and $u^yd^y$, extracting the coefficients of \(u^xu^zu^y\), \(d^xwu^x\), \(d^yvu^x\), \(u^xwu^x\), \(u^xu^zd^y\), and \(u^xwd^x\), respectively, from Eq.~\eqref{momentum_two_local_equation} gives
\begin{subequations}\label{momentum_transverse_relations}
\begin{gather}
    q_{u^yu^y}-zq_{u^xu^x}=0,\\
    -q_{u^xu^x}+zq_{d^xd^x}=0,\\
    q_{u^xu^x}-zq_{d^yd^y}=0,\\
    -gq_{u^xu^x}+zq_{u^xd^x}=0,\\
    -gzq_{u^xu^x}+q_{u^yd^y}=0,\\
    zq_{u^xu^x}
    -q_{d^xd^x}
    -gzq_{u^xd^x}
    +gq_{u^xd^x}
    =0.
\end{gather}
\end{subequations}
These relations lead to
\begin{align}\label{momentum_key_relation}
    \frac{(z-1)(z+1-g^2)}{z}
    q_{u^xu^x}
    =
    0.
\end{align}
For \(z\neq1\), \(z^N=1\), and real \(g\neq0\), the prefactor in Eq.~\eqref{momentum_key_relation} is nonzero. Indeed, if \(z+1-g^2=0\), then \(z=g^2-1\) is real. Since \(|z|=1\), this would require \(z=\pm1\); \(z=1\) is excluded, whereas \(z=-1\) would imply \(g=0\). Hence \(q_{u^xu^x}=0\). Equations~\eqref{momentum_transverse_relations} then imply
\begin{align}
    q_{u^yu^y}
    =
    q_{d^xd^x}
    =
    q_{d^yd^y}
    =
    q_{u^xd^x}
    =
    q_{u^yd^y}
    =
    0.
\end{align}
}

{For $u^zu^z$, $d^zd^z$, $u^zd^z$, and $d^zu^z$, we extract the coefficients of \(u^xu^yu^z\), \(d^xd^yu^z\), \(u^zu^yu^x\), and \(u^xu^yd^z\):
\begin{subequations}
\begin{align}
    -2q_{u^zu^z}+q_{d^zu^z}&=0,\\
    q_{u^zu^z}-2q_{d^zu^z}&=0,\\
    2q_{u^zu^z}-q_{u^zd^z}&=0,\\
    q_{d^zd^z}-2q_{u^zd^z}&=0.
\end{align}
\end{subequations}
These equations immediately yield
\begin{align}
    q_{u^zu^z}
    =
    q_{d^zu^z}
    =
    q_{u^zd^z}
    =
    q_{d^zd^z}
    =
    0.
\end{align}
Therefore the momentum-\(z\) kernel is trivial for every \(z\neq1\),
\begin{align}
    \mathcal B_{\le,z}^{(2)}(H_M)=0,
    \qquad z\neq1.
\end{align}
Combining this result with the zero-momentum calculation above, we obtain
\begin{align}
    \mathcal B_{\le,z}^{(2)}(H_M)
    =
    \begin{cases}
        \mathbb C H_M^{(2)}, & z=1,\\[1mm]
        0, & z\neq1,
    \end{cases}
\end{align}
and hence
\begin{align}
    \mathcal B_{\le}^{(2)}(H_M)
    =
    \mathbb C H_M^{(2)}.
\end{align}
}

\begin{widetext}
\section{\label{sec_appendix:nonintegrabiility_full_Motzkin}
Detailed proof for the nonintegrability of the full Motzkin spin chain}
{
In this section, we give an explicit algebraic obstruction to the existence of a two-local compensation term \(A^{(2)}\) satisfying Eq.~\eqref{eq:len_2_local_conservation_condition}. It is sufficient to find three-local components whose cancellation imposes incompatible constraints on the coefficients of \(A^{(2)}\). We consider the two components \(u^x_j u^x_{j+1}v_{j+2}\) and \(u^x_j d^x_{j+1}v_{j+2}\).}

{
We first consider \(u^x_j u^x_{j+1}v_{j+2}\). Using the correct coefficients of \(\iota_2(H^{(2)})\) for the full Motzkin chain, all commutators contributing to this component are
\begin{subequations}
\label{commutator_uxuxv}
\begin{align}
\left[
\frac{i}{2}
u^x_j u^z_{j+1}u^y_{j+2},
-\frac{g}{2}
u^y_{j+1}d^y_{j+2}
\right]
&=
\frac{g}{4}
u^x_j u^x_{j+1}v_{j+2},
\\
\left[
\frac{ig}{2}
u^x_j u^z_{j+1}d^y_{j+2},
-\frac{1}{2}
u^y_{j+1}u^y_{j+2}
\right]
&=
\frac{g}{4}
u^x_j u^x_{j+1}v_{j+2},
\\
\left[
\frac{ig}{2}
u^x_j d^z_{j+1}d^y_{j+2},
-\frac{1}{2}
u^x_{j+1}u^x_{j+2}
\right]
&=
\frac{g}{8}
u^x_j u^x_{j+1}v_{j+2}
+
\frac{ig}{8}
u^x_j u^y_{j+1}w_{j+2},
\\
\left[
\frac{ig}{2}
u^x_j d^z_{j+1}d^y_{j+2},
-\frac{1}{2}
u^y_{j+1}u^y_{j+2}
\right]
&=
-\frac{g}{8}
u^x_j u^x_{j+1}v_{j+2}
-
\frac{ig}{8}
u^x_j u^y_{j+1}w_{j+2},
\\
\left[
-\frac{g}{4}
u^x_j w_{j+1}u^x_{j+2},
-\frac{1}{2}
d^x_{j+1}d^x_{j+2}
\right]
&=
\frac{g}{16}
u^x_j u^x_{j+1}v_{j+2}
+
\frac{ig}{16}
u^x_j u^y_{j+1}w_{j+2},
\\
\left[
-\frac{g}{4}
u^x_j w_{j+1}u^x_{j+2},
-\frac{1}{2}
d^y_{j+1}d^y_{j+2}
\right]
&=
\frac{g}{16}
u^x_j u^x_{j+1}v_{j+2}
+
\frac{ig}{16}
u^x_j u^y_{j+1}w_{j+2},
\\
\left[
\frac{ig}{4}
u^x_j v_{j+1}u^y_{j+2},
-\frac{1}{2}
d^x_{j+1}d^x_{j+2}
\right]
&=
-\frac{g}{16}
u^x_j u^x_{j+1}v_{j+2}
-
\frac{ig}{16}
u^x_j u^y_{j+1}w_{j+2},
\\
\left[
\frac{ig}{4}
u^x_j v_{j+1}u^y_{j+2},
-\frac{1}{2}
d^y_{j+1}d^y_{j+2}
\right]
&=
-\frac{g}{16}
u^x_j u^x_{j+1}v_{j+2}
-
\frac{ig}{16}
u^x_j u^y_{j+1}w_{j+2}.
\end{align}
\end{subequations}
The remaining terms in \(\iota_2(H^{(2)})\), as well as the one-site part of \(H_M\), do not generate \(u^x_j u^x_{j+1}v_{j+2}\). Summing the coefficients in Eqs.~\eqref{commutator_uxuxv}, the coefficient of \(u^x_j u^x_{j+1}v_{j+2}\) generated by \([\iota_2(H^{(2)}),H_M]\) is \(g/2\).
}

{
We next consider the possible contribution from the general two-local compensation term \(A^{(2)}\). Since the rightmost operator is \(v_{j+2}\), the one-site commutation relations show that the only two-local coefficient capable of generating either of the two components considered here is \(q_{wv}\). For \(u^x_j u^x_{j+1}v_{j+2}\), the relevant commutator is
\begin{equation}
\left[
q_{wv}w_{j+1}v_{j+2},
-\frac{g}{2}u^x_jd^x_{j+1}
\right]
=
-\frac{g}{2}q_{wv}
u^x_j u^x_{j+1}v_{j+2}.
\label{compensation_uxuxv}
\end{equation}
Cancellation of the \(u^x_j u^x_{j+1}v_{j+2}\) component therefore requires
\begin{equation}
\frac{g}{2}
-\frac{g}{2}q_{wv}
=0.
\label{constraint_qwv_1}
\end{equation}
For \(g\neq0\), this gives
\begin{equation}
q_{wv}=1.
\label{qwv_first}
\end{equation}
}

{
We now turn to the component \(u^x_j d^x_{j+1}v_{j+2}\). All commutators generated by \([\iota_2(H^{(2)}),H_M]\) that contribute to this component are
\begin{subequations}
\label{commutator_uxdxv}
\begin{align}
\left[
\frac{i}{2}
u^x_j u^z_{j+1}u^y_{j+2},
-\frac{1}{2}
d^x_{j+1}d^x_{j+2}
\right]
&=
\frac{1}{8}
u^x_j d^x_{j+1}v_{j+2}
+
\frac{i}{8}
u^x_j d^y_{j+1}w_{j+2},
\\
\left[
\frac{i}{2}
u^x_j u^z_{j+1}u^y_{j+2},
-\frac{1}{2}
d^y_{j+1}d^y_{j+2}
\right]
&=
-\frac{1}{8}
u^x_j d^x_{j+1}v_{j+2}
-
\frac{i}{8}
u^x_j d^y_{j+1}w_{j+2},
\\
\left[
\frac{1-g^2}{4}
u^x_j w_{j+1}d^x_{j+2},
-\frac{1}{2}
u^x_{j+1}u^x_{j+2}
\right]
&=
\frac{1-g^2}{16}
u^x_j d^x_{j+1}v_{j+2}
+
\frac{i(1-g^2)}{16}
u^x_j d^y_{j+1}w_{j+2},
\\
\left[
\frac{1-g^2}{4}
u^x_j w_{j+1}d^x_{j+2},
-\frac{1}{2}
u^y_{j+1}u^y_{j+2}
\right]
&=
\frac{1-g^2}{16}
u^x_j d^x_{j+1}v_{j+2}
+
\frac{i(1-g^2)}{16}
u^x_j d^y_{j+1}w_{j+2},
\\
\left[
\frac{i(g^2-1)}{4}
u^x_j v_{j+1}d^y_{j+2},
-\frac{1}{2}
u^x_{j+1}u^x_{j+2}
\right]
&=
\frac{g^2-1}{16}
u^x_j d^x_{j+1}v_{j+2}
+
\frac{i(g^2-1)}{16}
u^x_j d^y_{j+1}w_{j+2},
\\
\left[
\frac{i(g^2-1)}{4}
u^x_j v_{j+1}d^y_{j+2},
-\frac{1}{2}
u^y_{j+1}u^y_{j+2}
\right]
&=
\frac{g^2-1}{16}
u^x_j d^x_{j+1}v_{j+2}
+
\frac{i(g^2-1)}{16}
u^x_j d^y_{j+1}w_{j+2},
\\
\left[
-\frac{g}{4}
u^x_j w_{j+1}u^x_{j+2},
-\frac{g}{2}
u^x_{j+1}d^x_{j+2}
\right]
&=
-\frac{g^2}{16}
u^x_j d^x_{j+1}v_{j+2}
+
\frac{ig^2}{16}
u^x_j d^y_{j+1}w_{j+2},
\\
\left[
-\frac{g}{4}
u^x_j w_{j+1}u^x_{j+2},
-\frac{g}{2}
u^y_{j+1}d^y_{j+2}
\right]
&=
\frac{g^2}{16}
u^x_j d^x_{j+1}v_{j+2}
-
\frac{ig^2}{16}
u^x_j d^y_{j+1}w_{j+2},
\\
\left[
\frac{ig}{4}
u^x_j v_{j+1}u^y_{j+2},
-\frac{g}{2}
u^x_{j+1}d^x_{j+2}
\right]
&=
-\frac{g^2}{16}
u^x_j d^x_{j+1}v_{j+2}
+
\frac{ig^2}{16}
u^x_j d^y_{j+1}w_{j+2},
\\
\left[
\frac{ig}{4}
u^x_j v_{j+1}u^y_{j+2},
-\frac{g}{2}
u^y_{j+1}d^y_{j+2}
\right]
&=
\frac{g^2}{16}
u^x_j d^x_{j+1}v_{j+2}
-
\frac{ig^2}{16}
u^x_j d^y_{j+1}w_{j+2}.
\end{align}
\end{subequations}
The coefficients of \(u^x_j d^x_{j+1}v_{j+2}\) in Eqs.~\eqref{commutator_uxdxv} cancel exactly, so \([\iota_2(H^{(2)}),H_M]\) gives no net contribution to this three-local component.
}

{
The two-local compensation term, however, gives
\begin{equation}
\left[
q_{wv}w_{j+1}v_{j+2},
-\frac{1}{2}u^x_ju^x_{j+1}
\right]
=
\frac{1}{2}q_{wv}
u^x_jd^x_{j+1}v_{j+2}.
\label{compensation_uxdxv}
\end{equation}
Therefore, cancellation of the \(u^x_jd^x_{j+1}v_{j+2}\) component requires
\begin{equation}
\frac{1}{2}q_{wv}=0,
\label{constraint_qwv_2}
\end{equation}
which gives
\begin{equation}
q_{wv}=0.
\label{qwv_second}
\end{equation}
}

{
Equations~\eqref{qwv_first} and \eqref{qwv_second} are mutually incompatible. Hence no two-local compensation term \(A^{(2)}\) can eliminate all three-local terms generated by \([\iota_2(H^{(2)})+A^{(2)},H_M]\), and Eq.~\eqref{eq:len_2_local_conservation_condition} cannot be satisfied. This completes the proof of Theorem~\ref{theorem:full_motzkin_nonintegrability}.
}
\end{widetext}

\section{\label{sec_appendix:Q3_free_Motzkin}
Conservation of the boost-generated charge in the free Motzkin spin chain}

In this section we give the explicit form of the boost-generated charge of the free Motzkin spin chain introduced in Sec.~\ref{sec:integrability_free} and verify its conservation by a direct calculation. The boost-generated three-local charge of the free Motzkin spin chain is given by Eq.~\eqref{eq:Q3_free_periodized}. It is anti-Hermitian with this convention. The Hermitian representative is \(iQ^{(3)}_{\mathrm{free}}\).

Before presenting the expansion of \(Q^{(3)}_{\mathrm{free}}\) explicitly, it is useful to introduce the first nontrivial conserved charge of the spin-\(1/2\) XXX chain. With the convention of the Hamiltonian density of XXX spin chain
\begin{equation}
h_{\mathrm{XXX},j}
=
\frac{1}{2}
\left(
I
-
\sum_{\alpha=x,y,z}
\sigma^\alpha_j \sigma^\alpha_{j+1}
\right),
\end{equation}
with the three Pauli matrices $\sigma^\alpha$ with $\alpha = x,y,z$, the boost-generated charge is
\begin{multline}
Q^{(3)}_{\mathrm{XXX}}
=
\sum_j
\bigl[
h_{\mathrm{XXX},j},
h_{\mathrm{XXX},j+1}
\bigr] \\
=
\frac{i}{2}
\sum_j
\sum_{\alpha,\beta,\gamma=x,y,z}
\epsilon_{\alpha\beta\gamma}\,
\sigma^\alpha_j
\sigma^\gamma_{j+1}
\sigma^\beta_{j+2}.
\end{multline}
Thus \(Q^{(3)}_{\mathrm{XXX}}\) is the usual current-type local conserved charge generated by the commutator of two neighboring XXX densities~\cite{Grabowski1994QuantumIntegrals}.

The free Motzkin density has a directly analogous structure. The boost-generated three-local charge of the free Motzkin spin chain given by Eq.~\eqref{eq:Q3_free_periodized} can be decomposed as
\begin{multline}
Q^{(3)}_{\mathrm{free}}
=
\sum_j
[h_j,h_{j+1}] \\
=
\sum_j
\left(
J_{u,j}+J_{d,j}+C_{ud,j}+C_{du,j}
\right),
\end{multline}
where
\begin{subequations}
\begin{align}
& J_{u,j}=[h^\text{I}_{\text{free},j},h^\text{I}_{\text{free},j+1}],
& J_{d,j}=[h^\text{II}_{\text{free},j},h^\text{II}_{\text{free},j+1}],\\
& C_{ud,j}=[h^\text{I}_{\text{free},j},h^\text{II}_{\text{free},j+1}],
& C_{du,j}=[h^\text{II}_{\text{free},j},h^\text{I}_{\text{free},j+1}].
\end{align}
\end{subequations}
The first two terms are XXX-like charges embedded in the two subspaces, with the expressions
\begin{subequations}
\begin{align}
J_{u,j}
&=
\frac{i}{2}
\sum_{\alpha,\beta,\gamma=x,y,z}
\epsilon_{\alpha\beta\gamma}\,
u^\alpha_j
u^\gamma_{j+1}
u^\beta_{j+2},
\\
J_{d,j}
&=
\frac{i}{2}
\sum_{\alpha,\beta,\gamma=x,y,z}
\epsilon_{\alpha\beta\gamma}\,
d^\alpha_j
d^\gamma_{j+1}
d^\beta_{j+2}.
\end{align}
\end{subequations}
They are obtained from the XXX charge by the replacements \(\sigma^\alpha\mapsto u^\alpha\) and \(\sigma^\alpha\mapsto d^\alpha\), respectively. However, the free Motzkin chain is not a direct sum of two independent XXX chains. The \((u,f)\) and \((f,d)\) subspaces share the same flat state \(|f\rangle\), and therefore their one-site operator algebras are not mutually commuting. Equivalently, if we set
\begin{equation}
u^0=I^u,\quad d^0=I^d,\quad
\eta_0=1,\quad \eta_x=\eta_y=\eta_z=-1,
\end{equation}
the cross terms can be written compactly as
\begin{subequations}
\begin{align}
C_{ud,j}
&=
\frac{1}{4}
\sum_{a,b=0,x,y,z}
\eta_a\eta_b\,
u^a_j
\bigl[u^a,d^b\bigr]_{j+1}
d^b_{j+2},
\\
C_{du,j}
&=
\frac{1}{4}
\sum_{a,b=0,x,y,z}
\eta_a\eta_b\,
d^a_j
\bigl[d^a,u^b\bigr]_{j+1}
u^b_{j+2}.
\end{align}
\end{subequations}
These cross terms would vanish for two independent XXX chains, but they are nonzero in the free Motzkin chain because both embedded spin-\(1/2\) subspaces act on the shared state \(|f\rangle\). Therefore \(Q^{(3)}_{\mathrm{free}}\) has the same origin as the XXX charge, while representing genuinely coupled two-subspace terms.

After rewriting the density in the independent one-site basis set \({\mathcal S}\) defined in Eq.~\eqref{spin-1_basis}, the charge takes the following explicit form:
\begin{widetext}
\begin{multline}
\label{eq:B_generated_result}
Q_\mathrm{free}^{(3)}
= \sum_j \bigg(
\frac{i}{2}\Big(
u^x_j u^z_{j+1} u^y_{j+2}
-
u^y_j u^z_{j+1} u^x_{j+2}
+
d^x_j d^z_{j+1} d^y_{j+2}
-
d^y_j d^z_{j+1} d^x_{j+2}
\Big)
\\
+\frac{i}{3}\Big(
- u^x_j u^y_{j+1} u^z_{j+2}
+ u^y_j u^x_{j+1} u^z_{j+2}
- u^z_j u^x_{j+1} u^y_{j+2}
+ u^z_j u^y_{j+1} u^x_{j+2}
\\
+ u^x_j u^y_{j+1} d^z_{j+2}
- u^y_j u^x_{j+1} d^z_{j+2}
+ d^z_j u^x_{j+1} u^y_{j+2}
- d^z_j u^y_{j+1} u^x_{j+2}
\\
+ d^x_j d^y_{j+1} u^z_{j+2}
- d^y_j d^x_{j+1} u^z_{j+2}
- d^x_j d^y_{j+1} d^z_{j+2}
+ d^y_j d^x_{j+1} d^z_{j+2}
\\
- d^z_j d^x_{j+1} d^y_{j+2}
+ d^z_j d^y_{j+1} d^x_{j+2}
+ u^z_j d^x_{j+1} d^y_{j+2}
- u^z_j d^y_{j+1} d^x_{j+2}
\\
+ d^x_j d^y_{j+1}
- d^y_j d^x_{j+1}
- u^x_j u^y_{j+1}
+ u^y_j u^x_{j+1}
\Big)
\\
+\frac14\Big(
u^x_j w_{j+1} d^x_{j+2}
- d^x_j w_{j+1} u^x_{j+2}
- u^y_j w_{j+1} d^y_{j+2}
+ d^y_j w_{j+1} u^y_{j+2}
\Big)
\\
+\frac{i}{4}\Big(
- u^x_j v_{j+1} d^y_{j+2}
- u^y_j v_{j+1} d^x_{j+2}
+ d^x_j v_{j+1} u^y_{j+2}
+ d^y_j v_{j+1} u^x_{j+2}
\Big)
\bigg).
\end{multline}
\end{widetext}
The two-site terms in the second bracket are two-local components of the boost-generated charge. They are not added as independent compensation terms. Rather, they arise automatically when the local density \([h_j,h_{j+1}]\) is rewritten in the independent traceless basis.

We now prove that it is a conserved charge satisfying
\begin{equation}
    [Q_\text{free}^{(3)},H_{\mathrm{free}}]=0 .
    \label{eq:Q3_appendix_conservation_goal}
\end{equation}
Because the charge density \(q^{(3)}_j=[h_j,h_{j+1}]\) is supported on sites \(j,j+1,j+2\), only the densities \(h_{j-1},h_j,h_{j+1},h_{j+2}\) can contribute to its commutator with \(H_{\mathrm{free}}\). Hence
\begin{multline}
    [Q_\text{free}^{(3)},H_{\mathrm{free}}]
    =
    \sum_j
    \Big(
    \left[q^{(3)}_j,h_{j-1}\right]
    +
    \left[q^{(3)}_j,h_j\right]
    \\
    +
    \left[q^{(3)}_j,h_{j+1}\right]
    +
    \left[q^{(3)}_j,h_{j+2}\right]
    \Big).
    \label{eq:Q3_commutator_local_decomposition}
\end{multline}

The possible four-local terms cancel identically by the Jacobi identity. More explicitly, the four-local contribution supported on sites \(j,j+1,j+2,j+3\) is $[[h_j,h_{j+1}],h_{j+2}] + [[h_{j+1},h_{j+2}],h_j]$. Since \([h_j,h_{j+2}]=0\), the Jacobi identity gives
\begin{equation}
    [[h_j,h_{j+1}],h_{j+2}]
    +
    [[h_{j+1},h_{j+2}],h_j]
    =
    0 .
    \label{eq:four_local_cancellation}
\end{equation}
Therefore it remains only to verify the cancellation of the length-three and length-two components.

The rest of the proof is a direct commutation relation check. For convenience we split the expansion in Eq.~\eqref{eq:B_generated_result} into its three-site part and its two-site part. The commutators between the three-site part of \(Q^{(3)}\) and the two-site Hamiltonian densities are listed in Tables~\ref{table:com_iota_2_H,H_1-1}--\ref{table:com_iota_2_H,H_R3-2}. In these tables, the blue- and green-colored operators indicate the spatial overlap in the commutator. The auxiliary projectors \(I^u\), \(I^d\), and \(X^{ff}=|f\rangle\langle f|\) are used only as a compact notation. The final expressions are rewritten in the independent basis. After summing all entries in Tables~\ref{table:com_iota_2_H,H_1-1}--\ref{table:com_iota_2_H,H_R3-2}, the remaining length-three terms are
\begin{gather}
-\frac29(u^z-d^z)u^xu^x,\qquad
-\frac29(u^z-d^z)u^yu^y,\nonumber\\
-\frac29(u^z-d^z)d^xd^x,\qquad
-\frac29(u^z-d^z)d^yd^y,\nonumber\\
\frac29u^xu^x(u^z-d^z),\qquad
\frac29u^yu^y(u^z-d^z),\nonumber\\
\frac29d^xd^x(u^z-d^z),\qquad
\frac29d^yd^y(u^z-d^z).
\label{remain_Q3}
\end{gather}
Here and below the site labels are omitted. The relative ordering of the operators indicates their positions on consecutive sites.

Next, the commutators between the three-site part of \(Q^{(3)}\) and the one-site part of the Hamiltonian are listed in Tables~\ref{table:com_iota_2_H,H(1)}--\ref{table:com_iota_2_H,H(1)_3}. Their sum vanishes exactly. Thus the only remaining length-three terms are those displayed in Eq.~\eqref{remain_Q3}. We then include the two-site part of \(Q_{\mathrm{free}}^{(3)}\). Its commutators with the two-site part of \(H_{\mathrm{free}}\) are summarized in Tables~\ref{table:com_Q2_H2_part1} and \ref{table:com_Q2_H2_part2}. The sum of these contributions is precisely the negative of Eq.~\eqref{remain_Q3}. Hence all length-three terms cancel.

Finally, the possible length-two contributions are obtained from the commutators of the two-site part of \(Q^{(3)}\) with the full free Hamiltonian under a two-site overlap. They are listed in Tables~\ref{table:com_Q2_H2_overlap}-- \ref{table:com_Q2_H1}. Summing the entries in these three tables gives zero. Therefore all length-two terms also cancel.

Combining the cancellations of the four-local sector Eq.~\eqref{eq:four_local_cancellation}, the length-three sector, and the length-two sector, we finally obtain
\begin{equation}
    [Q_{\mathrm{free}}^{(3)},H_{\mathrm{free}}]=0 .
\end{equation}
This completes the explicit verification that the boost-generated charge \(Q_{\mathrm{free}}^{(3)}=\sum_j[h_j,h_{j+1}]\) is conserved for the free Motzkin spin chain.

{
\section{\label{sec_appendix:Motzkin_XXX_intertwiner}
Non-invertible intertwining relation with the XXX model}}

{
The XXX-like structure discussed in Sec.~\ref{subsec:free_structure} can also be understood at the \(R\)-matrix level. Consider the local map from the three-state Motzkin space to an effective spin-\(1/2\) space,
\begin{equation}
    n=\begin{pmatrix}
        0 & 1 & 0\\
        1/\sqrt{2} & 0 & 1/\sqrt{2}
    \end{pmatrix},
\end{equation}
where the Motzkin basis is ordered as \(\{|u\rangle,|f\rangle,|d\rangle\}\). Its action is
\begin{equation}
    n|f\rangle=|\uparrow\rangle,
    \qquad
    n|u\rangle=n|d\rangle
    =\frac{1}{\sqrt{2}}|\downarrow\rangle .
\end{equation}
Thus the map identifies the two states \(u\) and \(d\), retaining only the binary distinction between \(|f\rangle\) and the \(\{|u\rangle,|d\rangle\}\) sector.}

{
Defining the two-site map
\begin{equation}
    N=n\otimes n ,
\end{equation}
and using the explicit free-Motzkin \(R\)-matrix \(\check R_{\mathrm M}(\lambda)\) given in Ref.~\cite{Hao2022ExactSO}, one finds the following non-invertible intertwining relation with the corresponding spin-\(1/2\) rational XXX \(R\)-matrix:
\begin{equation}
    N\,\check R_{\mathrm M}(\lambda)
    =
    \check R_{\mathrm{XXX}}(\lambda)\,N .
    \label{eq:Motzkin_XXX_intertwiner}
\end{equation}
Here the two \(R\)-matrices are understood up to the spectral-parameter and normalization conventions adopted in their respective definitions.
}

{
Importantly, \(n\) is not invertible, since
\begin{equation}
    \ker n
    =
    \operatorname{span}\{|u\rangle-|d\rangle\}.
\end{equation}
Equation~\eqref{eq:Motzkin_XXX_intertwiner} therefore does not imply an equivalence between the free Motzkin and XXX models. Rather, it shows that after the distinction between \(u\) and \(d\) is removed, the free-Motzkin \(R\)-matrix reduces to an effective XXX-type structure. This provides an algebraic counterpart of the binary reduction discussed in the main text and helps explain the XXX-like structure appearing in the local conserved charges.}

\section{\label{sec_appendix:Reshetikhin_condition_minimal}
Boost obstruction in minimal Motzkin spin chains}

In this section we provide the mathematical details of the Reshetikhin-condition test for the minimal Motzkin spin chain with the Hamiltonian \(H_{\mathrm I}\) in Eq.~\eqref{eq:minimal_Hamiltonians}. We show that the standard boost-generated three-local operator of the minimal Motzkin spin chain cannot be a conserved charge. 

Based on the boost operator in the form of Eq. \eqref{eq:boost_free_infinite}, we obtain the standard boost-generated three-local operator of the minimal Motzkin spin chain \(H_{\mathrm I}\), given by
\begin{multline}
Q^{(3)}_{\mathrm b,I}
    =
    \sum_j
    [h^{\mathrm I}_j,h^{\mathrm I}_{j+1}]\\
    =
    \sum_j \frac{i}{2}
    \Big(
        u^x_j u^z_{j+1} u^y_{j+2}
        -
        u^y_j u^z_{j+1} u^x_{j+2}
        -
        u^x_j u^y_{j+1} u^z_{j+2}
        \\
        +
        u^y_j u^x_{j+1} u^z_{j+2}
        -
        u^z_j u^x_{j+1} u^y_{j+2}
        +
        u^z_j u^y_{j+1} u^x_{j+2}
    \Big).
    \label{eq:appendix_Q3_boost_HI}
\end{multline}
This is the analog of the boost-generated charge of the free Motzkin spin chain given by Eq. \eqref{eq:B_generated_result}, but now only the \(u\)-\(f\) kinetic projector is retained.

Next, we evaluate the commutator $[Q^{(3)}_{\mathrm b,I},H_{\mathrm I}]$. The nonzero contributions are listed in Table~\ref{table:com_iota_2_H,Hfree1}. After summing all translated terms, the length-three residual contains the following terms
\begin{gather}
    I^u_j u^x_{j+1} u^x_{j+2},
    \qquad
    I^u_j u^y_{j+1} u^y_{j+2},
    \qquad
    I^u_j u^z_{j+1} u^z_{j+2},
    \nonumber\\
    -u^x_j u^x_{j+1} I^u_{j+2},
    \qquad
    -u^y_j u^y_{j+1} I^u_{j+2},
    \qquad
    -u^z_j u^z_{j+1} I^u_{j+2},
    \label{eq:appendix_residual_HI_Iu}
\end{gather}
up to the common nonzero coefficients displayed in the table. Expressing $I^u$ in terms of $I$, $u^z$, and $d^z$ using Eq.~\eqref{Iu_Id_decomposition}, and discarding identity contributions that cancel in the translational sum, one obtains in particular the diagonal operators $2d^z_j u^z_{j+1}u^z_{j+2}/3$ and $-2u^z_j u^z_{j+1}d^z_{j+2}/3$.

We now explain why these terms cannot be removed by adding a two-local compensation operator. Let
\begin{equation}
    A^{(2)}=\sum_j A^{(2)}_j,    
\end{equation}
be a general translationally invariant two-local operator written in the independent local basis. The length-three part of \([A^{(2)},H_{\mathrm I}]\) has the form
\begin{equation}
\label{eq:appendix_A2_map}
\big([A^{(2)},H_{\mathrm I}]\big)^{(3)} 
    =
    \sum_j
    \left(
        [A^{(2)}_{j},h^{\mathrm I}_{j+1}]
        +
        [A^{(2)}_{j+1},h^{\mathrm I}_{j}]
    \right).
\end{equation}
To generate a fully diagonal three-site string, the Hamiltonian factor on the nonoverlapping site must be diagonal. In the density \(h^{\mathrm I}\), this also makes its factor on the overlapping site diagonal, and the diagonal part of a commutator with a diagonal matrix vanishes. Conversely, the transverse Hamiltonian terms leave an off-diagonal factor on the nonoverlapping site. Hence the fully diagonal projection of the length-three part of \([A^{(2)},H_{\mathrm I}]\) is zero for every \(A^{(2)}\).

Equivalently, the diagonal operators in $2d^z_j u^z_{j+1}u^z_{j+2}/3$ and $-2u^z_j u^z_{j+1}d^z_{j+2}/3$ lie outside the image of the linear map
\begin{equation}
    A^{(2)}_{j}
    \mapsto
    \left(
        \left[A^{(2)}_{j},h^{\mathrm I}_{j+1}\right]
        +
        \left[A^{(2)}_{j+1},h^{\mathrm I}_{j}\right]
    \right)^{(3)} .
\end{equation}
Therefore no two-local \(A^{(2)}\) can cancel the residual of $2d^z_j u^z_{j+1}u^z_{j+2}/3$ and $-2u^z_j u^z_{j+1}d^z_{j+2}/3$. We conclude that the boost-generated three-local operator cannot be a conserved charge of \(H_{\mathrm I}\). Thus the standard Reshetikhin integrability test fails for the minimal Motzkin spin chain. The same conclusion holds for \(H_{\mathrm {II}}\) by the symmetry \(u\leftrightarrow d\). We emphasize that it does not imply the absence of local conserved charges of the minimal Motzkin spin chain. It only shows that the local charges cannot be generated by the standard boost mechanism.

\section{Integrability tests for the truncated Motzkin spin chains}

\label{sec_appendix:truncated_motzkin}

In this section we summarize the integrability test for the two truncated Motzkin spin chains. These models are obtained by retaining only one of the two kinetic channels of the free Motzkin Hamiltonian while keeping the interaction term. For real nonzero coupling $g\neq 0$, we define
\begin{subequations}
\begin{align}
    H_\text{trun}^{\mathrm{I}} &= \sum_j \left(h_{\mathrm{free},j}^{\mathrm{I}} + g h_{\mathrm{int},j}\right), \\
    H_\text{trun}^{\mathrm{II}} &= \sum_j \left(h_{\mathrm{free},j}^{\mathrm{II}} + g h_{\mathrm{int},j}\right),
\end{align}
\end{subequations}
where the Hamiltonian densities are given by Eq. \eqref{Motzkin_projectors}. The two truncated Hamiltonians are related by charge conjugation followed by spatial parity. Let
\begin{equation}
    \mathcal C
    =
    \begin{pmatrix}
        0 & 0 & 1\\
        0 & 1 & 0\\
        1 & 0 & 0
    \end{pmatrix},
\end{equation}
{which exchanges \(u\) and \(d\) while leaving \(f\) unchanged on each site. The corresponding global charge-conjugation operator is}
\begin{equation}
    {
    \mathcal C_{\mathrm{tot}}
    =
    \bigotimes_{j=1}^{N}\mathcal C_j
    =
    \mathcal C^{\otimes N}.}
\end{equation}
{Let \(\mathcal P\) denote spatial inversion and define \(\Gamma=\mathcal P\mathcal C_{\mathrm{tot}}\). Then \(\Gamma\) maps the two Hamiltonians into each other,}
\begin{equation}
\label{eq:truncated_symmetry}
    \Gamma H_\text{trun}^{\mathrm{I}}\Gamma^{-1}=H_\text{trun}^{\mathrm{II}}.
\end{equation}
Therefore it is sufficient to carry out the explicit calculation for $H_\text{trun}^{\mathrm{I}}$.

We first show that the truncated Motzkin spin chain breaks the injectivity condition required in Hokkyo's nonintegrability theorem in Sec. \ref{sec_appendix:truncated_injectivity}. Then we verify that the truncated models still satisfy the two-local conservation condition in Sec. \ref{sec_appendix:truncated_2local}. {Next, we show that the standard boost-generated three-local candidate is not a conserved charge of the truncated models in Sec. \ref{sec_appendix:truncated_3local}. Finally, Sec.~\ref{sec_appendix:truncated_level_statistics} presents the symmetry-resolved level statistics.}

\subsection{\label{sec_appendix:truncated_injectivity} Failure of injectivity in truncated Motzkin spin chains}

Although the full Motzkin Hamiltonian satisfies the injectivity condition, the truncated Hamiltonians do not. We denote by $h^{\mathrm{I},(2)}_{j}$ and $h^{\mathrm{II},(2)}_{j}$ the strictly two-local, traceless parts of the Hamiltonian densities of $H_\text{trun}^{\mathrm{I}}$ and $H_\text{trun}^{\mathrm{II}}$, respectively. A direct calculation gives
\begin{equation}
    \left[
        (u^z+2d^z)_j \otimes I_{j+1},
        h^{\mathrm{I},(2)}_{j}
    \right]=0,
\end{equation}
where
\begin{equation}
    u^z+2d^z=\operatorname{diag}(1,1,-2).
\end{equation}
Thus the left injectivity condition fails for $H_\text{trun}^{\mathrm{I}}$. Equivalently, the local density of $H_\text{trun}^{\mathrm{I}}$ cannot distinguish the two-dimensional subspace spanned by $\{|u\rangle,|f\rangle\}$ on its left leg, because both $H_{\mathrm{free}}^{\mathrm{I}}$ and $H_{\mathrm{int}}$ act on that leg only through operators inside the $u$-$f$ sector.

By the unitary equivalence between $H_\text{trun}^{\mathrm{I}}$ and $H_\text{trun}^{\mathrm{II}}$, the corresponding right injectivity condition fails for $H_\text{trun}^{\mathrm{II}}$. Explicitly,
\begin{equation}
    \left[
        I_j \otimes (2u^z+d^z)_{j+1},
        h^{\mathrm{II},(2)}_{j}
    \right]=0,
\end{equation}
where
\begin{equation}
    2u^z+d^z=\operatorname{diag}(2,-1,-1).
\end{equation}
Consequently, the truncated Motzkin spin chains do not satisfy the injectivity assumption required in Hokkyo's nonintegrability theorem. This point is essential: the algebraic test below can rule out the standard boost-generated three-local operator as a conserved charge, but it cannot by itself be promoted to a rigorous proof excluding all possible higher local conserved charges.

{
\subsection{\label{sec_appendix:truncated_2local}
Two-local conservation condition of truncated Motzkin spin chains}}

{
We next examine the two-local conservation condition without imposing translational invariance on the candidate operator. Since \(H_{\mathrm{trun}}^{\mathrm I}\) is translationally invariant, the strictly two-local operator space can be resolved into lattice-momentum sectors. A general two-local operator in the momentum-\(z\) sector can be written as
\begin{equation}
    A_z^{(2)}
    =
    \sum_j z^{-j} A_j^{(2)},
    \qquad
    z^N=1,
    \label{eq:truncated_2local_momentum}
\end{equation}
where \(A_j^{(2)}\in \mathcal A_{0,j}\otimes\mathcal A_{0,j+1}\). For each momentum sector, we solve
\begin{equation}
    \operatorname{len}
    \!\left(
        [A_z^{(2)},H_{\mathrm{trun}}^{\mathrm I}]
    \right)
    \le 2 .
    \label{eq:truncated_2local_condition}
\end{equation}}

{
For real \(g\neq0\), the resulting momentum-resolved solution spaces are
\begin{equation}
    \mathcal B_{\le,z}^{(2)}
    (H_{\mathrm{trun}}^{\mathrm I})
    =
    \begin{cases}
        \mathbb C\,H_{\mathrm{trun}}^{\mathrm I,(2)},
        & z=1,\\[2mm]
        0,
        & z\neq1.
    \end{cases}
    \label{eq:truncated_2local_momentum_result}
\end{equation}
Thus the translationally invariant sector contains only the strictly two-local Hamiltonian itself, up to an overall scalar, while no nontrivial two-local solution exists in the nonzero-momentum sectors. Combining all momentum sectors gives
\begin{equation}
    \mathcal B_{\le}^{(2)}
    (H_{\mathrm{trun}}^{\mathrm I})
    =
    \mathbb C\,H_{\mathrm{trun}}^{\mathrm I,(2)}.
    \label{eq:truncated_2local_full_result}
\end{equation}
The same result holds for \(H_{\mathrm{trun}}^{\mathrm {II}}\) by the transformation in Eq.~\eqref{eq:truncated_symmetry}. Therefore, the truncated Motzkin chains satisfy the full two-local conservation condition, including all lattice-momentum sectors. Nevertheless, because the injectivity condition fails as shown in Sec.~\ref{sec_appendix:truncated_injectivity}, this result cannot be propagated to higher locality using Hokkyo's isomorphism theorem.}

\subsection{\label{sec_appendix:truncated_3local} Boost obstruction in truncated Motzkin spin chains}

Because injectivity fails, Hokkyo's theorem does not force the leading part of an arbitrary higher local conserved charge to be generated by the standard map from the Hamiltonian. Nevertheless, it is still meaningful to test the canonical boost-generated three-local operator
\begin{equation}
    Q_{\mathrm{trun}}^{(3)}
    =
    \sum_j
    \left(
        \left[h^{\mathrm{I},(2)}_{j},h^{\mathrm{I},(2)}_{j+1}\right]
        + A^{(2)}_j
    \right),
\end{equation}
where $A^{(2)}_j$ is a general translationally invariant two-local compensation term. We ask whether one can choose $A^{(2)}$ such that
\begin{equation}
    \operatorname{len}\!\left([Q_{\mathrm{trun}}^{(3)},H_\text{trun}^{\mathrm{I}}]\right)\le 2.
\end{equation}

{
For \(H_{\mathrm{trun}}^{\mathrm{I}}\), we use the same local obstruction as for the full Motzkin chain and focus on the two three-local structures \(u^x_j u^x_{j+1}v_{j+2}\) and \(u^x_j d^x_{j+1}v_{j+2}\). The relevant local commutator identities have already been listed in Appendix~\ref{sec_appendix:nonintegrabiility_full_Motzkin}, so we only summarize the resulting coefficient constraints here.}

{
For \(u^x_j u^x_{j+1}v_{j+2}\), summing all contributions generated by the boost part \(\sum_j[h_j^{\mathrm{I},(2)},h_{j+1}^{\mathrm{I},(2)}]\) gives the coefficient \(g/2\). Among the general two-local compensation terms, only \(q_{wv}w_{j+1}v_{j+2}\) can contribute to the same three-local structure, with coefficient \(-gq_{wv}/2\). Its cancellation therefore requires
\begin{align}
    \frac{g}{2}
    -
    \frac{g}{2}q_{wv}
    =
    0,
\end{align}
which gives \(q_{wv}=1\) for \(g\neq0\).}

{
In contrast, for \(u^x_j d^x_{j+1}v_{j+2}\), all contributions from the boost part cancel exactly, whereas the same two-local compensation term generates this structure with coefficient \(q_{wv}/2\). Therefore its cancellation requires
\begin{align}
    \frac{1}{2}q_{wv}=0,
\end{align}
and hence \(q_{wv}=0\).}

{
The two conditions on \(q_{wv}\) are mutually incompatible. Consequently, for real \(g\neq0\), no two-local compensation term can make the canonical boost-generated three-local operator satisfy
\begin{equation}
    \operatorname{len}\!
    \left(
        [Q_{\mathrm{trun}}^{(3)},
        H_{\mathrm{trun}}^{\mathrm{I}}]
    \right)
    \le 2.
\end{equation}
By the unitary equivalence between \(H_{\mathrm{trun}}^{\mathrm{I}}\) and \(H_{\mathrm{trun}}^{\mathrm{II}}\), the same conclusion holds for \(H_{\mathrm{trun}}^{\mathrm{II}}\).}

We emphasize again that this is not a rigorous nonintegrability proof of the truncated Motzkin spin chains, since the injectivity assumption is violated. The calculation only shows that the canonical three-local charge generated from the two-local Hamiltonian density fails the required cancellation test. Nevertheless, together with the two-local conservation condition and the absence of any evident higher symmetry beyond the Hamiltonian and the one-site $U(1)$ charge
\begin{equation}
    Q^{(1)}=\sum_j (u^z_j+d^z_j),
\end{equation}
this provides strong evidence that the truncated Motzkin spin chains are not Yang-Baxter integrable. {Since the failure of injectivity prevents this analytic argument from excluding more general higher-local conserved charges, we supplement it in the next subsection with an independent numerical diagnostic based on symmetry-resolved level statistics.}

\begin{figure}[t]
    \centering
    \includegraphics[width=\linewidth,trim=5 18 0 16,clip]{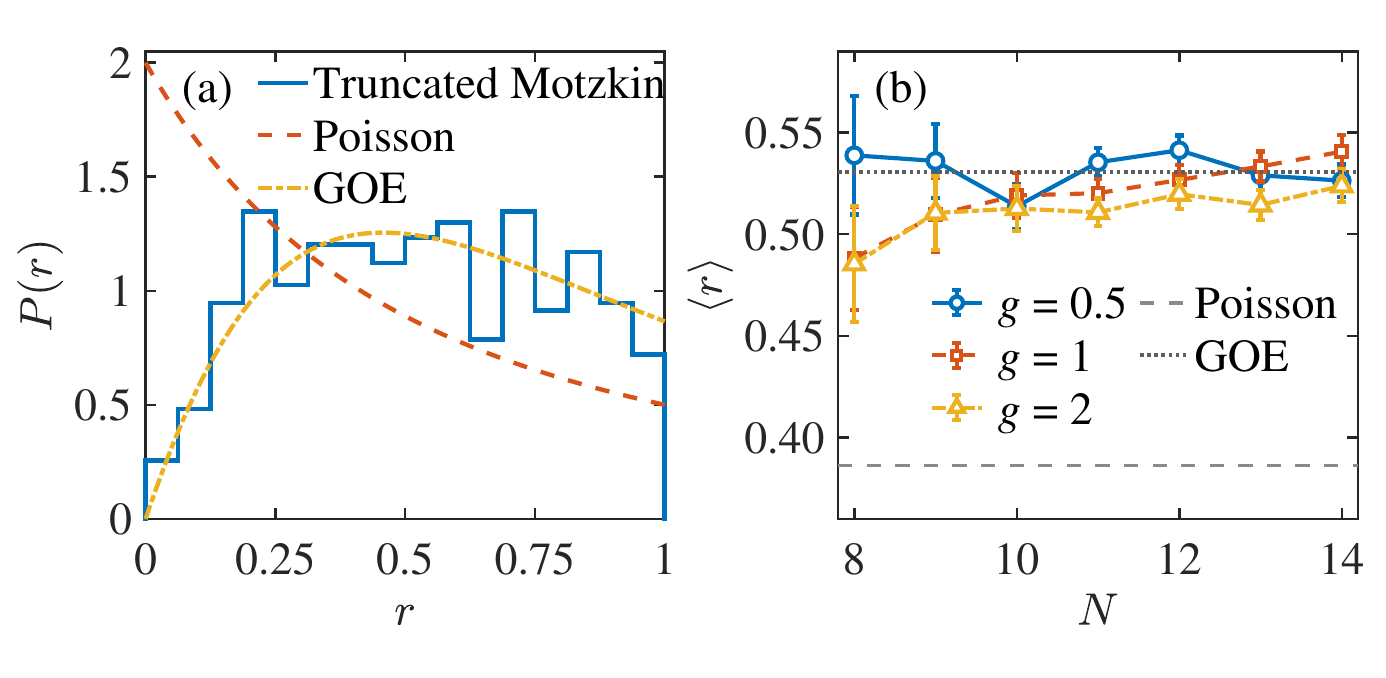}
    \caption{{Symmetry-resolved level statistics of the truncated Motzkin chain \(H_{\mathrm{trun}}^{\mathrm I}\). (a) Distribution \(P(r)\) for \(N=14\), \(M=0\), \(k=0\), and \(g=1\), compared with the Poisson and GOE reference distributions. (b) Mean adjacent-gap ratio \(\langle r\rangle\) versus system size for \(g=0.5,1,\) and \(2\). The horizontal lines indicate the Poisson and GOE benchmark values. Exact zero-energy states are excluded from the statistics.}}
    \label{fig:truncated_level_statistics}
\end{figure}

{
\subsection{\label{sec_appendix:truncated_level_statistics}
Level statistics of the truncated Motzkin spin chains}}

{
As an additional numerical check of the integrability properties of the truncated Motzkin chains, we calculate the symmetry-resolved energy-level statistics for finite systems. Since \(H_{\mathrm{trun}}^{\mathrm I}\) and \(H_{\mathrm{trun}}^{\mathrm {II}}\) are unitarily equivalent, it is sufficient to consider \(H_{\mathrm{trun}}^{\mathrm I}\). We work with periodic boundary conditions and resolve the spectrum according to the conserved \(U(1)\) charge \(M=N_u-N_d\) and the lattice momentum \(k\). Here
\begin{align}
N_u=\sum_j |u\rangle_j\langle u|,
\qquad
N_d=\sum_j |d\rangle_j\langle d|  
\end{align}
count the total occupations of the \(u\) and \(d\) states, respectively. We restrict the calculation to the sector
\begin{equation}
    M=N_u-N_d=0,
    \qquad
    k=0 .
\end{equation}
Exact zero-energy states are excluded, and the statistics are evaluated from energy levels in the bulk of the spectrum. For the ordered energies \(E_n\), we define
\begin{equation}
    \delta_n=E_{n+1}-E_n,
    \qquad
    r_n=
    \frac{\min(\delta_n,\delta_{n+1})}
         {\max(\delta_n,\delta_{n+1})}.
    \label{eq:truncated_gap_ratio}
\end{equation}
For the folded ratio \(0\le r\le1\), the reference curves used in Fig.~\ref{fig:truncated_level_statistics}(a) are~\cite{atas2013ratio}
\begin{equation*}
P_{\mathrm P}(r)=\frac{2}{(1+r)^2},\qquad
P_{\mathrm{GOE}}(r)
=\frac{27}{4}\frac{r+r^2}{(1+r+r^2)^{5/2}}.
\end{equation*}
The GOE surmise has mean \(4-2\sqrt3\simeq0.5359\), whereas the value \(0.5307\) used below is the large-matrix GOE benchmark; the two should not be conflated. For comparison, the Poisson and Gaussian orthogonal ensemble (GOE) benchmarks are
\begin{equation}
    \langle r\rangle_{\mathrm{P}}
    =
    2\ln2-1
    \simeq0.3863,
    \qquad
    \langle r\rangle_{\mathrm{GOE}}
    \simeq0.5307 .
\end{equation}}

{
Figure~\ref{fig:truncated_level_statistics}(a) shows the distribution \(P(r)\) for \(N=14\), \(g=1\), \(M=0\), and \(k=0\), together with the Poisson and GOE reference distributions. The numerical distribution is clearly much closer to the GOE result than to the Poisson result, and the corresponding mean value is \(\langle r\rangle=0.5436\). Figure~\ref{fig:truncated_level_statistics}(b) shows the finite-size behavior of \(\langle r\rangle\) for \(N=8,\ldots,14\) and three representative interaction strengths \(g=0.5,1,\) and \(2\). For the larger system sizes, the values of \(\langle r\rangle\) remain close to the GOE benchmark and are clearly separated from the Poisson value.}

{
Although these calculations are restricted to relatively small system sizes, the observed GOE-like level statistics provide independent numerical evidence for generic nonintegrability of the truncated Motzkin chains. Taken together with the boost obstruction established above, these results strongly suggest that the truncated models do not possess a higher-local conserved-charge hierarchy of the type associated with integrable systems. We therefore formulate the following conjecture.}

{
\noindent\textbf{Conjecture.} For real $g\neq 0$, the truncated Motzkin spin chains $H_\text{trun}^{\mathrm{I}}$ and $H_\text{trun}^{\mathrm{II}}$ possess no nontrivial local conserved charges for $3\le k\le N/2$, and are therefore nonintegrable in the sense of the absence of nontrivial local conserved charges.
}

\begin{table*}[!ht]
    \centering
    \caption{The table shows the three-local operators generated by the commutators between the first subset of three-local terms in $Q_\text{free}^{(3)}$ and the off-diagonal two-local Hamiltonian terms, with a two-site overlap on sites $j$ and $j+1$. The three-local terms from $Q_\text{free}^{(3)}$ are listed in the leftmost column; the blue-highlighted components indicate the active sites involved in the commutator with the Hamiltonian density. The corresponding two-local Hamiltonian terms are arranged in the top row.}
    \renewcommand{\arraystretch}{2}
    \begin{tabular}{c|cccc}
    \hline
        ~ & $-\frac12u^x_{j}u^x_{j+1}$ & $-\frac12u^y_{j}u^y_{j+1}$ & $-\frac12d^x_{j}d^x_{j+1}$ & $-\frac12d^y_{j}d^y_{j+1}$ \\\hline
        
        $\frac12i{\color{blue}u^xu^z}u^y$ & $\frac{1}{2}I^uu^yu^y$ & $0$ & $-\frac{1}{8}vd^yu^y+\frac{1}{8}iwd^xu^y$ & $\frac{1}{8}vd^yu^y-\frac{1}{8}iwd^xu^y$ \\ 
        
        $\frac14{\color{blue}u^xw}d^x$ & $\frac{1}{8}I^ud^xd^x$ & $\frac{1}{8}u^zd^xd^x$ & $-\frac{1}{16}vu^xd^x-\frac{1}{16}iwu^yd^x$ & $-\frac{1}{16}vu^xd^x-\frac{1}{16}iwu^yd^x$ \\ 
        
        $-\frac14i{\color{blue}u^xv}d^y$ & $\frac{1}{8}I^ud^yd^y$ & $\frac{1}{8}u^zd^yd^y$ & $-\frac{1}{16}vu^yd^y+\frac{1}{16}iwu^xd^y$ & $-\frac{1}{16}vu^yd^y+\frac{1}{16}iwu^xd^y$ \\\hline
        
        $-\frac12i{\color{blue}u^yu^z}u^x$ & $0$ & $\frac{1}{2}I^uu^xu^x$ & $-\frac{1}{8}vd^xu^x-\frac{1}{8}iwd^yu^x$ & $\frac{1}{8}vd^xu^x+\frac{1}{8}iwd^yu^x$ \\
        
        $-\frac14i{\color{blue}u^yv}d^x$ & $\frac{1}{8}u^zd^xd^x$ & $\frac{1}{8}I^ud^xd^x$ & $\frac{1}{16}vu^xd^x+\frac{1}{16}iwu^yd^x$ & $\frac{1}{16}vu^xd^x+\frac{1}{16}iwu^yd^x$ \\
        
        $-\frac14{\color{blue}u^yw}d^y$ & $\frac{1}{8}u^zd^yd^y$ & $\frac{1}{8}I^ud^yd^y$ & $\frac{1}{16}vu^yd^y-\frac{1}{16}iwu^xd^y$ & $\frac{1}{16}vu^yd^y-\frac{1}{16}iwu^xd^y$ \\\hline
        
        $-\frac14{\color{blue}d^xw}u^x$ & $-\frac{1}{16}vd^xu^x-\frac{1}{16}iwd^yu^x$ & $-\frac{1}{16}vd^xu^x-\frac{1}{16}iwd^yu^x$ & $\frac{1}{8}I^du^xu^x$ & $-\frac{1}{8}d^zu^xu^x$ \\
        
        $\frac14i{\color{blue}d^xv}u^y$ & $-\frac{1}{16}vd^yu^y+\frac{1}{16}iwd^xu^y$ & $-\frac{1}{16}vd^yu^y+\frac{1}{16}iwd^xu^y$ & $\frac{1}{8}I^du^yu^y$ & $-\frac{1}{8}d^zu^yu^y$ \\
        
        $\frac12i{\color{blue}d^xd^z}d^y$ & $-\frac{1}{8}vu^yd^y+\frac{1}{8}iwu^xd^y$ & $\frac{1}{8}vu^yd^y-\frac{1}{8}iwu^xd^y$ & $\frac{1}{2}I^dd^yd^y$ & $0$ \\\hline
        
        $\frac14i{\color{blue}d^yv}u^x$ & $\frac{1}{16}vd^xu^x+\frac{1}{16}iwd^yu^x$ & $\frac{1}{16}vd^xu^x+\frac{1}{16}iwd^yu^x$ & $-\frac{1}{8}d^zu^xu^x$ & $\frac{1}{8}I^du^xu^x$ \\
        
        $\frac14{\color{blue}d^yw}u^y$ & $\frac{1}{16}vd^yu^y-\frac{1}{16}iwd^xu^y$ & $\frac{1}{16}vd^yu^y-\frac{1}{16}iwd^xu^y$ & $-\frac{1}{8}d^zu^yu^y$ & $\frac{1}{8}I^du^yu^y$ \\
        
        $-\frac12i{\color{blue}d^yd^z}d^x$ & $-\frac{1}{8}vu^xd^x-\frac{1}{8}iwu^yd^x$ & $\frac{1}{8}vu^xd^x+\frac{1}{8}iwu^yd^x$ & $0$ & $\frac{1}{2}I^dd^xd^x$ \\
        \hline
    \end{tabular}
    \label{table:com_iota_2_H,H_1-1}
\end{table*}

\begin{table*}[!ht]
    \centering
    \caption{Continuation of Table~\ref{table:com_iota_2_H,H_1-1}: Operators generated by commutators between the first subset of three-local terms in $Q_\text{free}^{(3)}$ and the diagonal two-local Hamiltonian terms under a two-site overlap on sites $j$ and $j+1$.}
    \renewcommand{\arraystretch}{2}
    \begin{tabular}{c|cccc}
    \hline
        ~ & $-\frac{2}{9}u^z_{j}u^z_{j+1}$ & $-\frac{2}{9}d^z_{j}d^z_{j+1}$ & $\frac{2}{9}u^z_{j}d^z_{j+1}$ & $\frac{2}{9}d^z_{j}u^z_{j+1}$\\\hline
        
        $\frac12i{\color{blue}u^xu^z}u^y$ & $-\frac{2}{9}u^yI^uu^y$ & $-\frac{1}{9}u^yX^{ff}u^y$ & $-\frac{2}{9}u^yX^{ff}u^y$ & $-\frac{1}{9}u^yI^uu^y$ \\ 
        
        $\frac14{\color{blue}u^xw}d^x$ & $\frac{1}{18}iu^ywd^x$ & $\frac{1}{36}u^xvd^x+\frac{1}{36}iu^ywd^x$ & $\frac{1}{18}iu^ywd^x$ & $-\frac{1}{36}u^xvd^x+\frac{1}{36}iu^ywd^x$ \\ 
        
        $-\frac14i{\color{blue}u^xv}d^y$ & $\frac{1}{18}u^yvd^y$ & $\frac{1}{36}u^yvd^y-\frac{1}{36}iu^xwd^y$ & $\frac{1}{18}u^yvd^y$ & $\frac{1}{36}u^yvd^y+\frac{1}{36}iu^xwd^y$ \\\hline
        
        $-\frac12i{\color{blue}u^yu^z}u^x$ & $-\frac{2}{9}u^xI^uu^x$ & $-\frac{1}{9}u^xX^{ff}u^x$ & $-\frac{2}{9}u^xX^{ff}u^x$ & $-\frac{1}{9}u^xI^uu^x$ \\
        
        $-\frac14i{\color{blue}u^yv}d^x$ & $-\frac{1}{18}u^xvd^x$ & $-\frac{1}{36}u^xvd^x-\frac{1}{36}iu^ywd^x$ & $-\frac{1}{18}u^xvd^x$ & $-\frac{1}{36}u^xvd^x+\frac{1}{36}iu^ywd^x$ \\
        
        $-\frac14{\color{blue}u^yw}d^y$ & $\frac{1}{18}iu^xwd^y$ & $-\frac{1}{36}u^yvd^y+\frac{1}{36}iu^xwd^y$ & $\frac{1}{18}iu^xwd^y$ & $\frac{1}{36}u^yvd^y+\frac{1}{36}iu^xwd^y$ \\\hline
        
        $-\frac14{\color{blue}d^xw}u^x$ & $\frac{1}{36}d^xvu^x+\frac{1}{36}id^ywu^x$ & $\frac{1}{18}id^ywu^x$ & $-\frac{1}{36}d^xvu^x+\frac{1}{36}id^ywu^x$ & $\frac{1}{18}id^ywu^x$ \\
        
        $\frac14i{\color{blue}d^xv}u^y$ & $\frac{1}{36}d^yvu^y-\frac{1}{36}id^xwu^y$ & $\frac{1}{18}d^yvu^y$ & $\frac{1}{36}d^yvu^y+\frac{1}{36}id^xwu^y$ & $\frac{1}{18}d^yvu^y$ \\
        
        $\frac12i{\color{blue}d^xd^z}d^y$ & $-\frac{1}{9}d^yX^{ff}d^y$ & $-\frac{2}{9}d^yI^dd^y$ & $-\frac{1}{9}d^yI^dd^y$ & $-\frac{2}{9}d^yX^{ff}d^y$ \\\hline
        
        $\frac14i{\color{blue}d^yv}u^x$ & $-\frac{1}{36}d^xvu^x-\frac{1}{36}id^ywu^x$ & $-\frac{1}{18}d^xvu^x$ & $-\frac{1}{36}d^xvu^x+\frac{1}{36}id^ywu^x$ & $-\frac{1}{18}d^xvu^x$ \\
        
        $\frac14{\color{blue}d^yw}u^y$ & $-\frac{1}{36}d^yvu^y+\frac{1}{36}id^xwu^y$ & $\frac{1}{18}id^xwu^y$ & $\frac{1}{36}d^yvu^y+\frac{1}{36}id^xwu^y$ & $\frac{1}{18}id^xwu^y$ \\
        
        $-\frac12i{\color{blue}d^yd^z}d^x$ & $-\frac{1}{9}d^xX^{ff}d^x$ & $-\frac{2}{9}d^xI^dd^x$ & $-\frac{1}{9}d^xI^dd^x$ & $-\frac{2}{9}d^xX^{ff}d^x$ \\
        \hline
    \end{tabular}
    \label{table:com_iota_2_H,H_1-2}
\end{table*}

\begin{table*}[!ht]
    \centering
    \caption{The table shows the three-local operators generated by the commutators between the second subset of three-local terms in \(Q_{\mathrm{free}}^{(3)}\) and the off-diagonal two-local Hamiltonian terms, with a two-site overlap on sites $j$ and $j+1$. The three-local terms from \(Q_{\mathrm{free}}^{(3)}\) are listed in the leftmost column; the blue-highlighted components indicate the active sites involved in the commutator with the Hamiltonian density. The corresponding two-local Hamiltonian terms are arranged in the top row.}
    \renewcommand{\arraystretch}{2}
    \begin{tabular}{c|cccc}
    \hline
        ~ & $-\frac12u^x_{j}u^x_{j+1}$ & $-\frac12u^y_{j}u^y_{j+1}$ & $-\frac12d^x_{j}d^x_{j+1}$ & $-\frac12d^y_{j}d^y_{j+1}$ \\\hline

        $\frac{2}{9}i{\color{blue}u^zu^y}u^x$ & $0$ & $-\frac{2}{9}u^xI^uu^x$ & $\frac{1}{18}d^xvu^x+\frac{1}{18}id^ywu^x$ & $-\frac{1}{18}d^xvu^x-\frac{1}{18}id^ywu^x$ \\ 

        $-\frac{2}{9}i{\color{blue}u^zu^x}u^y$ & $-\frac{2}{9}u^yI^uu^y$ & $0$ & $-\frac{1}{18}id^xwu^y+\frac{1}{18}d^yvu^y$ & $\frac{1}{18}id^xwu^y-\frac{1}{18}d^yvu^y$ \\ 

        $-\frac{1}{9}i{\color{blue}u^zd^y}d^x$ & $\frac{1}{18}iu^ywd^x$ & $-\frac{1}{18}u^xvd^x$ & $-\frac{1}{18}d^xd^zd^x$ & $-\frac{1}{18}d^xI^dd^x$ \\

        $\frac{1}{9}i{\color{blue}u^zd^x}d^y$ & $\frac{1}{18}u^yvd^y$ & $\frac{1}{18}iu^xwd^y$ & $-\frac{1}{18}d^yI^dd^y$ & $-\frac{1}{18}d^yd^zd^y$ \\\hline

        $-\frac{1}{9}i{\color{blue}d^zu^y}u^x$ & $\frac{1}{18}u^xu^zu^x$ & $-\frac{1}{18}u^xI^uu^x$ & $\frac{1}{18}id^ywu^x$ & $-\frac{1}{18}d^xvu^x$ \\

        $\frac{1}{9}i{\color{blue}d^zu^x}u^y$ & $-\frac{1}{18}u^yI^uu^y$ & $\frac{1}{18}u^yu^zu^y$ & $\frac{1}{18}d^yvu^y$ & $\frac{1}{18}id^xwu^y$ \\

        $\frac{2}{9}i{\color{blue}d^zd^y}d^x$ & $\frac{1}{18}u^xvd^x+\frac{1}{18}iu^ywd^x$ & $-\frac{1}{18}u^xvd^x-\frac{1}{18}iu^ywd^x$ & $0$ & $-\frac{2}{9}d^xI^dd^x$ \\

        $-\frac{2}{9}i{\color{blue}d^zd^x}d^y$ & $-\frac{1}{18}iu^xwd^y+\frac{1}{18}u^yvd^y$ & $\frac{1}{18}iu^xwd^y-\frac{1}{18}u^yvd^y$ & $-\frac{2}{9}d^yI^dd^y$ & $0$ \\\hline

        $\frac{1}{9}i{\color{blue}u^zu^y}u^x$  & $0$ & $-\frac{1}{9}u^xI^uu^x$ & $\frac{1}{36}d^xvu^x+\frac{1}{36}id^ywu^x$ & $-\frac{1}{36}d^xvu^x-\frac{1}{36}id^ywu^x$ \\

        $-\frac{1}{9}i{\color{blue}u^zu^x}u^y$ & $-\frac{1}{9}u^yI^uu^y$ & $0$ & $-\frac{1}{36}id^xwu^y+\frac{1}{36}d^yvu^y$ & $\frac{1}{36}id^xwu^y-\frac{1}{36}d^yvu^y$ \\

        $-\frac{2}{9}i{\color{blue}u^zd^y}d^x$ & $\frac{1}{9}iu^ywd^x$ & $-\frac{1}{9}u^xvd^x$ & $-\frac{1}{9}d^xd^zd^x$ & $-\frac{1}{9}d^xI^dd^x$ \\

        $\frac{2}{9}i{\color{blue}u^zd^x}d^y$  & $\frac{1}{9}u^yvd^y$ & $\frac{1}{9}iu^xwd^y$ & $-\frac{1}{9}d^yI^dd^y$ & $-\frac{1}{9}d^yd^zd^y$  \\\hline

        $-\frac{2}{9}i{\color{blue}d^zu^y}u^x$ & $\frac{1}{9}u^xu^zu^x$ & $-\frac{1}{9}u^xI^uu^x$ & $\frac{1}{9}id^ywu^x$ & $-\frac{1}{9}d^xvu^x$ \\
        
        $\frac{2}{9}i{\color{blue}d^zu^x}u^y$  & $-\frac{1}{9}u^yI^uu^y$ & $\frac{1}{9}u^yu^zu^y$ & $\frac{1}{9}d^yvu^y$ & $\frac{1}{9}id^xwu^y$ \\
        
        $\frac{1}{9}i{\color{blue}d^zd^y}d^x$ & $\frac{1}{36}u^xvd^x+\frac{1}{36}iu^ywd^x$ & $-\frac{1}{36}u^xvd^x-\frac{1}{36}iu^ywd^x$ & $0$ & $-\frac{1}{9}d^xI^dd^x$ \\
        
        $-\frac{1}{9}i{\color{blue}d^zd^x}d^y$ & $-\frac{1}{36}iu^xwd^y+\frac{1}{36}u^yvd^y$ & $\frac{1}{36}iu^xwd^y-\frac{1}{36}u^yvd^y$ & $-\frac{1}{9}d^yI^dd^y$ & $0$ \\
        \hline
    \end{tabular}
    \label{table:com_iota_2_H,H_2-1}
\end{table*}

\begin{table*}[!ht]
    \centering
    \caption{Continuation of Table~\ref{table:com_iota_2_H,H_2-1}: Operators generated by commutators between the second subset of three-local terms in \(Q_{\mathrm{free}}^{(3)}\) and the diagonal two-local Hamiltonian terms under a two-site overlap on sites $j$ and $j+1$.}
    \renewcommand{\arraystretch}{2}
    \begin{tabular}{c|cccc}
    \hline
        ~  & $-\frac{2}{9}u^z_{j}u^z_{j+1}$ & $-\frac{2}{9}d^z_{j}d^z_{j+1}$ & $\frac{2}{9}u^z_{j}d^z_{j+1}$ & $\frac{2}{9}d^z_{j}u^z_{j+1}$\\\hline

        $\frac{2}{9}i{\color{blue}u^zu^y}u^x$ & $\frac{8}{81}I^uu^xu^x$ & $\frac{4}{81}X^{ff}u^xu^x$ & $\frac{4}{81}I^uu^xu^x$ & $\frac{8}{81}X^{ff}u^xu^x$ \\ 

        $-\frac{2}{9}i{\color{blue}u^zu^x}u^y$ & $\frac{8}{81}I^uu^yu^y$ & $\frac{4}{81}X^{ff}u^yu^y$ & $\frac{4}{81}I^uu^yu^y$ & $\frac{8}{81}X^{ff}u^yu^y$ \\ 

        $-\frac{1}{9}i{\color{blue}u^zd^y}d^x$ & $\frac{2}{81}I^ud^xd^x$ & $\frac{4}{81}X^{ff}d^xd^x$ & $\frac{4}{81}I^ud^xd^x$ & $\frac{2}{81}X^{ff}d^xd^x$ \\

        $\frac{1}{9}i{\color{blue}u^zd^x}d^y$ & $\frac{2}{81}I^ud^yd^y$ & $\frac{4}{81}X^{ff}d^yd^y$ & $\frac{4}{81}I^ud^yd^y$ & $\frac{2}{81}X^{ff}d^yd^y$ \\\hline

        $-\frac{1}{9}i{\color{blue}d^zu^y}u^x$ & $\frac{4}{81}X^{ff}u^xu^x$ & $\frac{2}{81}I^du^xu^x$ & $\frac{2}{81}X^{ff}u^xu^x$ & $\frac{4}{81}I^du^xu^x$ \\

        $\frac{1}{9}i{\color{blue}d^zu^x}u^y$ & $\frac{4}{81}X^{ff}u^yu^y$ & $\frac{2}{81}I^du^yu^y$ & $\frac{2}{81}X^{ff}u^yu^y$ & $\frac{4}{81}I^du^yu^y$ \\

        $\frac{2}{9}i{\color{blue}d^zd^y}d^x$ & $\frac{4}{81}X^{ff}d^xd^x$ & $\frac{8}{81}I^dd^xd^x$ & $\frac{8}{81}X^{ff}d^xd^x$ & $\frac{4}{81}I^dd^xd^x$ \\

        $-\frac{2}{9}i{\color{blue}d^zd^x}d^y$  & $\frac{4}{81}X^{ff}d^yd^y$ & $\frac{8}{81}I^dd^yd^y$ & $\frac{8}{81}X^{ff}d^yd^y$ & $\frac{4}{81}I^dd^yd^y$ \\\hline

        $\frac{1}{9}i{\color{blue}u^zu^y}u^x$  & $\frac{4}{81}I^uu^xu^x$ & $\frac{2}{81}X^{ff}u^xu^x$ & $\frac{2}{81}I^uu^xu^x$ & $\frac{4}{81}X^{ff}u^xu^x$ \\

        $-\frac{1}{9}i{\color{blue}u^zu^x}u^y$ & $\frac{4}{81}I^uu^yu^y$ & $\frac{2}{81}X^{ff}u^yu^y$ & $\frac{2}{81}I^uu^yu^y$ & $\frac{4}{81}X^{ff}u^yu^y$ \\

        $-\frac{2}{9}i{\color{blue}u^zd^y}d^x$ & $\frac{4}{81}I^ud^xd^x$ & $\frac{8}{81}X^{ff}d^xd^x$ & $\frac{8}{81}I^ud^xd^x$ & $\frac{4}{81}X^{ff}d^xd^x$ \\

        $\frac{2}{9}i{\color{blue}u^zd^x}d^y$  & $\frac{4}{81}I^ud^yd^y$ & $\frac{8}{81}X^{ff}d^yd^y$ & $\frac{8}{81}I^ud^yd^y$ & $\frac{4}{81}X^{ff}d^yd^y$  \\\hline

        $-\frac{2}{9}i{\color{blue}d^zu^y}u^x$ & $\frac{8}{81}X^{ff}u^xu^x$ & $\frac{4}{81}I^du^xu^x$ & $\frac{4}{81}X^{ff}u^xu^x$ & $\frac{8}{81}I^du^xu^x$ \\
        
        $\frac{2}{9}i{\color{blue}d^zu^x}u^y$  & $\frac{8}{81}X^{ff}u^yu^y$ & $\frac{4}{81}I^du^yu^y$ & $\frac{4}{81}X^{ff}u^yu^y$ & $\frac{8}{81}I^du^yu^y$ \\
        
        $\frac{1}{9}i{\color{blue}d^zd^y}d^x$ & $\frac{2}{81}X^{ff}d^xd^x$ & $\frac{4}{81}I^dd^xd^x$ & $\frac{4}{81}X^{ff}d^xd^x$ & $\frac{2}{81}I^dd^xd^x$ \\
        
        $-\frac{1}{9}i{\color{blue}d^zd^x}d^y$ & $\frac{2}{81}X^{ff}d^yd^y$ & $\frac{4}{81}I^dd^yd^y$ & $\frac{4}{81}X^{ff}d^yd^y$ & $\frac{2}{81}I^dd^yd^y$ \\
        \hline
    \end{tabular}
    \label{table:com_iota_2_H,H_2-2}
\end{table*}

\begin{table*}[!ht]
    \centering
    \caption{The table shows the three-local operators generated by the commutators between the third subset of three-local terms in \(Q_{\mathrm{free}}^{(3)}\) and the off-diagonal two-local Hamiltonian terms, with a two-site overlap on sites $j$ and $j+1$. The three-local terms from \(Q_{\mathrm{free}}^{(3)}\) are listed in the leftmost column; the blue-highlighted components indicate the active sites involved in the commutator with the Hamiltonian density. The corresponding two-local Hamiltonian terms are arranged in the top row.}
    \renewcommand{\arraystretch}{2}
    \begin{tabular}{c|cccc}
    \hline
        ~ & $-\frac12u^x_{j}u^x_{j+1}$ & $-\frac12u^y_{j}u^y_{j+1}$ & $-\frac12d^x_{j}d^x_{j+1}$ & $-\frac12d^y_{j}d^y_{j+1}$ \\\hline
        
        $-\frac{2}{9}i{\color{blue}u^xu^y}u^z$ & $\frac{2}{9}I^uu^zu^z$ & $-\frac{2}{9}u^zI^uu^z$ & $\frac{1}{18}vvu^z+\frac{1}{18}wwu^z$ & $-\frac{1}{18}vvu^z-\frac{1}{18}wwu^z$ \\ 
        
        $\frac{1}{9}i{\color{blue}u^xu^y}d^z$ & $-\frac{1}{9}I^uu^zd^z$ & $\frac{1}{9}u^zI^ud^z$ & $-\frac{1}{36}vvd^z-\frac{1}{36}wwd^z$ & $\frac{1}{36}vvd^z+\frac{1}{36}wwd^z$ \\ 

        $\frac{2}{9}i{\color{blue}u^xu^y}d^z$ & $-\frac{2}{9}I^uu^zd^z$ & $\frac{2}{9}u^zI^ud^z$ & $-\frac{1}{18}vvd^z-\frac{1}{18}wwd^z$ & $\frac{1}{18}vvd^z+\frac{1}{18}wwd^z$ \\

        $-\frac{1}{9}i{\color{blue}u^xu^y}u^z$  & $\frac{1}{9}I^uu^zu^z$ & $-\frac{1}{9}u^zI^uu^z$ & $\frac{1}{36}vvu^z+\frac{1}{36}wwu^z$ & $-\frac{1}{36}vvu^z-\frac{1}{36}wwu^z$ \\\hline

        $\frac{2}{9}i{\color{blue}u^yu^x}u^z$  & $-\frac{2}{9}u^zI^uu^z$ & $\frac{2}{9}I^uu^zu^z$ & $-\frac{1}{18}vvu^z-\frac{1}{18}wwu^z$ & $\frac{1}{18}vvu^z+\frac{1}{18}wwu^z$ \\

        $-\frac{1}{9}i{\color{blue}u^yu^x}d^z$ & $\frac{1}{9}u^zI^ud^z$ & $-\frac{1}{9}I^uu^zd^z$ & $\frac{1}{36}vvd^z+\frac{1}{36}wwd^z$ & $-\frac{1}{36}vvd^z-\frac{1}{36}wwd^z$ \\

        $-\frac{2}{9}i{\color{blue}u^yu^x}d^z$ & $\frac{2}{9}u^zI^ud^z$ & $-\frac{2}{9}I^uu^zd^z$ & $\frac{1}{18}vvd^z+\frac{1}{18}wwd^z$ & $-\frac{1}{18}vvd^z-\frac{1}{18}wwd^z$ \\

        $\frac{1}{9}i{\color{blue}u^yu^x}u^z$ & $-\frac{1}{9}u^zI^uu^z$ & $\frac{1}{9}I^uu^zu^z$ & $-\frac{1}{36}vvu^z-\frac{1}{36}wwu^z$ & $\frac{1}{36}vvu^z+\frac{1}{36}wwu^z$ \\\hline

        $\frac{1}{9}i{\color{blue}d^xd^y}u^z$ & $\frac{1}{36}vvu^z+\frac{1}{36}wwu^z$ & $-\frac{1}{36}vvu^z-\frac{1}{36}wwu^z$ & $-\frac{1}{9}I^dd^zu^z$ & $\frac{1}{9}d^zI^du^z$ \\

        $-\frac{2}{9}i{\color{blue}d^xd^y}d^z$ & $-\frac{1}{18}vvd^z-\frac{1}{18}wwd^z$ & $\frac{1}{18}vvd^z+\frac{1}{18}wwd^z$ & $\frac{2}{9}I^dd^zd^z$ & $-\frac{2}{9}d^zI^dd^z$ \\

        $-\frac{1}{9}i{\color{blue}d^xd^y}d^z$ & $-\frac{1}{36}vvd^z-\frac{1}{36}wwd^z$ & $\frac{1}{36}vvd^z+\frac{1}{36}wwd^z$ & $\frac{1}{9}I^dd^zd^z$ & $-\frac{1}{9}d^zI^dd^z$ \\

        $\frac{2}{9}i{\color{blue}d^xd^y}u^z$ & $\frac{1}{18}vvu^z+\frac{1}{18}wwu^z$ & $-\frac{1}{18}vvu^z-\frac{1}{18}wwu^z$ & $-\frac{2}{9}I^dd^zu^z$ & $\frac{2}{9}d^zI^du^z$  \\\hline

        $-\frac{1}{9}i{\color{blue}d^yd^x}u^z$ & $-\frac{1}{36}vvu^z-\frac{1}{36}wwu^z$ & $\frac{1}{36}vvu^z+\frac{1}{36}wwu^z$ & $\frac{1}{9}d^zI^du^z$ & $-\frac{1}{9}I^dd^zu^z$ \\

        $\frac{2}{9}i{\color{blue}d^yd^x}d^z$ & $\frac{1}{18}vvd^z+\frac{1}{18}wwd^z$ & $-\frac{1}{18}vvd^z-\frac{1}{18}wwd^z$ & $-\frac{2}{9}d^zI^dd^z$ & $\frac{2}{9}I^dd^zd^z$ \\

        $\frac{1}{9}i{\color{blue}d^yd^x}d^z$ & $\frac{1}{36}vvd^z+\frac{1}{36}wwd^z$ & $-\frac{1}{36}vvd^z-\frac{1}{36}wwd^z$ & $-\frac{1}{9}d^zI^dd^z$ & $\frac{1}{9}I^dd^zd^z$ \\

        $-\frac{2}{9}i{\color{blue}d^yd^x}u^z$ & $-\frac{1}{18}vvu^z-\frac{1}{18}wwu^z$ & $\frac{1}{18}vvu^z+\frac{1}{18}wwu^z$ & $\frac{2}{9}d^zI^du^z$ & $-\frac{2}{9}I^dd^zu^z$ \\
        \hline
    \end{tabular}
    \label{table:com_iota_2_H,H_3-1}
\end{table*}

\begin{table*}[!ht]
    \centering
    \caption{Continuation of Table \ref{table:com_iota_2_H,H_3-1}: Operators generated by commutators between the third subset of three-local terms in \(Q_{\mathrm{free}}^{(3)}\) and the diagonal two-local Hamiltonian terms under a two-site overlap on sites $j$ and $j+1$.}
    \renewcommand{\arraystretch}{2}
    \begin{tabular}{c|cccc}
    \hline
        ~  & $-\frac{2}{9}u^z_{j}u^z_{j+1}$ & $-\frac{2}{9}d^z_{j}d^z_{j+1}$ & $\frac{2}{9}u^z_{j}d^z_{j+1}$ & $\frac{2}{9}d^z_{j}u^z_{j+1}$\\\hline
        
        $-\frac{2}{9}i{\color{blue}u^xu^y}u^z$ & $0$ & $\frac{2}{81}u^xu^xu^z-\frac{2}{81}u^yu^yu^z$ & $-\frac{4}{81}u^yu^yu^z$ & $\frac{4}{81}u^xu^xu^z$ \\ 
        
        $\frac{1}{9}i{\color{blue}u^xu^y}d^z$ & $0$ & $-\frac{1}{81}u^xu^xd^z+\frac{1}{81}u^yu^yd^z$ & $\frac{2}{81}u^yu^yd^z$ & $-\frac{2}{81}u^xu^xd^z$ \\ 

        $\frac{2}{9}i{\color{blue}u^xu^y}d^z$ & $0$ & $-\frac{2}{81}u^xu^xd^z+\frac{2}{81}u^yu^yd^z$ & $\frac{4}{81}u^yu^yd^z$ & $-\frac{4}{81}u^xu^xd^z$ \\

        $-\frac{1}{9}i{\color{blue}u^xu^y}u^z$  & $0$ & $\frac{1}{81}u^xu^xu^z-\frac{1}{81}u^yu^yu^z$ & $-\frac{2}{81}u^yu^yu^z$ & $\frac{2}{81}u^xu^xu^z$ \\\hline

        $\frac{2}{9}i{\color{blue}u^yu^x}u^z$  & $0$ & $-\frac{2}{81}u^xu^xu^z+\frac{2}{81}u^yu^yu^z$ & $-\frac{4}{81}u^xu^xu^z$ & $\frac{4}{81}u^yu^yu^z$ \\

        $-\frac{1}{9}i{\color{blue}u^yu^x}d^z$ & $0$ & $\frac{1}{81}u^xu^xd^z-\frac{1}{81}u^yu^yd^z$ & $\frac{2}{81}u^xu^xd^z$ & $-\frac{2}{81}u^yu^yd^z$ \\

        $-\frac{2}{9}i{\color{blue}u^yu^x}d^z$ & $0$ & $\frac{2}{81}u^xu^xd^z-\frac{2}{81}u^yu^yd^z$ & $\frac{4}{81}u^xu^xd^z$ & $-\frac{4}{81}u^yu^yd^z$ \\

        $\frac{1}{9}i{\color{blue}u^yu^x}u^z$ & $0$ & $-\frac{1}{81}u^xu^xu^z+\frac{1}{81}u^yu^yu^z$ & $-\frac{2}{81}u^xu^xu^z$ & $\frac{2}{81}u^yu^yu^z$ \\\hline

        $\frac{1}{9}i{\color{blue}d^xd^y}u^z$ & $\frac{1}{81}d^xd^xu^z-\frac{1}{81}d^yd^yu^z$ & $0$ & $\frac{2}{81}d^xd^xu^z$ & $-\frac{2}{81}d^yd^yu^z$ \\

        $-\frac{2}{9}i{\color{blue}d^xd^y}d^z$ & $-\frac{2}{81}d^xd^xd^z+\frac{2}{81}d^yd^yd^z$ & $0$ & $-\frac{4}{81}d^xd^xd^z$ & $\frac{4}{81}d^yd^yd^z$ \\

        $-\frac{1}{9}i{\color{blue}d^xd^y}d^z$ & $-\frac{1}{81}d^xd^xd^z+\frac{1}{81}d^yd^yd^z$ & $0$ & $-\frac{2}{81}d^xd^xd^z$ & $\frac{2}{81}d^yd^yd^z$ \\

        $\frac{2}{9}i{\color{blue}d^xd^y}u^z$ & $\frac{2}{81}d^xd^xu^z-\frac{2}{81}d^yd^yu^z$ & $0$ & $\frac{4}{81}d^xd^xu^z$ & $-\frac{4}{81}d^yd^yu^z$  \\\hline

        $-\frac{1}{9}i{\color{blue}d^yd^x}u^z$ & $-\frac{1}{81}d^xd^xu^z+\frac{1}{81}d^yd^yu^z$ & $0$ & $\frac{2}{81}d^yd^yu^z$ & $-\frac{2}{81}d^xd^xu^z$ \\

        $\frac{2}{9}i{\color{blue}d^yd^x}d^z$ & $\frac{2}{81}d^xd^xd^z-\frac{2}{81}d^yd^yd^z$ & $0$ & $-\frac{4}{81}d^yd^yd^z$ & $\frac{4}{81}d^xd^xd^z$ \\

        $\frac{1}{9}i{\color{blue}d^yd^x}d^z$ & $\frac{1}{81}d^xd^xd^z-\frac{1}{81}d^yd^yd^z$ & $0$ & $-\frac{2}{81}d^yd^yd^z$ & $\frac{2}{81}d^xd^xd^z$ \\

        $-\frac{2}{9}i{\color{blue}d^yd^x}u^z$ & $-\frac{2}{81}d^xd^xu^z+\frac{2}{81}d^yd^yu^z$ & $0$ & $\frac{4}{81}d^yd^yu^z$ & $-\frac{4}{81}d^xd^xu^z$ \\
        \hline
    \end{tabular}
    \label{table:com_iota_2_H,H_3-2}
\end{table*}

\begin{table*}[!ht]
    \centering
    \caption{The table shows the explicit three-local operators generated by the commutators between the first subset of three-local terms in \(Q_{\mathrm{free}}^{(3)}\) and the off-diagonal two-local Hamiltonian terms, with a two-site overlap on sites $j+1$ and $j+2$. The three-local terms from \(Q_{\mathrm{free}}^{(3)}\) are listed in the leftmost column; the green-highlighted components indicate the active sites involved in the commutator with the Hamiltonian density. The corresponding two-local Hamiltonian terms are arranged in the top row.}
    \renewcommand{\arraystretch}{2}
    \begin{tabular}{c|cccc}
    \hline
       ~ & $-\frac12u^x_{j+1}u^x_{j+2}$ & $-\frac12u^y_{j+1}u^y_{j+2}$ & $-\frac12d^x_{j+1}d^x_{j+2}$ & $-\frac12d^y_{j+1}d^y_{j+2}$ \\\hline
       
        $\frac12iu^x{\color{green}u^zu^y}$ & $0$ & $-\frac{1}{2}u^xu^xI^u$ & $\frac{1}{8}u^xd^xv+\frac{1}{8}iu^xd^yw$ & $-\frac{1}{8}u^xd^xv-\frac{1}{8}iu^xd^yw$ \\ 
        
        $\frac14u^x{\color{green}wd^x}$ & $\frac{1}{16}u^xd^xv+\frac{1}{16}iu^xd^yw$ & $\frac{1}{16}u^xd^xv+\frac{1}{16}iu^xd^yw$ & $-\frac{1}{8}u^xu^xI^d$ & $\frac{1}{8}u^xu^xd^z$ \\ 
        
        $-\frac14iu^x{\color{green}vd^y}$ & $-\frac{1}{16}u^xd^xv-\frac{1}{16}iu^xd^yw$ & $-\frac{1}{16}u^xd^xv-\frac{1}{16}iu^xd^yw$ & $\frac{1}{8}u^xu^xd^z$ & $-\frac{1}{8}u^xu^xI^d$ \\\hline
        
        $-\frac12iu^y{\color{green}u^zu^x}$ & $-\frac{1}{2}u^yu^yI^u$ & $0$ & $-\frac{1}{8}iu^yd^xw+\frac{1}{8}u^yd^yv$ & $\frac{1}{8}iu^yd^xw-\frac{1}{8}u^yd^yv$ \\
        
        $-\frac14iu^y{\color{green}vd^x}$ & $-\frac{1}{16}iu^yd^xw+\frac{1}{16}u^yd^yv$ & $-\frac{1}{16}iu^yd^xw+\frac{1}{16}u^yd^yv$ & $-\frac{1}{8}u^yu^yI^d$ & $\frac{1}{8}u^yu^yd^z$ \\
        
        $-\frac14u^y{\color{green}wd^y}$ & $\frac{1}{16}iu^yd^xw-\frac{1}{16}u^yd^yv$ & $\frac{1}{16}iu^yd^xw-\frac{1}{16}u^yd^yv$ & $\frac{1}{8}u^yu^yd^z$ & $-\frac{1}{8}u^yu^yI^d$ \\\hline
        
        $-\frac14d^x{\color{green}wu^x}$ & $-\frac{1}{8}d^xd^xI^u$ & $-\frac{1}{8}d^xd^xu^z$ & $\frac{1}{16}d^xu^xv+\frac{1}{16}id^xu^yw$ & $\frac{1}{16}d^xu^xv+\frac{1}{16}id^xu^yw$ \\
        
        $\frac14id^x{\color{green}vu^y}$ & $-\frac{1}{8}d^xd^xu^z$ & $-\frac{1}{8}d^xd^xI^u$ & $-\frac{1}{16}d^xu^xv-\frac{1}{16}id^xu^yw$ & $-\frac{1}{16}d^xu^xv-\frac{1}{16}id^xu^yw$ \\
        
        $\frac12id^x{\color{green}d^zd^y}$ & $\frac{1}{8}d^xu^xv+\frac{1}{8}id^xu^yw$ & $-\frac{1}{8}d^xu^xv-\frac{1}{8}id^xu^yw$ & $0$ & $-\frac{1}{2}d^xd^xI^d$ \\\hline
        
        $\frac14id^y{\color{green}vu^x}$ & $-\frac{1}{8}d^yd^yI^u$ & $-\frac{1}{8}d^yd^yu^z$ & $-\frac{1}{16}id^yu^xw+\frac{1}{16}d^yu^yv$ & $-\frac{1}{16}id^yu^xw+\frac{1}{16}d^yu^yv$ \\
        
        $\frac14d^y{\color{green}wu^y}$ & $-\frac{1}{8}d^yd^yu^z$ & $-\frac{1}{8}d^yd^yI^u$ & $\frac{1}{16}id^yu^xw-\frac{1}{16}d^yu^yv$ & $\frac{1}{16}id^yu^xw-\frac{1}{16}d^yu^yv$ \\
        
        $-\frac12id^y{\color{green}d^zd^x}$ & $-\frac{1}{8}id^yu^xw+\frac{1}{8}d^yu^yv$ & $\frac{1}{8}id^yu^xw-\frac{1}{8}d^yu^yv$ & $-\frac{1}{2}d^yd^yI^d$ & $0$ \\
        \hline
    \end{tabular}
    \label{table:com_iota_2_H,H_R1-1}
\end{table*}

\begin{table*}[!ht]
    \centering
    \caption{Continuation of Table~\ref{table:com_iota_2_H,H_R1-1}: Operators generated by commutators between the first subset of three-local terms in \(Q_{\mathrm{free}}^{(3)}\) and the diagonal two-local Hamiltonian terms under a two-site overlap on sites $j+1$ and $j+2$.}
    \renewcommand{\arraystretch}{2}
    \begin{tabular}{c|cccc}
    \hline
     ~ & $-\frac{2}{9}u^z_{j+1}u^z_{j+2}$ & $-\frac{2}{9}d^z_{j+1}d^z_{j+2}$ & $\frac{2}{9}u^z_{j+1}d^z_{j+2}$ & $\frac{2}{9}d^z_{j+1}u^z_{j+2}$\\\hline
     
     $\frac12iu^x{\color{green}u^zu^y}$ & $\frac{2}{9}u^xI^uu^x$ & $\frac{1}{9}u^xX^{ff}u^x$ & $\frac{1}{9}u^xI^uu^x$ & $\frac{2}{9}u^xX^{ff}u^x$ \\ 
    
    $\frac14u^x{\color{green}wd^x}$ & $-\frac{1}{36}u^xvd^x-\frac{1}{36}iu^xwd^y$ & $-\frac{1}{18}iu^xwd^y$ & $-\frac{1}{18}iu^xwd^y$ & $\frac{1}{36}u^xvd^x-\frac{1}{36}iu^xwd^y$ \\ 
    
    $-\frac14iu^x{\color{green}vd^y}$ & $\frac{1}{36}u^xvd^x+\frac{1}{36}iu^xwd^y$ & $\frac{1}{18}u^xvd^x$ & $\frac{1}{18}u^xvd^x$ & $\frac{1}{36}u^xvd^x-\frac{1}{36}iu^xwd^y$ \\\hline
    
    $-\frac12iu^y{\color{green}u^zu^x}$ & $\frac{2}{9}u^yI^uu^y$ & $\frac{1}{9}u^yX^{ff}u^y$ & $\frac{1}{9}u^yI^uu^y$ & $\frac{2}{9}u^yX^{ff}u^y$ \\
    
    $-\frac14iu^y{\color{green}vd^x}$ & $\frac{1}{36}iu^ywd^x-\frac{1}{36}u^yvd^y$ & $-\frac{1}{18}u^yvd^y$ & $-\frac{1}{18}u^yvd^y$ & $-\frac{1}{36}iu^ywd^x-\frac{1}{36}u^yvd^y$ \\
    
    $-\frac14u^y{\color{green}wd^y}$ & $-\frac{1}{36}iu^ywd^x+\frac{1}{36}u^yvd^y$ & $-\frac{1}{18}iu^ywd^x$ & $-\frac{1}{18}iu^ywd^x$ & $-\frac{1}{36}iu^ywd^x-\frac{1}{36}u^yvd^y$ \\\hline
    
    $-\frac14d^x{\color{green}wu^x}$ & $-\frac{1}{18}id^xwu^y$ & $-\frac{1}{36}d^xvu^x-\frac{1}{36}id^xwu^y$ & $\frac{1}{36}d^xvu^x-\frac{1}{36}id^xwu^y$ & $-\frac{1}{18}id^xwu^y$ \\
    
    $\frac14id^x{\color{green}vu^y}$ & $\frac{1}{18}d^xvu^x$ & $\frac{1}{36}d^xvu^x+\frac{1}{36}id^xwu^y$ & $\frac{1}{36}d^xvu^x-\frac{1}{36}id^xwu^y$ & $\frac{1}{18}d^xvu^x$ \\
    
    $\frac12id^x{\color{green}d^zd^y}$ & $\frac{1}{9}d^xX^{ff}d^x$ & $\frac{2}{9}d^xI^dd^x$ & $\frac{2}{9}d^xX^{ff}d^x$ & $\frac{1}{9}d^xI^dd^x$ \\\hline
    
    $\frac14id^y{\color{green}vu^x}$ & $-\frac{1}{18}d^yvu^y$ & $\frac{1}{36}id^ywu^x-\frac{1}{36}d^yvu^y$ & $-\frac{1}{36}id^ywu^x-\frac{1}{36}d^yvu^y$ & $-\frac{1}{18}d^yvu^y$ \\
    
    $\frac14d^y{\color{green}wu^y}$ & $-\frac{1}{18}id^ywu^x$ & $-\frac{1}{36}id^ywu^x+\frac{1}{36}d^yvu^y$ & $-\frac{1}{36}id^ywu^x-\frac{1}{36}d^yvu^y$ & $-\frac{1}{18}id^ywu^x$ \\
    
    $-\frac12id^y{\color{green}d^zd^x}$ & $\frac{1}{9}d^yX^{ff}d^y$ & $\frac{2}{9}d^yI^dd^y$ & $\frac{2}{9}d^yX^{ff}d^y$ & $\frac{1}{9}d^yI^dd^y$ \\
    \hline
    \end{tabular}
    \label{table:com_iota_2_H,H_R1-2}
\end{table*}

\begin{table*}[!ht]
    \centering
    \caption{The table shows the explicit three-local operators generated by the commutators between the second subset of three-local terms in \(Q_{\mathrm{free}}^{(3)}\) and the off-diagonal two-local Hamiltonian terms, with a two-site overlap on sites $j+1$ and $j+2$. The three-local terms from \(Q_{\mathrm{free}}^{(3)}\) are listed in the leftmost column; the green-highlighted components indicate the active sites involved in the commutator with the Hamiltonian density. The corresponding two-local Hamiltonian terms are arranged in the top row.}
    \renewcommand{\arraystretch}{2}
    \begin{tabular}{c|cccc}
    \hline
        ~ & $-\frac12u^x_{j+1}u^x_{j+2}$ & $-\frac12u^y_{j+1}u^y_{j+2}$ & $-\frac12d^x_{j+1}d^x_{j+2}$ & $-\frac12d^y_{j+1}d^y_{j+2}$ \\\hline

        $\frac{2}{9}iu^z{\color{green}u^yu^x}$ & $-\frac{2}{9}u^zu^zI^u$ & $\frac{2}{9}u^zI^uu^z$ & $-\frac{1}{18}u^zvv-\frac{1}{18}u^zww$ & $\frac{1}{18}u^zvv+\frac{1}{18}u^zww$ \\ 

        $-\frac{2}{9}iu^z{\color{green}u^xu^y}$ & $\frac{2}{9}u^zI^uu^z$ & $-\frac{2}{9}u^zu^zI^u$ & $\frac{1}{18}u^zvv+\frac{1}{18}u^zww$ & $-\frac{1}{18}u^zvv-\frac{1}{18}u^zww$ \\ 

        $-\frac{1}{9}iu^z{\color{green}d^yd^x}$ & $-\frac{1}{36}u^zvv-\frac{1}{36}u^zww$ & $\frac{1}{36}u^zvv+\frac{1}{36}u^zww$ & $\frac{1}{9}u^zd^zI^d$ & $-\frac{1}{9}u^zI^dd^z$ \\

        $\frac{1}{9}iu^z{\color{green}d^xd^y}$ & $\frac{1}{36}u^zvv+\frac{1}{36}u^zww$ & $-\frac{1}{36}u^zvv-\frac{1}{36}u^zww$ & $-\frac{1}{9}u^zI^dd^z$ & $\frac{1}{9}u^zd^zI^d$ \\\hline

        $-\frac{1}{9}id^z{\color{green}u^yu^x}$ & $\frac{1}{9}d^zu^zI^u$ & $-\frac{1}{9}d^zI^uu^z$ & $\frac{1}{36}d^zvv+\frac{1}{36}d^zww$ & $-\frac{1}{36}d^zvv-\frac{1}{36}d^zww$ \\

        $\frac{1}{9}id^z{\color{green}u^xu^y}$ & $-\frac{1}{9}d^zI^uu^z$ & $\frac{1}{9}d^zu^zI^u$ & $-\frac{1}{36}d^zvv-\frac{1}{36}d^zww$ & $\frac{1}{36}d^zvv+\frac{1}{36}d^zww$ \\

        $\frac{2}{9}id^z{\color{green}d^yd^x}$ & $\frac{1}{18}d^zvv+\frac{1}{18}d^zww$ & $-\frac{1}{18}d^zvv-\frac{1}{18}d^zww$ & $-\frac{2}{9}d^zd^zI^d$ & $\frac{2}{9}d^zI^dd^z$ \\

        $-\frac{2}{9}id^z{\color{green}d^xd^y}$  & $-\frac{1}{18}d^zvv-\frac{1}{18}d^zww$ & $\frac{1}{18}d^zvv+\frac{1}{18}d^zww$ & $\frac{2}{9}d^zI^dd^z$ & $-\frac{2}{9}d^zd^zI^d$ \\\hline

        $\frac{1}{9}iu^z{\color{green}u^yu^x}$  & $-\frac{1}{9}u^zu^zI^u$ & $\frac{1}{9}u^zI^uu^z$ & $-\frac{1}{36}u^zvv-\frac{1}{36}u^zww$ & $\frac{1}{36}u^zvv+\frac{1}{36}u^zww$ \\

        $-\frac{1}{9}iu^z{\color{green}u^xu^y}$ & $\frac{1}{9}u^zI^uu^z$ & $-\frac{1}{9}u^zu^zI^u$ & $\frac{1}{36}u^zvv+\frac{1}{36}u^zww$ & $-\frac{1}{36}u^zvv-\frac{1}{36}u^zww$ \\

        $-\frac{2}{9}iu^z{\color{green}d^yd^x}$ & $-\frac{1}{18}u^zvv-\frac{1}{18}u^zww$ & $\frac{1}{18}u^zvv+\frac{1}{18}u^zww$ & $\frac{2}{9}u^zd^zI^d$ & $-\frac{2}{9}u^zI^dd^z$ \\

        $\frac{2}{9}iu^z{\color{green}d^xd^y}$  & $\frac{1}{18}u^zvv+\frac{1}{18}u^zww$ & $-\frac{1}{18}u^zvv-\frac{1}{18}u^zww$ & $-\frac{2}{9}u^zI^dd^z$ & $\frac{2}{9}u^zd^zI^d$ \\\hline

        $-\frac{2}{9}id^z{\color{green}u^yu^x}$ & $\frac{2}{9}d^zu^zI^u$ & $-\frac{2}{9}d^zI^uu^z$ & $\frac{1}{18}d^zvv+\frac{1}{18}d^zww$ & $-\frac{1}{18}d^zvv-\frac{1}{18}d^zww$ \\
        
        $\frac{2}{9}id^z{\color{green}u^xu^y}$  & $-\frac{2}{9}d^zI^uu^z$ & $\frac{2}{9}d^zu^zI^u$ & $-\frac{1}{18}d^zvv-\frac{1}{18}d^zww$ & $\frac{1}{18}d^zvv+\frac{1}{18}d^zww$ \\
        
        $\frac{1}{9}id^z{\color{green}d^yd^x}$ & $\frac{1}{36}d^zvv+\frac{1}{36}d^zww$ & $-\frac{1}{36}d^zvv-\frac{1}{36}d^zww$ & $-\frac{1}{9}d^zd^zI^d$ & $\frac{1}{9}d^zI^dd^z$ \\
        
        $-\frac{1}{9}id^z{\color{green}d^xd^y}$ & $-\frac{1}{36}d^zvv-\frac{1}{36}d^zww$ & $\frac{1}{36}d^zvv+\frac{1}{36}d^zww$ & $\frac{1}{9}d^zI^dd^z$ & $-\frac{1}{9}d^zd^zI^d$ \\
        \hline
    \end{tabular}
    \label{table:com_iota_2_H,H_R2-1}
\end{table*}

\begin{table*}[!ht]
    \centering
    \caption{Continuation of Table~\ref{table:com_iota_2_H,H_R2-1}: Operators generated by commutators between the second subset of three-local terms in \(Q_{\mathrm{free}}^{(3)}\) and the diagonal two-local Hamiltonian terms under a two-site overlap on sites $j+1$ and $j+2$.}
    \renewcommand{\arraystretch}{2}
    \begin{tabular}{c|cccc}
    \hline
        ~ & $-\frac{2}{9}u^z_{j+1}u^z_{j+2}$ & $-\frac{2}{9}d^z_{j+1}d^z_{j+2}$ & $\frac{2}{9}u^z_{j+1}d^z_{j+2}$ & $\frac{2}{9}d^z_{j+1}u^z_{j+2}$\\\hline

        $\frac{2}{9}iu^z{\color{green}u^yu^x}$ & $0$ & $-\frac{2}{81}u^zu^xu^x+\frac{2}{81}u^zu^yu^y$ & $-\frac{4}{81}u^zu^xu^x$ & $\frac{4}{81}u^zu^yu^y$ \\ 

        $-\frac{2}{9}iu^z{\color{green}u^xu^y}$ & $0$ & $\frac{2}{81}u^zu^xu^x-\frac{2}{81}u^zu^yu^y$ & $-\frac{4}{81}u^zu^yu^y$ & $\frac{4}{81}u^zu^xu^x$ \\ 

        $-\frac{1}{9}iu^z{\color{green}d^yd^x}$ & $-\frac{1}{81}u^zd^xd^x+\frac{1}{81}u^zd^yd^y$ & $0$ & $\frac{2}{81}u^zd^yd^y$ & $-\frac{2}{81}u^zd^xd^x$ \\

        $\frac{1}{9}iu^z{\color{green}d^xd^y}$ & $\frac{1}{81}u^zd^xd^x-\frac{1}{81}u^zd^yd^y$ & $0$ & $\frac{2}{81}u^zd^xd^x$ & $-\frac{2}{81}u^zd^yd^y$ \\\hline

        $-\frac{1}{9}id^z{\color{green}u^yu^x}$ & $0$ & $\frac{1}{81}d^zu^xu^x-\frac{1}{81}d^zu^yu^y$ & $\frac{2}{81}d^zu^xu^x$ & $-\frac{2}{81}d^zu^yu^y$ \\

        $\frac{1}{9}id^z{\color{green}u^xu^y}$ & $0$ & $-\frac{1}{81}d^zu^xu^x+\frac{1}{81}d^zu^yu^y$ & $\frac{2}{81}d^zu^yu^y$ & $-\frac{2}{81}d^zu^xu^x$ \\

        $\frac{2}{9}id^z{\color{green}d^yd^x}$ & $\frac{2}{81}d^zd^xd^x-\frac{2}{81}d^zd^yd^y$ & $0$ & $-\frac{4}{81}d^zd^yd^y$ & $\frac{4}{81}d^zd^xd^x$ \\

        $-\frac{2}{9}id^z{\color{green}d^xd^y}$  & $-\frac{2}{81}d^zd^xd^x+\frac{2}{81}d^zd^yd^y$ & $0$ & $-\frac{4}{81}d^zd^xd^x$ & $\frac{4}{81}d^zd^yd^y$ \\\hline

        $\frac{1}{9}iu^z{\color{green}u^yu^x}$  & $0$ & $-\frac{1}{81}u^zu^xu^x+\frac{1}{81}u^zu^yu^y$ & $-\frac{2}{81}u^zu^xu^x$ & $\frac{2}{81}u^zu^yu^y$ \\

        $-\frac{1}{9}iu^z{\color{green}u^xu^y}$ & $0$ & $\frac{1}{81}u^zu^xu^x-\frac{1}{81}u^zu^yu^y$ & $-\frac{2}{81}u^zu^yu^y$ & $\frac{2}{81}u^zu^xu^x$ \\

        $-\frac{2}{9}iu^z{\color{green}d^yd^x}$ & $-\frac{2}{81}u^zd^xd^x+\frac{2}{81}u^zd^yd^y$ & $0$ & $\frac{4}{81}u^zd^yd^y$ & $-\frac{4}{81}u^zd^xd^x$ \\

        $\frac{2}{9}iu^z{\color{green}d^xd^y}$  & $\frac{2}{81}u^zd^xd^x-\frac{2}{81}u^zd^yd^y$ & $0$ & $\frac{4}{81}u^zd^xd^x$ & $-\frac{4}{81}u^zd^yd^y$ \\\hline

        $-\frac{2}{9}id^z{\color{green}u^yu^x}$ & $0$ & $\frac{2}{81}d^zu^xu^x-\frac{2}{81}d^zu^yu^y$ & $\frac{4}{81}d^zu^xu^x$ & $-\frac{4}{81}d^zu^yu^y$ \\
        
        $\frac{2}{9}id^z{\color{green}u^xu^y}$  & $0$ & $-\frac{2}{81}d^zu^xu^x+\frac{2}{81}d^zu^yu^y$ & $\frac{4}{81}d^zu^yu^y$ & $-\frac{4}{81}d^zu^xu^x$ \\
        
        $\frac{1}{9}id^z{\color{green}d^yd^x}$ & $\frac{1}{81}d^zd^xd^x-\frac{1}{81}d^zd^yd^y$ & $0$ & $-\frac{2}{81}d^zd^yd^y$ & $\frac{2}{81}d^zd^xd^x$ \\
        
        $-\frac{1}{9}id^z{\color{green}d^xd^y}$ & $-\frac{1}{81}d^zd^xd^x+\frac{1}{81}d^zd^yd^y$ & $0$ & $-\frac{2}{81}d^zd^xd^x$ & $\frac{2}{81}d^zd^yd^y$ \\
        \hline
    \end{tabular}
    \label{table:com_iota_2_H,H_R2-2}
\end{table*}

\begin{table*}[!ht]
    \centering
    \caption{The table shows the explicit three-local operators generated by the commutators between the third subset of three-local terms in \(Q_{\mathrm{free}}^{(3)}\) and the off-diagonal two-local Hamiltonian terms, with a two-site overlap on sites $j+1$ and $j+2$. The three-local terms from \(Q_{\mathrm{free}}^{(3)}\) are listed in the leftmost column; the green-highlighted components indicate the active sites involved in the commutator with the Hamiltonian density. The corresponding two-local Hamiltonian terms are arranged in the top row.}
    \renewcommand{\arraystretch}{2}
    \begin{tabular}{c|cccc}
    \hline
        ~ & $-\frac12u^x_{j+1}u^x_{j+2}$ & $-\frac12u^y_{j+1}u^y_{j+2}$ & $-\frac12d^x_{j+1}d^x_{j+2}$ & $-\frac12d^y_{j+1}d^y_{j+2}$ \\\hline
        
        $-\frac{2}{9}iu^x{\color{green}u^yu^z}$ & $0$ & $\frac{2}{9}u^xI^uu^x$ & $-\frac{1}{18}u^xvd^x-\frac{1}{18}iu^xwd^y$ & $\frac{1}{18}u^xvd^x+\frac{1}{18}iu^xwd^y$ \\ 
    
    $\frac{1}{9}iu^x{\color{green}u^yd^z}$ & $-\frac{1}{18}u^xu^zu^x$ & $\frac{1}{18}u^xI^uu^x$ & $-\frac{1}{18}iu^xwd^y$ & $\frac{1}{18}u^xvd^x$ \\ 

    $\frac{2}{9}iu^x{\color{green}u^yd^z}$ & $-\frac{1}{9}u^xu^zu^x$ & $\frac{1}{9}u^xI^uu^x$ & $-\frac{1}{9}iu^xwd^y$ & $\frac{1}{9}u^xvd^x$ \\

    $-\frac{1}{9}iu^x{\color{green}u^yu^z}$  & $0$ & $\frac{1}{9}u^xI^uu^x$ & $-\frac{1}{36}u^xvd^x-\frac{1}{36}iu^xwd^y$ & $\frac{1}{36}u^xvd^x+\frac{1}{36}iu^xwd^y$ \\\hline

    $\frac{2}{9}iu^y{\color{green}u^xu^z}$  & $\frac{2}{9}u^yI^uu^y$ & $0$ & $\frac{1}{18}iu^ywd^x-\frac{1}{18}u^yvd^y$ & $-\frac{1}{18}iu^ywd^x+\frac{1}{18}u^yvd^y$ \\

    $-\frac{1}{9}iu^y{\color{green}u^xd^z}$ & $\frac{1}{18}u^yI^uu^y$ & $-\frac{1}{18}u^yu^zu^y$ & $-\frac{1}{18}u^yvd^y$ & $-\frac{1}{18}iu^ywd^x$ \\

    $-\frac{2}{9}iu^y{\color{green}u^xd^z}$ & $\frac{1}{9}u^yI^uu^y$ & $-\frac{1}{9}u^yu^zu^y$ & $-\frac{1}{9}u^yvd^y$ & $-\frac{1}{9}iu^ywd^x$ \\

    $\frac{1}{9}iu^y{\color{green}u^xu^z}$ & $\frac{1}{9}u^yI^uu^y$ & $0$ & $\frac{1}{36}iu^ywd^x-\frac{1}{36}u^yvd^y$ & $-\frac{1}{36}iu^ywd^x+\frac{1}{36}u^yvd^y$ \\\hline

    $\frac{1}{9}id^x{\color{green}d^yu^z}$ & $-\frac{1}{18}id^xwu^y$ & $\frac{1}{18}d^xvu^x$ & $\frac{1}{18}d^xd^zd^x$ & $\frac{1}{18}d^xI^dd^x$ \\

    $-\frac{2}{9}id^x{\color{green}d^yd^z}$ & $-\frac{1}{18}d^xvu^x-\frac{1}{18}id^xwu^y$ & $\frac{1}{18}d^xvu^x+\frac{1}{18}id^xwu^y$ & $0$ & $\frac{2}{9}d^xI^dd^x$ \\

    $-\frac{1}{9}id^x{\color{green}d^yd^z}$ & $-\frac{1}{36}d^xvu^x-\frac{1}{36}id^xwu^y$ & $\frac{1}{36}d^xvu^x+\frac{1}{36}id^xwu^y$ & $0$ & $\frac{1}{9}d^xI^dd^x$ \\

    $\frac{2}{9}id^x{\color{green}d^yu^z}$ & $-\frac{1}{9}id^xwu^y$ & $\frac{1}{9}d^xvu^x$ & $\frac{1}{9}d^xd^zd^x$ & $\frac{1}{9}d^xI^dd^x$  \\\hline

    $-\frac{1}{9}id^y{\color{green}d^xu^z}$ & $-\frac{1}{18}d^yvu^y$ & $-\frac{1}{18}id^ywu^x$ & $\frac{1}{18}d^yI^dd^y$ & $\frac{1}{18}d^yd^zd^y$ \\

    $\frac{2}{9}id^y{\color{green}d^xd^z}$ & $-\frac{1}{18}d^yvu^y+\frac{1}{18}id^ywu^x$ & $\frac{1}{18}d^yvu^y-\frac{1}{18}id^ywu^x$ & $\frac{2}{9}d^yI^dd^y$ & $0$ \\

    $\frac{1}{9}id^y{\color{green}d^xd^z}$ & $-\frac{1}{36}d^yvu^y+\frac{1}{36}id^ywu^x$ & $\frac{1}{36}d^yvu^y-\frac{1}{36}id^ywu^x$ & $\frac{1}{9}d^yI^dd^y$ & $0$ \\

    $-\frac{2}{9}id^y{\color{green}d^xu^z}$ & $-\frac{1}{9}d^yvu^y$ & $-\frac{1}{9}id^ywu^x$ & $\frac{1}{9}d^yI^dd^y$ & $\frac{1}{9}d^yd^zd^y$ \\
    \hline
\end{tabular}
\label{table:com_iota_2_H,H_R3-1}
\end{table*}

\begin{table*}[!ht]
    \centering
    \caption{Continuation of Table~\ref{table:com_iota_2_H,H_R3-1}: Operators generated by commutators between the third subset of three-local terms in \(Q_{\mathrm{free}}^{(3)}\) and the diagonal two-local Hamiltonian terms under a two-site overlap on sites $j+1$ and $j+2$.}
    \renewcommand{\arraystretch}{2}
    \begin{tabular}{c|cccc}
    \hline
        ~  & $-\frac{2}{9}u^z_{j+1}u^z_{j+2}$ & $-\frac{2}{9}d^z_{j+1}d^z_{j+2}$ & $\frac{2}{9}u^z_{j+1}d^z_{j+2}$ & $\frac{2}{9}d^z_{j+1}u^z_{j+2}$\\\hline
        
        $-\frac{2}{9}iu^x{\color{green}u^yu^z}$ & $-\frac{8}{81}u^xu^xI^u$ & $-\frac{4}{81}u^xu^xX^{ff}$ & $-\frac{8}{81}u^xu^xX^{ff}$ & $-\frac{4}{81}u^xu^xI^u$ \\ 
        
        $\frac{1}{9}iu^x{\color{green}u^yd^z}$ & $-\frac{4}{81}u^xu^xX^{ff}$ & $-\frac{2}{81}u^xu^xI^d$ & $-\frac{4}{81}u^xu^xI^d$ & $-\frac{2}{81}u^xu^xX^{ff}$ \\ 

        $\frac{2}{9}iu^x{\color{green}u^yd^z}$ & $-\frac{8}{81}u^xu^xX^{ff}$ & $-\frac{4}{81}u^xu^xI^d$ & $-\frac{8}{81}u^xu^xI^d$ & $-\frac{4}{81}u^xu^xX^{ff}$ \\

        $-\frac{1}{9}iu^x{\color{green}u^yu^z}$  & $-\frac{4}{81}u^xu^xI^u$ & $-\frac{2}{81}u^xu^xX^{ff}$ & $-\frac{4}{81}u^xu^xX^{ff}$ & $-\frac{2}{81}u^xu^xI^u$ \\\hline

        $\frac{2}{9}iu^y{\color{green}u^xu^z}$  & $-\frac{8}{81}u^yu^yI^u$ & $-\frac{4}{81}u^yu^yX^{ff}$ & $-\frac{8}{81}u^yu^yX^{ff}$ & $-\frac{4}{81}u^yu^yI^u$ \\

        $-\frac{1}{9}iu^y{\color{green}u^xd^z}$ & $-\frac{4}{81}u^yu^yX^{ff}$ & $-\frac{2}{81}u^yu^yI^d$ & $-\frac{4}{81}u^yu^yI^d$ & $-\frac{2}{81}u^yu^yX^{ff}$ \\

        $-\frac{2}{9}iu^y{\color{green}u^xd^z}$ & $-\frac{8}{81}u^yu^yX^{ff}$ & $-\frac{4}{81}u^yu^yI^d$ & $-\frac{8}{81}u^yu^yI^d$ & $-\frac{4}{81}u^yu^yX^{ff}$ \\

        $\frac{1}{9}iu^y{\color{green}u^xu^z}$ & $-\frac{4}{81}u^yu^yI^u$ & $-\frac{2}{81}u^yu^yX^{ff}$ & $-\frac{4}{81}u^yu^yX^{ff}$ & $-\frac{2}{81}u^yu^yI^u$ \\\hline

        $\frac{1}{9}id^x{\color{green}d^yu^z}$ & $-\frac{2}{81}d^xd^xI^u$ & $-\frac{4}{81}d^xd^xX^{ff}$ & $-\frac{2}{81}d^xd^xX^{ff}$ & $-\frac{4}{81}d^xd^xI^u$ \\

        $-\frac{2}{9}id^x{\color{green}d^yd^z}$ & $-\frac{4}{81}d^xd^xX^{ff}$ & $-\frac{8}{81}d^xd^xI^d$ & $-\frac{4}{81}d^xd^xI^d$ & $-\frac{8}{81}d^xd^xX^{ff}$ \\

        $-\frac{1}{9}id^x{\color{green}d^yd^z}$ & $-\frac{2}{81}d^xd^xX^{ff}$ & $-\frac{4}{81}d^xd^xI^d$ & $-\frac{2}{81}d^xd^xI^d$ & $-\frac{4}{81}d^xd^xX^{ff}$ \\

        $\frac{2}{9}id^x{\color{green}d^yu^z}$ & $-\frac{4}{81}d^xd^xI^u$ & $-\frac{8}{81}d^xd^xX^{ff}$ & $-\frac{4}{81}d^xd^xX^{ff}$ & $-\frac{8}{81}d^xd^xI^u$  \\\hline

        $-\frac{1}{9}id^y{\color{green}d^xu^z}$ & $-\frac{2}{81}d^yd^yI^u$ & $-\frac{4}{81}d^yd^yX^{ff}$ & $-\frac{2}{81}d^yd^yX^{ff}$ & $-\frac{4}{81}d^yd^yI^u$ \\

        $\frac{2}{9}id^y{\color{green}d^xd^z}$ & $-\frac{4}{81}d^yd^yX^{ff}$ & $-\frac{8}{81}d^yd^yI^d$ & $-\frac{4}{81}d^yd^yI^d$ & $-\frac{8}{81}d^yd^yX^{ff}$ \\

        $\frac{1}{9}id^y{\color{green}d^xd^z}$ & $-\frac{2}{81}d^yd^yX^{ff}$ & $-\frac{4}{81}d^yd^yI^d$ & $-\frac{2}{81}d^yd^yI^d$ & $-\frac{4}{81}d^yd^yX^{ff}$ \\

        $-\frac{2}{9}id^y{\color{green}d^xu^z}$ & $-\frac{4}{81}d^yd^yI^u$ & $-\frac{8}{81}d^yd^yX^{ff}$ & $-\frac{4}{81}d^yd^yX^{ff}$ & $-\frac{8}{81}d^yd^yI^u$ \\
        \hline
    \end{tabular}
    \label{table:com_iota_2_H,H_R3-2}
\end{table*}

\begin{table*}[!ht]
    \centering
    \caption{The table shows the three-local operators generated by the commutators between the first subset of three-local terms in \(Q_{\mathrm{free}}^{(3)}\) and the 1-local Hamiltonian terms. The three-local terms from \(Q_{\mathrm{free}}^{(3)}\) are listed in the leftmost column. To make the spatial overlap explicit, we use color coding: the blue, green, and standard black components correspond to operators acting on sites $j$, $j+1$, and $j+2$, respectively. The corresponding 1-local Hamiltonian terms are arranged in the top row.}
    \renewcommand{\arraystretch}{2}
    \begin{tabular}{c|ccccccc}
    \hline
        ~ & $-\frac29{\color{blue}u^z_{j}}$ & $-\frac29{\color{green}u^z_{j+1}}$ & $-\frac29u^z_{j+2}$ & $\frac29{\color{blue}d^z_{j}}$ & $\frac29{\color{green}d^z_{j+1}}$ & $\frac29d^z_{j+2}$ \\\hline
        
        $\frac12i{\color{blue}u^x}{\color{green}u^z}u^y$ & $-\frac{2}{9}u^yu^zu^y$ & $0$ & $\frac{2}{9}u^xu^zu^x$ & $-\frac{1}{9}u^yu^zu^y$ & $0$ & $\frac{1}{9}u^xu^zu^x$ \\ 
        
        $\frac14{\color{blue}u^x}{\color{green}w}d^x$ & $\frac{1}{9}iu^ywd^x$ & $\frac{1}{18}u^xvd^x$ & $-\frac{1}{18}iu^xwd^y$ & $\frac{1}{18}iu^ywd^x$ & $-\frac{1}{18}u^xvd^x$ & $-\frac{1}{9}iu^xwd^y$ \\ 
        
        $-\frac14i{\color{blue}u^x}{\color{green}v}d^y$ & $\frac{1}{9}u^yvd^y$ & $-\frac{1}{18}iu^xwd^y$ & $\frac{1}{18}u^xvd^x$ & $\frac{1}{18}u^yvd^y$ & $\frac{1}{18}iu^xwd^y$ & $\frac{1}{9}u^xvd^x$ \\\hline
        
        $-\frac12i{\color{blue}u^y}{\color{green}u^z}u^x$ & $-\frac{2}{9}u^xu^zu^x$ & $0$ & $\frac{2}{9}u^yu^zu^y$ & $-\frac{1}{9}u^xu^zu^x$ & $0$ & $\frac{1}{9}u^yu^zu^y$ \\
        
        $-\frac14i{\color{blue}u^y}{\color{green}v}d^x$ & $-\frac{1}{9}u^xvd^x$ & $-\frac{1}{18}iu^ywd^x$ & $-\frac{1}{18}u^yvd^y$ & $-\frac{1}{18}u^xvd^x$ & $\frac{1}{18}iu^ywd^x$ & $-\frac{1}{9}u^yvd^y$ \\
        
        $-\frac14{\color{blue}u^y}{\color{green}w}d^y$ & $\frac{1}{9}iu^xwd^y$ & $-\frac{1}{18}u^yvd^y$ & $-\frac{1}{18}iu^ywd^x$ & $\frac{1}{18}iu^xwd^y$ & $\frac{1}{18}u^yvd^y$ & $-\frac{1}{9}iu^ywd^x$ \\\hline
        
        $-\frac14{\color{blue}d^x}{\color{green}w}u^x$ & $\frac{1}{18}id^ywu^x$ & $-\frac{1}{18}d^xvu^x$ & $-\frac{1}{9}id^xwu^y$ & $\frac{1}{9}id^ywu^x$ & $\frac{1}{18}d^xvu^x$ & $-\frac{1}{18}id^xwu^y$ \\
        
        $\frac14i{\color{blue}d^x}{\color{green}v}u^y$ & $\frac{1}{18}d^yvu^y$ & $\frac{1}{18}id^xwu^y$ & $\frac{1}{9}d^xvu^x$ & $\frac{1}{9}d^yvu^y$ & $-\frac{1}{18}id^xwu^y$ & $\frac{1}{18}d^xvu^x$ \\
        
        $\frac12i{\color{blue}d^x}{\color{green}d^z}d^y$ & $\frac{1}{9}d^yd^zd^y$ & $0$ & $-\frac{1}{9}d^xd^zd^x$ & $\frac{2}{9}d^yd^zd^y$ & $0$ & $-\frac{2}{9}d^xd^zd^x$ \\\hline
        
        $\frac14i{\color{blue}d^y}{\color{green}v}u^x$ & $-\frac{1}{18}d^xvu^x$ & $\frac{1}{18}id^ywu^x$ & $-\frac{1}{9}d^yvu^y$ & $-\frac{1}{9}d^xvu^x$ & $-\frac{1}{18}id^ywu^x$ & $-\frac{1}{18}d^yvu^y$ \\
        
        $\frac14{\color{blue}d^y}{\color{green}w}u^y$ & $\frac{1}{18}id^xwu^y$ & $\frac{1}{18}d^yvu^y$ & $-\frac{1}{9}id^ywu^x$ & $\frac{1}{9}id^xwu^y$ & $-\frac{1}{18}d^yvu^y$ & $-\frac{1}{18}id^ywu^x$ \\
        
        $-\frac12i{\color{blue}d^y}{\color{green}d^z}d^x$ & $\frac{1}{9}d^xd^zd^x$ & $0$ & $-\frac{1}{9}d^yd^zd^y$ & $\frac{2}{9}d^xd^zd^x$ & $0$ & $-\frac{2}{9}d^yd^zd^y$ \\
        \hline
    \end{tabular}
    \label{table:com_iota_2_H,H(1)}
\end{table*}

\begin{table*}[!ht]
    \centering
    \caption{Continuation of Table~\ref{table:com_iota_2_H,H(1)}: Operators generated by commutators between the second subset of three-local terms in \(Q_{\mathrm{free}}^{(3)}\) and the 1-local Hamiltonian terms.}
    \renewcommand{\arraystretch}{2}
    \begin{tabular}{c|ccccccc}
    \hline
        ~ & $-\frac29{\color{blue}u^z_{j}}$ & $-\frac29{\color{green}u^z_{j+1}}$ & $-\frac29u^z_{j+2}$ & $\frac29{\color{blue}d^z_{j}}$ & $\frac29{\color{green}d^z_{j+1}}$ & $\frac29d^z_{j+2}$ \\\hline

        $\frac{2}{9}i{\color{blue}u^z}{\color{green}u^y}u^x$ & $0$ & $\frac{8}{81}u^zu^xu^x$ & $-\frac{8}{81}u^zu^yu^y$ & $0$ & $\frac{4}{81}u^zu^xu^x$ & $-\frac{4}{81}u^zu^yu^y$ \\ 

        $-\frac{2}{9}i{\color{blue}u^z}{\color{green}u^x}u^y$ & $0$ & $\frac{8}{81}u^zu^yu^y$ & $-\frac{8}{81}u^zu^xu^x$ & $0$ & $\frac{4}{81}u^zu^yu^y$ & $-\frac{4}{81}u^zu^xu^x$ \\ 

        $-\frac{1}{9}i{\color{blue}u^z}{\color{green}d^y}d^x$ & $0$ & $\frac{2}{81}u^zd^xd^x$ & $-\frac{2}{81}u^zd^yd^y$ & $0$ & $\frac{4}{81}u^zd^xd^x$ & $-\frac{4}{81}u^zd^yd^y$ \\

        $\frac{1}{9}i{\color{blue}u^z}{\color{green}d^x}d^y$ & $0$ & $\frac{2}{81}u^zd^yd^y$ & $-\frac{2}{81}u^zd^xd^x$ & $0$ & $\frac{4}{81}u^zd^yd^y$ & $-\frac{4}{81}u^zd^xd^x$ \\\hline

        $-\frac{1}{9}i{\color{blue}d^z}{\color{green}u^y}u^x$ & $0$ & $-\frac{4}{81}d^zu^xu^x$ & $\frac{4}{81}d^zu^yu^y$ & $0$ & $-\frac{2}{81}d^zu^xu^x$ & $\frac{2}{81}d^zu^yu^y$ \\

        $\frac{1}{9}i{\color{blue}d^z}{\color{green}u^x}u^y$ & $0$ & $-\frac{4}{81}d^zu^yu^y$ & $\frac{4}{81}d^zu^xu^x$ & $0$ & $-\frac{2}{81}d^zu^yu^y$ & $\frac{2}{81}d^zu^xu^x$ \\

        $\frac{2}{9}i{\color{blue}d^z}{\color{green}d^y}d^x$ & $0$ & $-\frac{4}{81}d^zd^xd^x$ & $\frac{4}{81}d^zd^yd^y$ & $0$ & $-\frac{8}{81}d^zd^xd^x$ & $\frac{8}{81}d^zd^yd^y$ \\

        $-\frac{2}{9}i{\color{blue}d^z}{\color{green}d^x}d^y$ & $0$ & $-\frac{4}{81}d^zd^yd^y$ & $\frac{4}{81}d^zd^xd^x$ & $0$ & $-\frac{8}{81}d^zd^yd^y$ & $\frac{8}{81}d^zd^xd^x$ \\\hline

        $\frac{1}{9}i{\color{blue}u^z}{\color{green}u^y}u^x$  & $0$ & $\frac{4}{81}u^zu^xu^x$ & $-\frac{4}{81}u^zu^yu^y$ & $0$ & $\frac{2}{81}u^zu^xu^x$ & $-\frac{2}{81}u^zu^yu^y$ \\

        $-\frac{1}{9}i{\color{blue}u^z}{\color{green}u^x}u^y$ & $0$ & $\frac{4}{81}u^zu^yu^y$ & $-\frac{4}{81}u^zu^xu^x$ & $0$ & $\frac{2}{81}u^zu^yu^y$ & $-\frac{2}{81}u^zu^xu^x$ \\

        $-\frac{2}{9}i{\color{blue}u^z}{\color{green}d^y}d^x$ & $0$ & $\frac{4}{81}u^zd^xd^x$ & $-\frac{4}{81}u^zd^yd^y$ & $0$ & $\frac{8}{81}u^zd^xd^x$ & $-\frac{8}{81}u^zd^yd^y$ \\

        $\frac{2}{9}i{\color{blue}u^z}{\color{green}d^x}d^y$  & $0$ & $\frac{4}{81}u^zd^yd^y$ & $-\frac{4}{81}u^zd^xd^x$ & $0$ & $\frac{8}{81}u^zd^yd^y$ & $-\frac{8}{81}u^zd^xd^x$ \\\hline

        $-\frac{2}{9}i{\color{blue}d^z}{\color{green}u^y}u^x$ & $0$ & $-\frac{8}{81}d^zu^xu^x$ & $\frac{8}{81}d^zu^yu^y$ & $0$ & $-\frac{4}{81}d^zu^xu^x$ & $\frac{4}{81}d^zu^yu^y$ \\
        
        $\frac{2}{9}i{\color{blue}d^z}{\color{green}u^x}u^y$  & $0$ & $-\frac{8}{81}d^zu^yu^y$ & $\frac{8}{81}d^zu^xu^x$ & $0$ & $-\frac{4}{81}d^zu^yu^y$ & $\frac{4}{81}d^zu^xu^x$ \\
        
        $\frac{1}{9}i{\color{blue}d^z}{\color{green}d^y}d^x$ & $0$ & $-\frac{2}{81}d^zd^xd^x$ & $\frac{2}{81}d^zd^yd^y$ & $0$ & $-\frac{4}{81}d^zd^xd^x$ & $\frac{4}{81}d^zd^yd^y$ \\
        
        $-\frac{1}{9}i{\color{blue}d^z}{\color{green}d^x}d^y$ & $0$ & $-\frac{2}{81}d^zd^yd^y$ & $\frac{2}{81}d^zd^xd^x$ & $0$ & $-\frac{4}{81}d^zd^yd^y$ & $\frac{4}{81}d^zd^xd^x$ \\
        \hline
    \end{tabular}
    \label{table:com_iota_2_H,H(1)_2}
\end{table*}

\begin{table*}[!ht]
    \centering
    \caption{Continuation of Table~\ref{table:com_iota_2_H,H(1)_2}: Operators generated by commutators between the third subset of three-local terms in \(Q_{\mathrm{free}}^{(3)}\) and the 1-local Hamiltonian terms.}
    \renewcommand{\arraystretch}{2}
    \begin{tabular}{c|ccccccc}
    \hline
        ~ & $-\frac29{\color{blue}u^z_{j}}$ & $-\frac29{\color{green}u^z_{j+1}}$ & $-\frac29u^z_{j+2}$ & $\frac29{\color{blue}d^z_{j}}$ & $\frac29{\color{green}d^z_{j+1}}$ & $\frac29d^z_{j+2}$ \\\hline
        
        $-\frac{2}{9}i{\color{blue}u^x}{\color{green}u^y}u^z$ & $\frac{8}{81}u^yu^yu^z$ & $-\frac{8}{81}u^xu^xu^z$ & $0$ & $\frac{4}{81}u^yu^yu^z$ & $-\frac{4}{81}u^xu^xu^z$ & $0$ \\ 
        
        $\frac{1}{9}i{\color{blue}u^x}{\color{green}u^y}d^z$ & $-\frac{4}{81}u^yu^yd^z$ & $\frac{4}{81}u^xu^xd^z$ & $0$ & $-\frac{2}{81}u^yu^yd^z$ & $\frac{2}{81}u^xu^xd^z$ & $0$ \\ 

        $\frac{2}{9}i{\color{blue}u^x}{\color{green}u^y}d^z$ & $-\frac{8}{81}u^yu^yd^z$ & $\frac{8}{81}u^xu^xd^z$ & $0$ & $-\frac{4}{81}u^yu^yd^z$ & $\frac{4}{81}u^xu^xd^z$ & $0$ \\

        $-\frac{1}{9}i{\color{blue}u^x}{\color{green}u^y}u^z$  & $\frac{4}{81}u^yu^yu^z$ & $-\frac{4}{81}u^xu^xu^z$ & $0$ & $\frac{2}{81}u^yu^yu^z$ & $-\frac{2}{81}u^xu^xu^z$ & $0$ \\\hline

        $\frac{2}{9}i{\color{blue}u^y}{\color{green}u^x}u^z$  & $\frac{8}{81}u^xu^xu^z$ & $-\frac{8}{81}u^yu^yu^z$ & $0$ & $\frac{4}{81}u^xu^xu^z$ & $-\frac{4}{81}u^yu^yu^z$ & $0$ \\

        $-\frac{1}{9}i{\color{blue}u^y}{\color{green}u^x}d^z$ & $-\frac{4}{81}u^xu^xd^z$ & $\frac{4}{81}u^yu^yd^z$ & $0$ & $-\frac{2}{81}u^xu^xd^z$ & $\frac{2}{81}u^yu^yd^z$ & $0$ \\

        $-\frac{2}{9}i{\color{blue}u^y}{\color{green}u^x}d^z$ & $-\frac{8}{81}u^xu^xd^z$ & $\frac{8}{81}u^yu^yd^z$ & $0$ & $-\frac{4}{81}u^xu^xd^z$ & $\frac{4}{81}u^yu^yd^z$ & $0$ \\

        $\frac{1}{9}i{\color{blue}u^y}{\color{green}u^x}u^z$ & $\frac{4}{81}u^xu^xu^z$ & $-\frac{4}{81}u^yu^yu^z$ & $0$ & $\frac{2}{81}u^xu^xu^z$ & $-\frac{2}{81}u^yu^yu^z$ & $0$ \\\hline

        $\frac{1}{9}i{\color{blue}d^x}{\color{green}d^y}u^z$ & $\frac{2}{81}d^yd^yu^z$ & $-\frac{2}{81}d^xd^xu^z$ & $0$ & $\frac{4}{81}d^yd^yu^z$ & $-\frac{4}{81}d^xd^xu^z$ & $0$ \\

        $-\frac{2}{9}i{\color{blue}d^x}{\color{green}d^y}d^z$ & $-\frac{4}{81}d^yd^yd^z$ & $\frac{4}{81}d^xd^xd^z$ & $0$ & $-\frac{8}{81}d^yd^yd^z$ & $\frac{8}{81}d^xd^xd^z$ & $0$ \\

        $-\frac{1}{9}i{\color{blue}d^x}{\color{green}d^y}d^z$ & $-\frac{2}{81}d^yd^yd^z$ & $\frac{2}{81}d^xd^xd^z$ & $0$ & $-\frac{4}{81}d^yd^yd^z$ & $\frac{4}{81}d^xd^xd^z$ & $0$ \\

        $\frac{2}{9}i{\color{blue}d^x}{\color{green}d^y}u^z$ & $\frac{4}{81}d^yd^yu^z$ & $-\frac{4}{81}d^xd^xu^z$ & $0$ & $\frac{8}{81}d^yd^yu^z$ & $-\frac{8}{81}d^xd^xu^z$ & $0$ \\\hline

        $-\frac{1}{9}i{\color{blue}d^y}{\color{green}d^x}u^z$ & $\frac{2}{81}d^xd^xu^z$ & $-\frac{2}{81}d^yd^yu^z$ & $0$ & $\frac{4}{81}d^xd^xu^z$ & $-\frac{4}{81}d^yd^yu^z$ & $0$ \\

        $\frac{2}{9}i{\color{blue}d^y}{\color{green}d^x}d^z$ & $-\frac{4}{81}d^xd^xd^z$ & $\frac{4}{81}d^yd^yd^z$ & $0$ & $-\frac{8}{81}d^xd^xd^z$ & $\frac{8}{81}d^yd^yd^z$ & $0$ \\

        $\frac{1}{9}i{\color{blue}d^y}{\color{green}d^x}d^z$ & $-\frac{2}{81}d^xd^xd^z$ & $\frac{2}{81}d^yd^yd^z$ & $0$ & $-\frac{4}{81}d^xd^xd^z$ & $\frac{4}{81}d^yd^yd^z$ & $0$ \\

        $-\frac{2}{9}i{\color{blue}d^y}{\color{green}d^x}u^z$ & $\frac{4}{81}d^xd^xu^z$ & $-\frac{4}{81}d^yd^yu^z$ & $0$ & $\frac{8}{81}d^xd^xu^z$ & $-\frac{8}{81}d^yd^yu^z$ & $0$ \\
        \hline
    \end{tabular}
    \label{table:com_iota_2_H,H(1)_3}
\end{table*}

\begin{table*}[!ht]
\centering
\caption{The table shows the three-local operators generated by the commutators between the two-local terms in \(Q_{\mathrm{free}}^{(3)}\) and the two-local Hamiltonian terms. The two-local terms from \(Q_{\mathrm{free}}^{(3)}\) are listed in the leftmost column, and the corresponding two-local Hamiltonian terms are arranged in the top row. The overlapping site in each commutator is $j+1$, which is marked in blue.}
\renewcommand{\arraystretch}{2}
\begin{tabular}{c|cccccccc}
\hline
~ & $-\frac12{\color{blue}u^x_{j+1}}u^x_{j+2}$ & $-\frac12{\color{blue}u^y_{j+1}}u^y_{j+2}$ & $-\frac29{\color{blue}u^z_{j+1}}u^z_{j+2}$ & $-\frac12{\color{blue}d^x_{j+1}}d^x_{j+2}$ & $-\frac12{\color{blue}d^y_{j+1}}d^y_{j+2}$ & $-\frac29{\color{blue}d^z_{j+1}}d^z_{j+2}$ & $\frac29{\color{blue}u^z_{j+1}}d^z_{j+2}$ & $\frac29{\color{blue}d^z_{j+1}}u^z_{j+2}$ \\\hline

$-\frac13i u^x_j {\color{blue}u^y_{j+1}}$ & $\frac{1}{3}u^xu^zu^x$ & $0$ & $-\frac{4}{27}u^xu^xu^z$ & $\frac{1}{6}u^xvd^x$ & $-\frac{1}{6}iu^xwd^y$ & $\frac{2}{27}u^xu^xd^z$ & $\frac{4}{27}u^xu^xd^z$ & $-\frac{2}{27}u^xu^xu^z$ \\ 
    
    $\frac13i u^y_j {\color{blue}u^x_{j+1}}$ & $0$ & $\frac{1}{3}u^yu^zu^y$ & $-\frac{4}{27}u^yu^yu^z$ & $-\frac{1}{6}iu^ywd^x$ & $-\frac{1}{6}u^yvd^y$ & $\frac{2}{27}u^yu^yd^z$ & $\frac{4}{27}u^yu^yd^z$ & $-\frac{2}{27}u^yu^yu^z$ \\ 
    
    $\frac13i d^x_j {\color{blue}d^y_{j+1}}$ & $\frac{1}{6}d^xvu^x$ & $-\frac{1}{6}id^xwu^y$ & $-\frac{2}{27}d^xd^xu^z$ & $-\frac{1}{3}d^xd^zd^x$ & $0$ & $\frac{4}{27}d^xd^xd^z$ & $\frac{2}{27}d^xd^xd^z$ & $-\frac{4}{27}d^xd^xu^z$ \\ 

    $-\frac13i d^y_j {\color{blue}d^x_{j+1}}$ & $-\frac{1}{6}id^ywu^x$ & $-\frac{1}{6}d^yvu^y$ & $-\frac{2}{27}d^yd^yu^z$ & $0$ & $-\frac{1}{3}d^yd^zd^y$ & $\frac{4}{27}d^yd^yd^z$ & $\frac{2}{27}d^yd^yd^z$ & $-\frac{4}{27}d^yd^yu^z$ \\ 
    \hline
\end{tabular}
\label{table:com_Q2_H2_part1}
\end{table*}

\begin{table*}[!ht]
\centering
\caption{Continuation of Table \ref{table:com_Q2_H2_part1}: the three-local operators generated by the commutators between the two-local terms in \(Q_{\mathrm{free}}^{(3)}\) and the two-local Hamiltonian terms.}
\renewcommand{\arraystretch}{2}
\begin{tabular}{c|cccccccc}
\hline
~ & $-\frac12u^x_j {\color{green}u^x_{j+1}}$ & $-\frac12u^y_j {\color{green}u^y_{j+1}}$ & $-\frac29u^z_j {\color{green}u^z_{j+1}}$ & $-\frac12d^x_j {\color{green}d^x_{j+1}}$ & $-\frac12d^y_j {\color{green}d^y_{j+1}}$ & $-\frac29d^z_j {\color{green}d^z_{j+1}}$ & $\frac29u^z_j {\color{green}d^z_{j+1}}$ & $\frac29d^z_j {\color{green}u^z_{j+1}}$ \\\hline

$-\frac13i {\color{green}u^x_{j+1}} u^y_{j+2}$ & $0$ & $-\frac{1}{3}u^yu^zu^y$ & $\frac{4}{27}u^zu^yu^y$ & $\frac{1}{6}id^xwu^y$ & $\frac{1}{6}d^yvu^y$ & $-\frac{2}{27}d^zu^yu^y$ & $\frac{2}{27}u^zu^yu^y$ & $-\frac{4}{27}d^zu^yu^y$ \\ 
    
    $\frac13i {\color{green}u^y_{j+1}} u^x_{j+2}$ & $-\frac{1}{3}u^xu^zu^x$ & $0$ & $\frac{4}{27}u^zu^xu^x$ & $-\frac{1}{6}d^xvu^x$ & $\frac{1}{6}id^ywu^x$ & $-\frac{2}{27}d^zu^xu^x$ & $\frac{2}{27}u^zu^xu^x$ & $-\frac{4}{27}d^zu^xu^x$ \\ 
    
    $\frac13i {\color{green}d^x_{j+1}} d^y_{j+2}$ & $\frac{1}{6}iu^xwd^y$ & $\frac{1}{6}u^yvd^y$ & $\frac{2}{27}u^zd^yd^y$ & $0$ & $\frac{1}{3}d^yd^zd^y$ & $-\frac{4}{27}d^zd^yd^y$ & $\frac{4}{27}u^zd^yd^y$ & $-\frac{2}{27}d^zd^yd^y$ \\ 

    $-\frac13i {\color{green}d^y_{j+1}} d^x_{j+2}$ & $-\frac{1}{6}u^xvd^x$ & $\frac{1}{6}iu^ywd^x$ & $\frac{2}{27}u^zd^xd^x$ & $\frac{1}{3}d^xd^zd^x$ & $0$ & $-\frac{4}{27}d^zd^xd^x$ & $\frac{4}{27}u^zd^xd^x$ & $-\frac{2}{27}d^zd^xd^x$ \\ 
    \hline
\end{tabular}
\label{table:com_Q2_H2_part2}
\end{table*}

\begin{table*}[!ht]
\centering
\caption{The table shows the two-local operators generated by the commutators with a two-site overlap between the two-local terms in \(Q_{\mathrm{free}}^{(3)}\) and the first subset of two-local Hamiltonian terms. The two-local terms from \(Q_{\mathrm{free}}^{(3)}\) are listed in the leftmost column, and the corresponding two-local Hamiltonian terms are arranged in the top row. }
\renewcommand{\arraystretch}{2}
\begin{tabular}{c|cccc}
\hline
~ & $-\frac12u^x_j u^x_{j+1}$ & $-\frac12u^y_j u^y_{j+1}$ & $-\frac29u^z_j u^z_{j+1}$ & $-\frac12d^x_j d^x_{j+1}$ \\
\hline
$-\frac13i u^x_j u^y_{j+1}$ 
& $\frac{1}{3}I^u u^z$ 
& $-\frac{1}{3}u^z I^u$ 
& $0$ 
& $\frac{1}{12}vv+\frac{1}{12}ww$ \\ 

$\frac13i u^y_j u^x_{j+1}$ 
& $-\frac{1}{3}u^z I^u$ 
& $\frac{1}{3}I^u u^z$ 
& $0$ 
& $-\frac{1}{12}vv-\frac{1}{12}ww$ \\ 

$\frac13i d^x_j d^y_{j+1}$ 
& $\frac{1}{12}vv+\frac{1}{12}ww$ 
& $-\frac{1}{12}vv-\frac{1}{12}ww$ 
& $\frac{1}{27}d^xd^x-\frac{1}{27}d^yd^y$ 
& $-\frac{1}{3}I^d d^z$ \\ 

$-\frac13i d^y_j d^x_{j+1}$ 
& $-\frac{1}{12}vv-\frac{1}{12}ww$ 
& $\frac{1}{12}vv+\frac{1}{12}ww$ 
& $-\frac{1}{27}d^xd^x+\frac{1}{27}d^yd^y$ 
& $\frac{1}{3}d^z I^d$ \\ 
\hline
\end{tabular}
\label{table:com_Q2_H2_overlap}
\end{table*}

\begin{table*}[!ht]
\centering
\caption{Continuation of Table \ref{table:com_Q2_H2_overlap}: the two-local operators generated by the commutators with a two-site overlap between the two-local terms in \(Q_{\mathrm{free}}^{(3)}\) and the second subset of two-local Hamiltonian terms.}
\renewcommand{\arraystretch}{2}
\begin{tabular}{c|cccc}
\hline
~ & $-\frac12d^y_j d^y_{j+1}$ & $-\frac29d^z_j d^z_{j+1}$ & $\frac29u^z_j d^z_{j+1}$ & $\frac29d^z_j u^z_{j+1}$ \\
\hline
$-\frac13i u^x_j u^y_{j+1}$ 
& $-\frac{1}{12}vv-\frac{1}{12}ww$ 
& $\frac{1}{27}u^xu^x-\frac{1}{27}u^yu^y$ 
& $-\frac{2}{27}u^yu^y$ 
& $\frac{2}{27}u^xu^x$ \\ 

$\frac13i u^y_j u^x_{j+1}$ 
& $\frac{1}{12}vv+\frac{1}{12}ww$ 
& $-\frac{1}{27}u^xu^x+\frac{1}{27}u^yu^y$ 
& $-\frac{2}{27}u^xu^x$ 
& $\frac{2}{27}u^yu^y$ \\ 

$\frac13i d^x_j d^y_{j+1}$ 
& $\frac{1}{3}d^z I^d$ 
& $0$ 
& $\frac{2}{27}d^xd^x$ 
& $-\frac{2}{27}d^yd^y$ \\ 

$-\frac13i d^y_j d^x_{j+1}$ 
& $-\frac{1}{3}I^d d^z$ 
& $0$ 
& $\frac{2}{27}d^yd^y$ 
& $-\frac{2}{27}d^xd^x$ \\ 
\hline
\end{tabular}
\label{table:com_Q2_H2_overlap_second}
\end{table*}

\begin{table*}[!ht]
    \centering
    \caption{The table shows the two-local operators generated by the commutators between the two-local terms in \(Q_{\mathrm{free}}^{(3)}\) and the 1-local Hamiltonian terms. The two-local terms from \(Q_{\mathrm{free}}^{(3)}\) are listed in the leftmost column, and the corresponding 1-local Hamiltonian terms are arranged in the top row. Blue and green colors are used to indicate the specific sites involved in the commutators.}
    \renewcommand{\arraystretch}{2}
    \begin{tabular}{c|cccc}
    \hline
        ~ & $-\frac29{\color{blue}u^z_{j}}$ & $-\frac29{\color{green}u^z_{j+1}}$ & $\frac29{\color{blue}d^z_{j}}$ & $\frac29{\color{green}d^z_{j+1}}$ \\\hline
        
        $-\frac13i{\color{blue}u^x}{\color{green}u^y}$ & $\frac{4}{27}u^yu^y$ & $-\frac{4}{27}u^xu^x$ & $\frac{2}{27}u^yu^y$ & $-\frac{2}{27}u^xu^x$ \\
        
        $\frac13i{\color{blue}u^y}{\color{green}u^x}$ & $\frac{4}{27}u^xu^x$ & $-\frac{4}{27}u^yu^y$ & $\frac{2}{27}u^xu^x$ & $-\frac{2}{27}u^yu^y$ \\
        
        $\frac13i{\color{blue}d^x}{\color{green}d^y}$ & $\frac{2}{27}d^yd^y$ & $-\frac{2}{27}d^xd^x$ & $\frac{4}{27}d^yd^y$ & $-\frac{4}{27}d^xd^x$ \\
        
        $-\frac13i{\color{blue}d^y}{\color{green}d^x}$ & $\frac{2}{27}d^xd^x$ & $-\frac{2}{27}d^yd^y$ & $\frac{4}{27}d^xd^x$ & $-\frac{4}{27}d^yd^y$ \\
        \hline
    \end{tabular}
    \label{table:com_Q2_H1}
\end{table*}

\begin{table*}[!ht]
    \centering
    \caption{The table shows the three-local operators generated by the commutators between the three-local terms in \(Q^{(3)}_{\mathrm b,I}\) and the 2- and 1-local terms in the Hamiltonian \(H_{\mathrm I}\). The three-local terms from \(Q^{(3)}_{\mathrm b,I}\) are listed in the leftmost column, and the corresponding local Hamiltonian terms are arranged in the top row. In the first two subtables, the commutators are evaluated under a two-site overlap configuration, where the blue- and green-highlighted components denote the active sites involved in the commutators. In the third subtable, the commutators are evaluated under a single-site overlap configuration.}
    \renewcommand{\arraystretch}{2}
    \begin{tabular}{c|cccccc}
    \hline
        ~ & $-\frac12u^x_{j}u^x_{j+1}$ & $-\frac12u^y_{j}u^y_{j+1}$ & $-\frac{4}{9}u^z_{j}u^z_{j+1}$ & $\frac{2}{9}d^z_{j}d^z_{j+1}$ & $\frac{1}{9}u^z_{j}d^z_{j+1}$ & $\frac{1}{9}d^z_{j}u^z_{j+1}$\\\hline
        
        $\frac12i{\color{blue}u^xu^z}u^y$ & $\frac{1}{2}I^uu^yu^y$ & $0$ & $-\frac{4}{9}u^yI^uu^y$ & $\frac{1}{9}u^yX^{ff}u^y$ & $-\frac{1}{9}u^yX^{ff}u^y$ & $-\frac{1}{18}u^yI^uu^y$ \\ 
        
        $-\frac12i{\color{blue}u^yu^z}u^x$ & $0$ & $\frac{1}{2}I^uu^xu^x$ & $-\frac{4}{9}u^xI^uu^x$ & $\frac{1}{9}u^xX^{ff}u^x$ & $-\frac{1}{9}u^xX^{ff}u^x$ & $-\frac{1}{18}u^xI^uu^x$ \\

        $\frac{1}{2}i{\color{blue}u^zu^y}u^x$ & $0$ & $-\frac{1}{2}u^xI^uu^x$ & $\frac{4}{9}I^uu^xu^x$ & $-\frac{1}{9}X^{ff}u^xu^x$ & $\frac{1}{18}I^uu^xu^x$ & $\frac{1}{9}X^{ff}u^xu^x$ \\ 

        $-\frac{1}{2}i{\color{blue}u^zu^x}u^y$ & $-\frac{1}{2}u^yI^uu^y$ & $0$ & $\frac{4}{9}I^uu^yu^y$ & $-\frac{1}{9}X^{ff}u^yu^y$ & $\frac{1}{18}I^uu^yu^y$ & $\frac{1}{9}X^{ff}u^yu^y$ \\

        $\frac{1}{2}i{\color{blue}u^yu^x}u^z$ & $-\frac{1}{2}u^zI^uu^z$ & $\frac{1}{2}I^uu^zu^z$ & $0$ & $\frac{1}{18}u^xu^xu^z-\frac{1}{18}u^yu^yu^z$ & $-\frac{1}{18}u^xu^xu^z$ & $\frac{1}{18}u^yu^yu^z$ \\

        $-\frac{1}{2}i{\color{blue}u^xu^y}u^z$ & $\frac{1}{2}I^uu^zu^z$ & $-\frac{1}{2}u^zI^uu^z$  & $0$ & $-\frac{1}{18}u^xu^xu^z+\frac{1}{18}u^yu^yu^z$ & $-\frac{1}{18}u^yu^yu^z$ & $\frac{1}{18}u^xu^xu^z$ \\ 
        \hline
        \hline
     ~& $-\frac12u^x_{j+1}u^x_{j+2}$ & $-\frac12u^y_{j+1}u^y_{j+2}$ & $-\frac{4}{9}u^z_{j+1}u^z_{j+2}$ & $\frac{2}{9}d^z_{j+1}d^z_{j+2}$ & $\frac{1}{9}u^z_{j+1}d^z_{j+2}$ & $\frac{1}{9}d^z_{j+1}u^z_{j+2}$\\\hline
     
     $\frac12iu^x{\color{green}u^zu^y}$  & $0$ & $-\frac{1}{2}u^xu^xI^u$ & $\frac{4}{9}u^xI^uu^x$ & $-\frac{1}{9}u^xX^{ff}u^x$ & $\frac{1}{18}u^xI^uu^x$ & $\frac{1}{9}u^xX^{ff}u^x$ \\ 
    
    $-\frac12iu^y{\color{green}u^zu^x}$ & $-\frac{1}{2}u^yu^yI^u$ & $0$ & $\frac{4}{9}u^yI^uu^y$ & $-\frac{1}{9}u^yX^{ff}u^y$ & $\frac{1}{18}u^yI^uu^y$ & $\frac{1}{9}u^yX^{ff}u^y$ \\

    $\frac{1}{2}iu^z{\color{green}u^yu^x}$ & $-\frac{1}{2}u^zu^zI^u$ & $\frac{1}{2}u^zI^uu^z$ & $0$ & $\frac{1}{18}u^zu^xu^x-\frac{1}{18}u^zu^yu^y$ & $-\frac{1}{18}u^zu^xu^x$ & $\frac{1}{18}u^zu^yu^y$ \\ 

    $-\frac{1}{2}iu^z{\color{green}u^xu^y}$ & $\frac{1}{2}u^zI^uu^z$ & $-\frac{1}{2}u^zu^zI^u$ & $0$ & $-\frac{1}{18}u^zu^xu^x+\frac{1}{18}u^zu^yu^y$ & $-\frac{1}{18}u^zu^yu^y$ & $\frac{1}{18}u^zu^xu^x$ \\ 

    $\frac{1}{2}iu^y{\color{green}u^xu^z}$ & $\frac{1}{2}u^yI^uu^y$ & $0$ & $-\frac{4}{9}u^yu^yI^u$ & $\frac{1}{9}u^yu^yX^{ff}$ & $-\frac{1}{9}u^yu^yX^{ff}$ & $-\frac{1}{18}u^yu^yI^u$ \\

    $-\frac{1}{2}iu^x{\color{green}u^yu^z}$ & $0$ & $\frac{1}{2}u^xI^uu^x$ & $-\frac{4}{9}u^xu^xI^u$ & $\frac{1}{9}u^xu^xX^{ff}$ & $-\frac{1}{9}u^xu^xX^{ff}$ & $-\frac{1}{18}u^xu^xI^u$ \\
    \hline
    \hline
        ~ & $\frac29{\color{blue}u^z_{j}}$ & $\frac29{\color{green}u^z_{j+1}}$ & $\frac29u^z_{j+2}$ & $\frac49{\color{blue}d^z_{j}}$ & $\frac49{\color{green}d^z_{j+1}}$ & $\frac49d^z_{j+2}$ \\\hline
        
        $\frac12i{\color{blue}u^x}{\color{green}u^z}u^y$ & $\frac{2}{9}u^yu^zu^y$ & $0$ & $-\frac{2}{9}u^xu^zu^x$ & $-\frac{2}{9}u^yu^zu^y$ & $0$ & $\frac{2}{9}u^xu^zu^x$ \\ 
        
        $-\frac12i{\color{blue}u^y}{\color{green}u^z}u^x$ & $\frac{2}{9}u^xu^zu^x$ & $0$ & $-\frac{2}{9}u^yu^zu^y$ & $-\frac{2}{9}u^xu^zu^x$ & $0$ & $\frac{2}{9}u^yu^zu^y$ \\

        $\frac{1}{2}i{\color{blue}u^z}{\color{green}u^y}u^x$ & $0$ & $-\frac{2}{9}u^zu^xu^x$ & $\frac{2}{9}u^zu^yu^y$ & $0$ & $\frac{2}{9}u^zu^xu^x$ & $-\frac{2}{9}u^zu^yu^y$ \\

        $-\frac{1}{2}i{\color{blue}u^z}{\color{green}u^x}u^y$ & $0$ & $-\frac{2}{9}u^zu^yu^y$ & $\frac{2}{9}u^zu^xu^x$ & $0$ & $\frac{2}{9}u^zu^yu^y$ & $-\frac{2}{9}u^zu^xu^x$ \\

        $\frac{1}{2}i{\color{blue}u^y}{\color{green}u^x}u^z$  & $-\frac{2}{9}u^xu^xu^z$ & $\frac{2}{9}u^yu^yu^z$ & $0$ & $\frac{2}{9}u^xu^xu^z$ & $-\frac{2}{9}u^yu^yu^z$ & $0$ \\

        $-\frac{1}{2}i{\color{blue}u^x}{\color{green}u^y}u^z$ & $-\frac{2}{9}u^yu^yu^z$ & $\frac{2}{9}u^xu^xu^z$ & $0$ & $\frac{2}{9}u^yu^yu^z$ & $-\frac{2}{9}u^xu^xu^z$ & $0$ \\
        \hline
    \end{tabular}
    \label{table:com_iota_2_H,Hfree1}
\end{table*}

\end{document}